\documentclass[%
reprint,
nofootinbib,
longbibliography,
amsmath,amssymb,
aps,
]{revtex4-2}
\pdfoutput=1
\usepackage[utf8]{inputenc}
\usepackage[english]{babel}
\usepackage[T1]{fontenc}
\usepackage{amsmath}
\usepackage{amsmath, amssymb}
\usepackage{amsthm}
\usepackage{hyperref}

\usepackage{tikz}
\usepackage{lipsum}

\usepackage{dsfont}
\usepackage[normalem]{ulem}
\usepackage{mathtools}
\usepackage[makeroom]{cancel}
\usepackage{bbm}

\usepackage{graphicx}
\usepackage{geometry}
\usepackage{xcolor}
\usepackage{amsthm}

\usepackage{tikz}
\usepackage{lipsum}

\usepackage{dsfont}
\usepackage[normalem]{ulem}
\usepackage{mathtools}
\usepackage[makeroom]{cancel}
\usepackage{bbm}
\usepackage{enumerate}

\definecolor{ms}{rgb}{0,.4,1}

\newcommand{\mc}[1]{\mathcal{#1}}

\newcommand{\mb}[1]{\mathbb{#1}}
\newcommand{\mbf}[1]{\mathbf{#1}}

\renewcommand{\Re}{\mathrm{Re}}
\renewcommand{\Im}{\mathrm{Im}}
\newcommand{\e}{\mathrm{e}}

\newcommand{\Tr}[1]{\mathrm{Tr}\left[ #1\right]} %new
\newcommand{\supp}{\mathrm{supp}}

\newcommand{\id}{\mathbbm{1}}

\newcommand{\spec}{\mathrm{spec}}

\newcommand{\mcB}{\mc{B}}

\newcommand{\N}{\mb{N}}
\newcommand{\Z}{\mb{Z}}
\newcommand{\RR}{\mb{R}}

\newcommand{\CC}{\mb{C}}

\newcommand{\n}{\mbf{n}}

\newcommand{\Norm}[1]{\left\Vert #1 \right\Vert}

\newcommand{\ket}[1]{\left.\left|{#1}\right.\right\rangle}

\newcommand{\bra}[1]{\left.\left\langle{#1}\right.\right|}

\newcommand{\ketbra}[2]{\ket{#1} \!\! \bra{#2}}

\newcommand{\sandwich}[3]
{\left\langle  #1 \right| #2 \left| #3 \right\rangle}

\DeclareRobustCommand{\stirling}{\genfrac\{\}{0pt}{}}

\newcommand{\A}{\mathcal{A}}
\newcommand{\T}{\mathcal{T}}
\newcommand{\EE}{\mathbb{E}}

\newcommand{\bigo}[1]{\mathcal{O}\left (#1\right)}

\newcommand{\rom}[1]{\uppercase\expandafter{\romannumeral #1\relax}}
\newcommand{\norbra}[1]{\left( #1\right)}
\newcommand{\sqrbra}[1]{\left[ #1\right]}

\newcommand{\lind}{\mathcal{L}}

\usepackage{amssymb}             % AMS Math
\newcommand{\dt}{{\rm d}t\,}
\newcommand{\de}{{\rm d}}

\newcommand{\E}{\mathcal{E}}
\newcommand{\TrR}[2]{\mathrm{Tr}_{#1}\left[ #2\right]}
\newcommand{\idO}{\mathds{I}}

\newcommand{\F}{\mathcal{F}}

\newtheorem{theorem}{Theorem}

\newtheorem{lemma}{Lemma}

\theoremstyle{definition}
\newtheorem{remark}{Remark}
\newtheorem{result}{Result}

\usepackage{hyperref}

\usepackage{tcolorbox}
\tcbuselibrary{breakable}
\tcbuselibrary{skins}
\definecolor{my-green}{RGB}{0,144,81}
\definecolor{my-red}{RGB}{255,113,91}
\tcbset{enhanced jigsaw, colback=ms!10!white,colframe=ms!30!black,fonttitle=\bfseries}

\newcounter{IndexCounter}
\usepackage{enumitem}

\makeatletter 

\renewcommand\onecolumngrid{% <<<<<<
	\do@columngrid{one}{\@ne}%
	\def\set@footnotewidth{\onecolumngrid}% <<<<<<<<<<<<<<<<
	\def\footnoterule{\kern-6pt\hrule width 1.5in\kern6pt}%
}

\renewcommand\twocolumngrid{% <<<<<<
	\def\footnoterule{% restore rule
		\dimen@\skip\footins\divide\dimen@\thr@@
		\kern-\dimen@\hrule width.5in\kern\dimen@}
	\do@columngrid{mlt}{\tw@}
}%

\makeatother

\usepackage{array}
\usepackage{multirow}
\usepackage{makecell}
\usepackage{geometry}
\usepackage{xcolor}
\usepackage{colortbl}
\usepackage{multirow}
\usepackage{makecell}

\definecolor{Qblue}{RGB}{0,52,95}      % Q_6 (dark navy)
\definecolor{Sorange}{RGB}{214,128,55} % S_3 (orange)
\definecolor{Jred}{RGB}{130,18,18}
\definecolor{Dgreen}{RGB}{30,120,90}
\definecolor{Jred2}{RGB}{175,26,26}     % J (dark red)
\definecolor{qpink}{RGB}{228,97,108}   % q_3 (salmon pink)

\begin{document}
	
	\title{Statistical Mechanics of One-Dimensional Long Range Quantum Systems:\\ Complex Time Evolution and Transfer Operators}
	
	\author{\href{https://orcid.org/0000-0002-6395-3971}
  {\textcolor{black}{Matteo Scandi}}}
\email[Contact author: ]{matteo.scandi@csic.es}
\affiliation{Instituto de Física Teórica UAM/CSIC,
  C. Nicolás Cabrera 13--15, Cantoblanco, 28049 Madrid, Spain}

\author{\href{https://orcid.org/0000-0002-5889-4022}
  {\textcolor{black}{Álvaro M. Alhambra}}}
\email[Contact author: ]{alvaro.alhambra@csic.es}
\affiliation{Instituto de Física Teórica UAM/CSIC,
  C. Nicolás Cabrera 13--15, Cantoblanco, 28049 Madrid, Spain}

\date{\today}

	\begin{abstract}
		The focus of this work is twofold: first, we characterize the behavior of complex time evolution for long range models in one dimension; second, we study the analyticity of the free energy density for translational invariant Hamiltonians. We show that complex time evolution is entire in the thermodynamic limit for exponentially decaying interactions, but that it develops a finite time singularity for any quasi--exponential potential. This raises the question of whether thermal phase transitions can appear for long range systems, as the standard method to study one-dimensional quantum spin chains hinges on the analyticity of the complex time evolution. This is shown to not be the case: we prove the absence of phase transitions at all temperatures for any translationally invariant Hamiltonian with bound energy across surfaces (i.e., with interactions decaying at least as $\bigo{1/r^\alpha}$ with $\alpha>2$). To circumvent the limitation of previous methods, we introduce a modification of the transfer operator based on the quantum belief propagation operator, whose analyticity only relies on the existence of Lieb--Robinson bounds. In doing so, we also provide estimates for the decay of correlations that improve on previous results from the literature. Put together, the results  complete the characterization of thermal properties of one--dimensional systems, and raise the question of whether the divergence of the complex time evolution has any concrete physical consequences.
	\end{abstract}
	
	\maketitle
	
	\onecolumngrid
	
	\tableofcontents
	
	% \newpage
	
	\newpage
\section{Introduction}

Lattice models in one dimension have the peculiar property of not displaying any phase transition at finite temperatures. This was proven by Ising in 1925 for short range classical systems~\cite{ising1925beitrag}, and the result was later extended in 1968 by Ruelle to polynomially decaying \emph{long-range} interactions~\cite{ruelle1968statistical} with a decay rate $\alpha>2$. It was later shown that this is optimal by Fr\"ohlich and Spencer \cite{frohlich1982phase}, who proved the existence of a phase transition at $\alpha=2$. Moreover, in 1969 Araki established the same absence of phase transitions in finite-range 1D \emph{quantum} systems~\cite{araki1969gibbs}. 

These classic works share the same key technical tool: an explicit construction of a \emph{transfer operator} that iteratively generates the thermal chain. It is thus natural to expect an analogous situation in the remaining regime: systems that are both quantum and long-ranged. However, defining a transfer operator in that setting has proven to be challenging, and the only result in this direction was provided in the work by Pérez-García and Pérez-Hernández~\cite{perez2023locality} for exponentially decaying interactions, but limited to high temperatures. 

Beyond transfer operators, the uniqueness of KMS states for all quantum systems with finite surface energy was proven in~\cite{araki1975uniqueness}, which notably includes all 1D polynomially decaying quantum interactions with $\alpha> 2$.
The proof is based on abstract algebraic methods (see also an alternative, but similar approach in~\cite{kishimoto1976uniqueness}), and it is not clear how to leverage that uniqueness of the KMS state to establish the absence of phase transitions for quantum long-range systems. 

A closely related question is whether the decay of correlations holds in this setting. This was answered by Kimura and Kuwahara in~\cite{kimura2025clustering}, providing a characterization at all temperatures for exponentially and algebraically decaying interactions. While in the first case they find a decay that is exponential with the distance, in the latter this is only polynomial. This result gives a strong hint about the absence of phase transitions in the exponential case, but it does not rule them out entirely, since critical systems also present polynomially decaying correlations.

We thus do not have a mathematical proof of whether phase transitions can occur for quantum spin chains with $\alpha> 2$. This is a timely question, since long-range quantum systems are now routinely probed in quantum simulators, and some phase transitions have been reported experimentally in related settings~\cite{schuckert_observation_2025}. The main technical obstruction for the study of this topic appears to be the absence of a well-behaved transfer operator. This is exemplified by the proof of Araki~\cite{araki1969gibbs}, which rested on the analyticity of complex time evolution of local observables for short-range systems. However, while the analyticity of real-time evolution is well-established through Lieb-Robinson bounds~\cite{lieb_finite_1972} (including all quantum long-range systems with $\alpha >D$~\cite{hastings_spectral_2006,foss2015nearly,else2020improved}), complex times become non-analytic in 2D finite range systems~\cite{bouch2015complex}, and it was previously unknown whether complex evolution is always analytic for 1D and long range systems.

In this work, we characterize both the analyticity of complex time evolutions and the absence of phase transitions in long-range 1D quantum spin chains. We consider models in which the Hamiltonian is translationally invariant and can be decomposed as:
\begin{align}
	H_{[a,b]} :=\sum_{r=1}^{b-a}\; F(r)\sum_{\substack{x<y\in [a,b]\\
			d(x,y)=r}}\; h_{x,y}\,,\label{eq:hamiltonianDef}
\end{align}
where $[a,b]$ is a finite subset of $ \mathbb{Z}$, and $h_{x,y}$ is a bounded two-body interaction, i.e., $\Norm{h_{x,y}}\leq 1$, while $F(r)$ is a positive function characterizing the decay speed of the interaction strength. We denote by $H_{\mathbb{Z}}$ the Hamiltonian associated to the thermodynamic limit, $a\rightarrow-\infty$ and $b\rightarrow\infty$.  The complex time evolution is a family of maps parametrized by $z\in \mathbb{C}$ that act as:
\begin{align}
	\tau_z^{[a,b]}(Q) := e^{i zH_{[a,b]}}\,Q\, e^{-izH_{[a,b]}}\,,\label{eq:complexTime}
\end{align}
where $Q$ is a local operator.

The first two main results characterize the analyticity of $\tau_z^{[a,b]}(Q)$. We show that, even if it holds for exponentially decaying interactions, it breaks down for all interactions with slower decays, including all polynomially decaying functions. 
\begin{result}[Thm.~\ref{thm:timeEvDeco}]\label{thm:analyticComplexEvEXP} 
	The complex time evolution in the thermodynamic limit  is an analytic function of $H_{\mathbb{Z}}$ over the whole complex plane whenever $F(r) = \bigo{\exp\norbra{-\xi r}}$ for any $\xi>0$.
\end{result}

\begin{result}[Thm.~\ref{thm:nonAnalyticityH}]\label{thm:nonanalyticComplexEvPOLY}
	There exists a family of Hamiltonians $H_{\mathbb{Z},\varepsilon}$ with quasi-exponential interactions, that is decaying  as $F(r) = \Omega\norbra{\exp\norbra{-\xi r^{\varepsilon}}}$, for any $\xi>0$ and $0<\varepsilon<1$, for which the complex time evolution is defined in the thermodynamic limit only above a certain threshold temperature depending on the decay rate $\xi$ and $\varepsilon$.
\end{result}
The proof of the second theorem is constructive, by presenting an explicit example of a Hamiltonian with this divergence, in analogy with the 2D construction of~\cite{bouch2015complex} (see also \cite{tasaki_trees_2024}). There, it was proven that the complex time evolution for finite-range 1D systems is entire, while there exists an explicit example in two dimensions where this is not the case. Similarly, we prove that in one dimension $\tau_z^{[a,b]}(Q)$ is entire for exponentially decaying interactions, but that it has a finite radius of convergence as soon as the interaction has a slower decay rate. This demonstrates that Araki's construction cannot be directly applied to the long-range setting beyond exponential decay. 

Despite this negative result, we also prove the absence of thermal phase transitions for all polynomially decaying interactions $\bigo{r^{-\alpha}}$ with rate $\alpha>2$. We do this by extending the works of Ruelle, and Cassandro and Olivieri to the quantum regime~\cite{ruelle1968statistical,cassandro1981renormalization}. To do this, we consider the free energy density as: 
\begin{align}
	\F_{\beta}(H_{[a,b]}) := \frac{1}{(-\beta)|b-a|}\log\Tr{e^{-\beta H_{[a,b]}}}\,.\label{eq:freeEnergy}
\end{align}
The absence of thermal phase transitions is defined as the analyticity of $\F_{\beta}(H_{[a,b]}) $ in the thermodynamic limit, both in $\beta$ and the control parameters in $H_{[a,b]}$. 

\begin{result}[Thm.~\ref{thm:analyticity}]\label{thm:analyticFreeEnergy}
	For translationally invariant, one-dimensional systems with a decay speed $F(r)=\bigo{r^{-\alpha}}$, the free energy density is an analytic function of $H_{\mathbb{Z}}$ for all inverse temperatures $\beta>0$ whenever $\alpha>2$.
\end{result}

The proof is done in two steps: first, following~\cite{ruelle1968statistical}, we prove the existence of a KMS state which satisfies decay of correlations by defining a transfer operator based on the quantum belief propagation (QBP) operator~\cite{hastings2007quantum}. Then, we adapt the decimation technique introduced in~\cite{cassandro1981renormalization} to prove that decay of correlations and Lieb-Robinson bounds directly imply the absence of phase transitions in translationally invariant, one-dimensional systems with finite energy across surfaces. The key idea that allows us to circumvent the difficulty imposed by Theorem~\ref{thm:nonanalyticComplexEvPOLY} is the construction of the QBP transfer operator whose control, unlike the one from~\cite{araki1969gibbs}, relies on real-time evolution, which is well-defined in the presence of long-range interactions.

\begin{table}
	\centering
	\setlength{\arrayrulewidth}{1pt}
	\renewcommand{\arraystretch}{1.7}
	\begin{tabular}{|c|r|c!{\color{gray}\vrule width 0.4pt}c|c|c|c|}
		\cline{3-7}
		\multicolumn{2}{c|}{} &
		\multicolumn{2}{c|}{\makecell{\bfseries \textcolor{Jred}{Absence of phase}\\ \bfseries \textcolor{Jred}{transitions}}} &
		\makecell{\rule{0pt}{10pt}\bfseries\textcolor{Qblue}{Analyticity} \\\bfseries\textcolor{Qblue}{of complex}\\\bfseries \textcolor{Qblue}{time evolution}} &
		\makecell{\bfseries \textcolor{Jred}{Finite energy}\\\bfseries \textcolor{Jred}{across surfaces}}  &
		\makecell{\bfseries \textcolor{Qblue}{LR}\\ \bfseries \textcolor{Qblue}{bounds}}
		\\
		\hline
		\multirow{5}{*}[-5em]{\bfseries 1D} & short range       & \hspace{0.1cm}\textcolor{Dgreen}{\checkmark}\hspace{0.1cm} (Ising~\cite{ising1925beitrag})\hspace{0.2cm} & \hspace{0.2cm}\textcolor{Dgreen}{\checkmark}\hspace{0.1cm} (Araki~\cite{araki1969gibbs})\hspace{0.4cm} & {\textcolor{Dgreen}{\checkmark}} (Araki~\cite{araki1969gibbs}) & {\textcolor{Dgreen}{\checkmark}}& {\textcolor{Dgreen}{\checkmark}}\\
		\cline{2-7}
		& exponential       &  \textcolor{Dgreen}{\checkmark}& \makecell{\rule{0pt}{10pt}\textcolor{Dgreen}{\checkmark}\\ (Pérez-García and \\Pérez-Hernández \\
			~\cite{perez2023locality} for $\beta\leq \beta^*$), \\(this work, all $\beta$)}&\makecell{\rule{0pt}{10pt}\textcolor{Dgreen}{\checkmark}\\ (Pérez-García and \\Pérez-Hernández \\
			~\cite{perez2023locality} for $\beta\leq \beta^*$), \\(this work, all $\beta$)} & {\textcolor{Dgreen}{\checkmark}}& {\textcolor{Dgreen}{\checkmark}}\\
		\cline{2-7}
		& q.-exponential & \textcolor{Dgreen}{\checkmark}& \hspace{0.2cm}\textcolor{Dgreen}{\checkmark}\hspace{0.1cm} (this work)\hspace{0.4cm}&\hspace{0.2cm}{\textcolor{Jred2}{$\boldsymbol{\times}$}}\hspace{0.1cm} (this work)\hspace{0.4cm} & {\textcolor{Dgreen}{\checkmark}}& {\textcolor{Dgreen}{\checkmark}}\\
		\cline{2-7}
		& $\alpha > 2$       &\makecell{\rule{0pt}{10pt}\textcolor{Dgreen}{\checkmark}\\ (Ruelle~\cite{ruelle1968statistical} + \\Dobrushin~\cite{dobrushinAnalyticityCorrelationFunctions1973}\\
			+ Cassandro and 
			\\
			Olivieri~\cite{cassandro1981renormalization})} &\hspace{0.35cm}\textcolor{Dgreen}{\checkmark}\hspace{0.1cm} (this work)\hspace{0.25cm} & \hspace{-0.1cm}{\textcolor{Jred2}{$\boldsymbol{\times}$}}\hspace{0.1cm} (this work)\hspace{0.1cm}& {\textcolor{Dgreen}{\checkmark}}& {\textcolor{Dgreen}{\checkmark}}\\
		\cline{2-7}
		& $\alpha = 2$      & \makecell{\rule{0pt}{10pt}\textcolor{Jred2}{$\boldsymbol{\times}$}\\ (Fröhlich and\\ Spencer~\cite{frohlich1982phase})} &\textcolor{Jred2}{$\boldsymbol{\times}$} & \textcolor{Jred2}{$\boldsymbol{\times}$}& {\textcolor{Jred2}{$\boldsymbol{\times}$}}&{\textcolor{Dgreen}{\checkmark}} \\
		\hline
	\bfseries 	2D                  & short range       & \hspace{0.1cm}{\textcolor{Jred2}{$\boldsymbol{\times}$}}\hspace{0.1cm} (Onsager~\cite{onsager1944crystal})\hspace{0.1cm} & \textcolor{Jred2}{$\boldsymbol{\times}$} & \hspace{-0.1cm}{\textcolor{Jred2}{$\boldsymbol{\times}$}}\hspace{0.1cm} (Bouch~\cite{bouch2015complex})\hspace{0.1cm}  &{\textcolor{Jred2}{$\boldsymbol{\times}$}} &{\textcolor{Dgreen}{\checkmark}}  \\
		\hline
	\end{tabular}
\end{table}

Let us also define the thermal expectation to be the functional $\omega_\beta^{[a,b]}$ that associates to any bounded operator $Q$ a scalar obtained as: 
\begin{align}
	\omega_\beta^{[a,b]}(Q) := \frac{\Tr{e^{-\beta H_{[a,b]}}Q}}{\Tr{e^{-\beta H_{[a,b]}}}}\,.\label{eq:expValue}
\end{align}
This allows us to state our last main contribution: the decay of connected correlation functions with the distance.

\begin{result}[Thm.~\ref{thm:decayCorr}]\label{thm:clusteringCorrelations}
	Consider two observables $X$ and $Y$ whose respective support is separated by a distance $r$. It the same setting as Thm.~\ref{thm:analyticFreeEnergy}, the correlation function decays as:
	\begin{align}
		|\omega_\beta^\Z (XY) - \omega_\beta^\Z(X)\omega_\beta^\Z(Y)| \leq C \Delta(r)\|X\|\|Y\|\,.
	\end{align}
	where $\Delta(r)$ is a function depending on the decay rate as:
	\begin{align}
		&\,\,\quad\text{exponential} & \Delta(r) \lesssim e^{-\nu r}\,;\qquad\;
		\\
		&\qquad\text{algebraic} & \Delta(r)\lesssim \frac{\log^{\alpha-1}(e+r)}{(1+r)^{\alpha-2}}\,;
		\\
		&\text{algebraic, 2-bodies} & \qquad\Delta(r)\lesssim \frac{1}{ (1+r)^{\alpha-2}}\,.\;\;
	\end{align}
\end{result}
These bounds improve slightly on those given in~\cite{kimura2025clustering}, where the authors prove a decay of correlations at all temperatures of order $\bigo{e^{-\nu \sqrt{r}}}$ for exponentially decaying interactions, and  $\bigo{r^{2-\alpha}\log^{2\alpha}(r)}$ for the polynomial case.

Our results are tight in different regards: first, it is known that complex time evolution of finite-range models is entire only in one dimension, as already in $2$D there are explicit examples of non-analyticity~\cite{bouch2015complex}. Our proof completely covers the remaining regime, showing that in the case of exponentially decaying interactions this map is also entire, but that there exists an explicit construction for which this is not the case already for quasi-exponential decay. Moreover, regarding the absence of phase transitions at all temperatures, our results are optimal, since already for classical systems there exist models that present finite-temperature phase transitions in more than one dimension~\cite{onsager1944crystal} or for decay rates with $\alpha=2$~\cite{frohlich1982phase}. This shows that it is impossible to prove either feature in a more general scenario. In higher dimensions, similar results can only be proven at high temperature, both for short and long range models \cite{kliesch_locality_2014,harrow_classical_2020,sanchez-segovia_high-temperature_2025,putterman_when_2026} (see \cite{defenu_long-range_2023} for a review of the different physical regimes).

Additionally, our results highlight a genuinely surprising, and potentially deep implication: that the class of models with no ordinary thermal phase transition at all temperatures does not coincide with the one for which the complex time evolution is entire. It should be noticed that this effect can only be present in quantum one dimensional systems with interaction decaying slower than exponential, since $(i)$ for exponentially decaying interactions the time evolution is entire, $(ii)$ for more than one dimension there are phase transitions, and  $(iii)$ for classical systems there is no analogous notion of complex time evolution. This phenomenon is especially counter-intuitive since the usual definition of a quantum transfer operator in $1$D was based exactly on the entirety of the complex time evolution~\cite{araki1969gibbs}. It remains to be determined whether this separation has concrete physical consequences in the form of transitions not covered by the standard definition in terms of the free energy density. Since it only applies to non-commuting quantum models, it may be related to the appearance of genuine quantum phenomena at low temperatures~\cite{bakshi_high-temperature_2024,scalet_spatial_2026,putterman_when_2026}. 
Finally, we can conclude that there are three ingredients that are sufficient for the absence of thermal phase transitions at all temperatures: translational invariance, finite surface energy across all cuts, and the existence of a Lieb-Robinson bound.

The text is structured as follows: in Sec.~\ref{sec:notations} we provide the main definitions and notations; in Sec.~\ref{sec:complexTime} we study the complex time evolution, in the case of exponential (Sec.~\ref{subsec:exp}) and quasi--exponential decay (Sec.~\ref{subsec:poly}); in Sec.~\ref{sec:transferOperator} we introduce the concept of transfer operator based on quantum belief propagation (Sec.~\ref{subsec:QBP}) and we show how this can be used to reproduce Ruelle's construction to study the thermodynamic limit of thermal states (Sec.~\ref{subsec:KMS} and Sec.~\ref{subsec:technicalLemmas}); additionally, we use these methods to characterize the decay of correlations of thermal states in Sec.~\ref{subsec:DecayOfCorrelations}. Finally, in Sec.~\ref{sec:analytic} we use the arguments from~\cite{cassandro1981renormalization} to prove the absence of phase transitions, and in Sec.~\ref{sec:conclusions} we conclude with further remarks and implications of our results.
	
	\section{Notations}\label{sec:notations}

Let $H_{[a,b]}$ be as in Eq.~\eqref{eq:hamiltonianDef} acting on a Hilbert space $\mathcal{H}_{[a,b]}:= \bigotimes_{i=1}^{b-a} \mathcal{H}_i$, where $\mathcal{H}_i=\mathbb{C}^d$ for some local dimension $d$. For any $n\in[a,b]$, we can decompose it as the sum of two localized terms and an interaction part, that is $H_{[a,b]} = H_{[a,n]}+H_{[1+n,b]} + V_{[a,b]|n}$, where $V_{[a,b]|n}$ takes the name of interaction across $n$. By construction, this takes the form: 
\begin{align}
	V_{[a,b]|n} =\sum_{r=1}^{b-a}\;F(r)\sum_{\substack{x\leq n,\, y>n\\ (x-y)=r}}\; h_{x,y}\,,
\end{align}
where $F(r)$ is the decay rate defined in Eq.~\eqref{eq:hamiltonianDef}. It is useful to introduce the following three quantities:
\begin{align}
	F_0 := \sum_{r=1}^{\infty} \;F(r)\,; \qquad\qquad F_1 := \sum_{r=1}^{\infty} \;F(r) r\,; \qquad\qquad \mathcal{R}(\ell) := \sum_{r=\ell+1}^{\infty} \;F(r)\,.\label{eq:Fconstants}
\end{align}
Both $F_0$ and $F_1$ are bounded for any short-range or exponential models, while in the algebraic case $F_0$ is bounded only for $\alpha>1$, and $F_1$ only for $\alpha>2$.

These quantities are useful to upper-bound the  key energy scale in the thermodynamic limit, the energy across surfaces. It is defined as:
\begin{align}
	V_S := \Norm{V_{[-\infty,\infty]|0}} \leq \sum_{r=1}^\infty F(r) \sum_{\substack{x\leq0,\, y> 0\\ (x-y)=r}} \;\|h_{x,y}\| \leq   \sum_{r=1}^\infty\; rF(r)= F_1\,,\label{eq:boundInteractionEn}
\end{align}
where we choose the energy scale so that $\Norm{h_{x,y}}\leq 1$. When no confusion can arise, we denote the partition function on the half-chain of size $N$ as $\mathcal{Z}_N := \Tr{e^{-\beta H_{[1,N]}}}$ (keeping the dependence on the temperature implicit).

We denote by $\mathcal{A}_{[a,b]} =\mathcal{B}(\mathcal{H}_{[a,b]})$ the algebra of observables over $\mathcal{H}_{[a,b]}$. For any $a< b <c$, there is a canonical isometry $\mathcal{A}_{[a,b]}\hookrightarrow\mathcal{A}_{[a,c]} = \mathcal{A}_{[a,b]} \otimes\mathcal{A}_{[b+1,c]} $, obtained by simply associating $Q \mapsto Q\otimes\idO_{[b+1,c]}$. The completion of the direct limit $\varinjlim \mathcal{A}_{[1,a]}$ is denoted by $\mathcal{A}_\N$, the C*-algebra of observables over the half-chain $\N$. We can define $\mathcal{A}_{\mathbb{Z}}$ with a similar procedure. It is also useful to introduce the \emph{lattice translation} homomorphism $T_j : \mathcal{A}_{\{k\}}\rightarrow \mathcal{A}_{\{k+j\}}$, acting on any matrix $Q^{(k)}:= \idO_{\mathbb{Z}\setminus k}\otimes Q$ as $T_j (Q^{(k)}) = \idO_{\mathbb{Z}\setminus {j+k}}\otimes Q$.

Together with the usual operator norm, it is also useful to define two other semi-norm over $\mathcal{A}_{\N}$.  The first is called the \emph{local semi-norm}, defined for all $n\in \N$ as:
\begin{align}
	\|Q\|_n :=\inf_{Q_n\in \mathcal{A}_{[1,n]}} \|Q-Q_n\|\,.\label{eq:seminorm}
\end{align}
This measures the distance of $Q$ from the set of observables localized in $\mathcal{A}_{[1,n]}$. Since the latter is finite dimensional, the infimum always has at least one representative, which we denote by ${\widetilde Q}_n$, i.e., an operator satisfying $\|{\widetilde Q}_n-Q\| =\|Q\|_n$. We also define the \emph{spectral diameter semi-norm} to be:
\begin{align}
	\|Q\|_{sp} := \max {\rm spec}(Q) - \min {\rm spec}(Q)\,,\label{eq:seminormSpectDiam}
\end{align}
which will be used to quantify how far $Q$ is from the identity operator (since $\|\idO\|_{sp} =0$ is the only zero of the semi-norm). Finally, in order to keep the notation clean, we introduce $\lesssim$ for inequalities that hold up to a multiplicative constant, i.e.,
\begin{align}
	x\lesssim y \qquad\implies\qquad \exists \,C \,|\, x \leq C y\,.
\end{align}

	\section{Complex time evolution}\label{sec:complexTime}

We now provide a proof of Result~\ref{thm:analyticComplexEvEXP} and~\ref{thm:nonanalyticComplexEvPOLY}. Given the different scopes of the two theorems, we dedicate to each case a separate subsection.% The first states that the complex time evolution is entire for any exponentially decaying interactions. The latter that for the quasi-exponential case there exists a threshold temperature below which one cannot define the thermodynamic limit of the complex time evolution operator. 

\subsection{Analyticity of exponentially decaying interactions}\label{subsec:exp}

We prove that for any positive $\xi$  and $F(r) = \bigo{e^{-\xi r}}$, the complex time evolution is an analytic function of its parameters on the whole complex plane (Thm.~\ref{thm:timeEvDeco}). In doing so, we also find that it can be approximated (up to an exponentially small error) as a sum of three contributions: a finite sum of local terms, an error term coming from localizing the evolution, and one from truncating the infinite series (see Eq.~\eqref{eq:DeltaSplit}).

\begin{theorem}\label{thm:timeEvDeco}
	Assume an interaction satisfying ${F(r)\leq e^{-\xi (r-1)}}$ for some $\xi>0$ and $F(1)=1$. Let $q_\xi := 2/(1-e^{-\xi})\geq F_0$ and $p_\xi := e^{-\xi}$. Define $\mathcal{B}_\xi(z)$ to be the solution to the integral equation:
	\begin{align}
		\mathcal{B}_\xi(z)  = \exp\norbra{\frac{q_{\xi}^2}{2} \int_{0}^z \de s\; \mathcal{B}_\xi(p_\xi s)^2}\,.\label{eq:Bdef}
	\end{align}
	For any $[a,b]$, and any observable $Q$ with compact support we have that:
	\begin{align}
		\|\tau_z^{[a,b]}(Q) \| \leq\|Q\|\cdot \mathcal{B}_\xi(2|z|e^{2|z|q_\xi})^{2|{\rm supp}(Q)|}\,.\label{eq:tauEstimate}
	\end{align}
	Since $\mathcal{B}_\xi(z)$ is an entire function independent of the system size, this implies that $\tau_z^{[a,b]}(Q)$ is entire in the thermodynamic limit. Moreover, for any positive integer $m> 2\,|{\rm supp}(Q)|\log\mathcal{B}_\xi(2|z|e^{2e^2 |z| q_\xi+2} )$, there exist constants $C_1$ and $C_2$ not depending on $[a,b]$, so that the complex time evolution can be decomposed as 
	\begin{align}
		\tau_z^{[a,b]}(Q) = D_{m,z}^{[a,b]}(Q)+\Delta_{m,z}^{[a,b]}(Q) =B_{m,z}^{[a,b],R}(Q) + \Gamma_{m,z}^{[a,b],R}(Q) +  \Delta_{m,z}^{[a,b]}(Q)\,,\label{eq:DeltaSplit}
	\end{align}
	where $D_{m,z}^{[a,b]}(Q)$ can be expressed as the sum of nested commutators with at most $m$ elements, $B_{m,z}^{[a,b],R}(Q)$ has support within a distance $(m\cdot R)$ of the support of $Q$, and $\Delta_{m,z}^{[a,b]}(Q)$ and $\Gamma_{m,z}^{[a,b],R}(Q)$ satisfy the bounds:
	\begin{align}
		\|\Delta_{m,z}^{[a,b]}(Q)\| &\leq  \|Q\| \cdot C_1\, e^{-m}\,;\label{eq:DeltaBound}
		\\
		\Norm{\Gamma_{m,z}^{[a,b],R}(Q)} &\leq \|Q\| \cdot C_2 e^{-\xi R/2} \,.\label{eq:GammaDecay}
	\end{align}
\end{theorem}

\begin{proof}
	Without loss of generality, let us assume that $a\leq 0 <b$, and let us expand $\tau_z^{[a,b]}(Q)$ as a sum of nested commutators:
	\begin{align}
		\tau_z^{[a,b]}(Q) = \sum_{n=0}^{\infty} \; \frac{(iz)^n}{n!}\,C^n_{H_{[a,b]}}(Q)\,,\label{eq:commutatorSeries}
	\end{align}
	where $C^n_{H_{[a,b]}}(Q) = \sum_{\substack{x_1,\dots,x_n\\y_1,\dots,y_n}}F(|x_n-y_n|)\dots F(|x_1-y_1|)[h_{x_n,y_n}[h_{x_{n-1},y_{n-1}},\dots [h_{x_1,y_1}, Q]]]$ (notice $x_i<y_i$). For simplicity, let us assume that $Q$ has support only at the origin. Then, each term of $C^n_{H_{[a,b]}}(Q)$ is non-zero if and only if the associated sequence $\{x_1,\dots,x_n, y_1,\dots,y_n\}$ corresponds to a connected cluster starting at the origin. In particular, the operator norm of $\tau_z^{[a,b]}(Q) $ can be controlled as:
	\begin{align}
		\|\tau_z^{[a,b]}(Q)\| \leq \sum_{n=0}^{\infty} \; \frac{|z|^n}{n!}\,\|C^n_{H_{[a,b]}}(Q)\| \leq \|Q\|\sum_{n=0}^{\infty}\;\frac{(2|z|)^n }{n!}T_n\,,\label{eq:19}
	\end{align}
	where $T_n$ is the weighted sum of all the trajectories of $n$ steps, defined through the iterative process:
	\begin{enumerate}
		\item at time-step $n=0$ let the \emph{active set} be given by $S:=\{0\}$;
		\item at any time $n>0$, choose one of the points from $x\in S$, any direction $v\in\{-1, +1\}$, and an arbitrary length $r$. This contributes with a multiplicative weight $F(r)$ to the trajectory. Moreover, if $(x+v r)\notin S$, add it to the active set $S$ before passing to the next time-step.
	\end{enumerate}
	Define $\mathcal{T}(z)$ to be the generating function of $T_n$, meaning that $\mathcal{T}(z) := \sum_{n=0}^{\infty} \frac{z^n}{n!} T_n$. Then, Eq.~\eqref{eq:19} takes the compact form:
	\begin{align}
		\|\tau_z^{[a,b]}(Q)\| \leq\|Q\| \,\mathcal{T}(2|z|)\,.\label{eq:20b}
	\end{align}
	We provide an upper-bound on $\mathcal{T}(z)$ by introducing a dominating process for $T_n$ in which the weight for each trajectory is greater or equal than the one in the original process. To this end, notice that we can equivalently compute $T_n$ by grouping together all the trajectories that generate the same sequence of active sets $\{S_0, \dots , S_n\}$, with $S_0 =S$. 
	
	Then, we distinguish between \emph{activation steps} (the ones for which $S_{n} \neq S_{n-1}$) and \emph{stay moves} (all the other cases). In the first case, let $x$ be the single element in $S_{n}\setminus S_{n-1}$. The transition weight is upper-bounded by:
	\begin{align}
		\sum_{y \in S_{n-1}} F(d(x, y)) \leq  2\sum_{r = d(x, S_{n-1})}^{\infty}  F(r) = 2\, \mathcal{R}(d(x, S_{n-1})-1) \leq \frac{2 e^{-\xi (d(x, S_{n-1})-1)}}{1-e^{-\xi}}\,,\label{eq:20}
	\end{align}
	where $d(x, S)$ denotes the distance of a point from a set and $\mathcal{R}$ the function defined in Eq.~\eqref{eq:Fconstants}, and we used the fact that on the line there are at most two points at a fixed distance from a point, and then used the assumption on $F(r)$ to give an upper-bound to the sum. In the interest of space, let us introduce the two constants $p_\xi := e^{-\xi}$ and $q_\xi := 2/(1-e^{-\xi})$. 
	
	In  the case of a stay move, it holds that $S_n = S_{n-1}$, so the total transition weight can be upper-bounded as:
	\begin{align}
		\sum_{x,y\in S_{n}} F(d(x,y))\leq 2(|S_n|-1) \sum_{r=1}^\infty F(r) = 2(|S_n|-1) F_0 \leq q_\xi (|S_n|-1) \,.\label{eq:21}
	\end{align}
	For any set $S_n$ on the line, there are at most $(|S_n|-1)$ edges at a distance $r$ (this bound is saturated for $S_n$ consisting of equidistant points). Summing over all possible distances and taking into account the fact that each edge can be traversed in either direction gives the result.
	
	The bounds in Eq.~\eqref{eq:20} and Eq.~\eqref{eq:21} justify the definition of the following dominating process:
	\begin{enumerate}
		\item at time-step $n=0$ let the active set be given by $S_0:=\{0\}$; 
		\item at time-step $n=1$, pick an arbitrary $x$ with weight $q_\xi (p_\xi)^{x-1}$ and define $S_1 := \{0, x\}$;
		\item at time-step $n>1$ choose either an activation move or a stay move. In the first case, pick any $x\notin S_{n-1}$, and add the transition $S_{n-1}\rightarrow S_{n}:= S_{n-1}\cup \{x\}$ with weight $q_\xi (p_\xi)^{(d(x,S_{n-1})-1)}$; in the latter, define $S_{n}= S_{n-1}$ with weight $q_{\xi}(|S_n|-1)$.
	\end{enumerate}
    \begin{figure}
		\centering
		\includegraphics[width=1\linewidth]{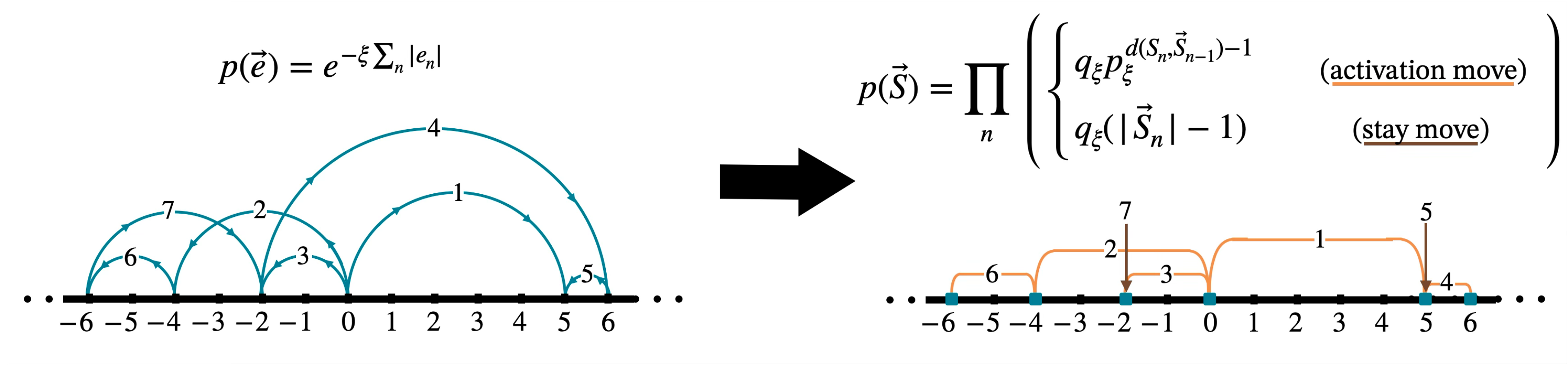}
		\caption{Depiction of the original process and of the dominating process. In the first case, at each time-step, one needs to pick an root point in the active set, and a landing point anywhere on the line. After each transition, one updates the active set by adding the landing point, if not previously included. Trajectories are given by a sequence of ordered pairs $\vec{e}=\{e_i\}$, and their total weight is just given by the product of each exponential weight. Two trajectories can differ even if they are defined on the same set of points. In the example above, $e_7 = \{-6,-2\}\neq \{-2,-6\}$, so each accounts for a different realization. On the other hand, in the case of the dominating process at each times-step one chooses either an activation step or a stay move. In the first case, one adds a new point to the active set, with a weight that only depends on its distance from the set. In the latter, one chooses any active points with a weight proportional to the size of the active set. There is a key simplification that makes this process more treatable: since the origin is always active, this shields the interactions between the positive and the negative half-line. Indeed, each weight on the right will be independent of any points present on the left, as $0$ will always be closer than any negative number.}
		\label{fig:domProc}
	\end{figure}
	Denote by $E_n$ the weighted sum of all possible trajectories of $n$ steps. By construction $T_n\leq E_n$. There are two main simplifications that make $E_n$ easier to compute: first, there is a clear distinction between activation moves and stay moves; second, contrary to $T_n$, for activation transitions one does not need to account for the root of the jump connecting the newly inserted point to the active set. Thanks to the first reason, we can rewrite $E_n$ exactly in terms of $A_n$, the weighted sum of all possible trajectories of $n$ steps in which each step is an activation transition. Indeed, suppose $k$ out of the $n$ steps are activation transitions. Then, every trajectory of this type has the form:
	\begin{align}
		(S_1,\overbrace{ S_1,\dots S_1}^{s_1}, S_2, \overbrace{S_2, \dots S_2}^{s_2}, S_3 \dots \dots S_{k-1} ,S_k, \overbrace{S_k \dots S_k}^{s_k})\,,
	\end{align}
	where $s_1+\dots +s_k = (n-k)$. Then, $E_n$ can be computed as:
	\begin{align}
		E_n = \sum_{k=1}^n\;\norbra{\sum_{s_1+\dots +s_k = (n-k)} (1^{s_1} \cdot 2^{s_2}\cdots k^{s_k} )\,q_\xi^{n-k}A_k} =  \sum_{k=1}^n\;\stirling{n}{k}q_\xi^{n-k} A_k\,,\label{eq:23}
	\end{align}
	where $\stirling{a}{b}$ denotes the Stirling numbers of the second kind (i.e., the number of ways of partitioning the set ${1,\dots, a}$ in exactly $b$ subsets), and we used a well-known identity relating it to the sum in the first equality. This simplifies the problem of upper-bounding general trajectories in $T_n$ to the much simpler estimate of $A_n$, which only comprises un-rooted activation steps.
	
	We can further simplify the expression of $A_k$. Introduce $A_k^{>}$ and $A_k^{>}(r)$ to be the weighted sum of, respectively, the set of trajectories from $A_k$ for which every new $x>0$, and the ones for which every $x\in\{1,\dots, r-1\}$ and $S_0 = \{0,r\}$. One could also define $A_k^{<}$ in a similar way but, given the symmetry of the problem, we have $A_k^{<}=A_k^{>}$. Then, every trajectory in $A_k$ can be constructed as follows: choose $j$ out of the $k$ time-steps to be associated with positive points, and the rest with negative ones. The trajectory restricted to these $j$ time-steps is a valid trajectory of $A_j^{>}$, and all of them can be obtained in this way. This gives the equality:
	\begin{align}
		A_k = \sum_{j=0}^{k} \binom{k}{j} A_j^{>} A_{k-j}^{>}\,.
	\end{align}
	Moreover, we can recursively define $A_{j+1}^>$ in terms of $A_m^{>}(r)$ and $A_{m}^>$, with $m\leq j$. Indeed, suppose that the first step activates  $r$ (with weight $q_\xi(p_\xi)^{r-1}/2$). Then, each of the following steps is either contained in $x\in\{1,\dots, r-1\}$ or in $x\in\{r+1,\dots\}$. Choose $m$ time-steps to be of the first kind, and $j-m$ for the second. The weight of all the trajectories restricted to these $m$ time-steps is exactly $A_m^{>}(r)$ (notice that we need to assume $r\geq m+1$ in order to have enough insertion sites). Moreover, thanks to translation symmetry, the weight associated to the remaining $(j-m)$ time-steps is given by $A_{j-m}^{>}$. Then, putting everything together we obtain the recursive relation:
	\begin{align}
		A_{j+1}^{>} = \sum_{m=0}^j \binom{j}{m} A_{j-m}^{>} \sum_{r\geq m+1} q_\xi(p_\xi)^{r-1} A_m^{>}(r)\,.\label{eq:25}
	\end{align}
	
	In order to continue, we give a very simple upper-bound on $A_m^{>}(r)$.
	Given any trajectory from $A_m^{>}(r)$ we can uniquely assign each new point to either the \emph{left} or the \emph{right set} as follows: at time-step $0$ the left set is given by $\{0\}$ and the right set $\{r\}$; for each following time-step, every new point is assigned to the set that is closer; in case of ties, the new point goes to the right. Say there are $\ell+1$ points in the left set. Then, the trajectory restricted to the left time-steps is in $A_{\ell}^>(r/2)$; moreover, by translation symmetry the trajectory restricted to the right time-steps is in $A_{m-\ell}^>(r/2+1)$. In order for the two trajectories to originate from $A_m^{>}(r)$, there are additional constraints to be enforced to avoid overlaps. Dropping them gives:
	\begin{align}
		A_m^{>}(r) \leq \sum_{\ell =0}^m \binom{m}{\ell} A_{\ell}^{>}\norbra{\frac{r}{2}}A_{m-\ell}^{>}\norbra{\frac{r}{2}+1}\leq \sum_{\ell =0}^m \binom{m}{\ell} A_{\ell}^{>}A_{m-\ell}^{>}\,.\label{eq:26}
	\end{align}
	In this way, plugging this inequality back into Eq.~\eqref{eq:25}, we obtain the recurrence relation:
	\begin{align}
		A_{j+1}^{>} &\leq q_\xi\sum_{m=0}^j \sum_{\ell =0}^m \binom{j}{m}\binom{m}{\ell} A_{j-m}^{>}A_{\ell}^{>}A_{m-\ell}^{>} \sum_{r\geq m+1} (p_\xi)^{r-1}  = 
		\\
		&= \frac{q_{\xi}^2}{2}\sum_{m=0}^j \sum_{\ell =0}^m \binom{j}{(j-m),(m-\ell),\ell}p_\xi^{m}\,A_{j-m}^{>}A_{m-\ell}^{>}A_{\ell}^{>}\,.\label{eq:29}
	\end{align}
	Define $B_j$ to be the coefficients obtained from the recursion above by imposing equality, and define $\mathcal{B}_\xi(z) := \sum_{n=0}^\infty \frac{z^n}{n!} B_n$ to be the corresponding generating function. Reshuffling Eq.~\eqref{eq:29} we obtain the relation:
	\begin{align}
		\frac{B_{j+1}}{j!} = \frac{q_{\xi}^2}{2}\sum_{m=0}^j \frac{B_{j-m}}{(j-m)!}\sum_{\ell =0}^m p_\xi^{m}\,\frac{B_{m-\ell}}{(m-\ell)!}\frac{B_{\ell}}{\ell!}\,,\label{eq:30}
	\end{align}
	which corresponds to the differential equation for the generating function:
	\begin{align}
		\begin{cases}
			\mathcal{B}_\xi(0)=1\\
			\mathcal{B}_\xi'(z) = \frac{q_{\xi}^2}{2}\mathcal{B}_\xi(z) \mathcal{B}_\xi(p_\xi z)^2
		\end{cases}\,.\label{eq:BdiffEq}
	\end{align}
	We can implicitly solve the system above to obtain:
	\begin{align}
		\mathcal{B}_\xi(z)  = \exp\norbra{\frac{q_{\xi}^2}{2} \int_{0}^z \de s\; \mathcal{B}_\xi(p_\xi s)^2}\,.\label{eq:32}
	\end{align}
	Since $p_\xi |z|< |z|$, if we can prove that $\mathcal{B}_\xi(z)$ is analytic on a radius $R$ around the origin, we can use the relation above to prove analyticity for a radius $R/p_{\xi}$. Bootstrapping this argument, this would imply a proof that $\mathcal{B}_\xi(z)$ is entire. Then, upper-bounding $p_\xi$ in Eq.~\eqref{eq:30} by one, we obtain the differential equation:
	\begin{align}
		\widetilde{\mathcal{B}_\xi}'(z) = \frac{q_{\xi}^2}{2}\,\widetilde{\mathcal{B}_\xi}(z)^3\, \qquad\qquad\implies\qquad\qquad\widetilde{\mathcal{B}_\xi}(z) = \frac{1}{\sqrt{1-q_\xi^2 z}}\,,\label{eq:33}
	\end{align}
	which has a finite radius of convergence. Moreover, since $\widetilde{\mathcal{B}_\xi}(z)\geq \mathcal{B}_\xi(z)$, the latter also converges on the same region. Bootstrapping, we obtain that $\mathcal{B}_\xi(z)$ is entire.
	
	Now, in order to prove that $\mathcal{T}(z)$ is entire as well, notice that thanks to Eq.~\eqref{eq:23}, Eq.~\eqref{eq:25} and the fact that $T_n \leq E_n$, we have:
	\begin{align}
		\mathcal{T}(|z|) &= \sum_{n=0}^\infty \frac{|z|^n}{n!} T_n \leq \sum_{n=0}^\infty \frac{|z|^n}{n!}  \sum_{k=1}^n\;\stirling{n}{k}q_\xi^{n-k} A_k \leq 
		\\
		&\leq\sum_{n=0}^\infty \sum_{k=0}^n\; \frac{|z|^n}{n!} \binom{n}{k} (k q_\xi)^{n-k} A_k = \sum_{k=0}^\infty \sum_{\ell=0}^\infty\; \frac{(k|z| q_\xi)^{\ell}}{\ell!}  \frac{|z|^k A_k}{k!}=
		\\
		&=\sum_{k=0}^\infty \; \frac{(e^{|z|q_\xi}|z|)^k A_k}{k!} \leq \sum_{k=0}^\infty \sum_{j=0}^\infty \; \frac{(e^{|z|q_\xi}|z|)^k B_k}{k!}\frac{(e^{|z|q_\xi}|z|)^j B_j}{j!}\leq
		\\
		&\leq \mathcal{B}_\xi(e^{|z|q_\xi}|z|)^2\,,\label{eq:37}
	\end{align}
	where in the second line we upper-bounded the Stirling number in terms of the binomial, we changed variables in the sum and, in the following line, we used the definition of exponential, together with Eq.~\eqref{eq:25}. Since $\mathcal{B}_\xi(e^{zq_\xi}z)^2$ is entire, this proves the claim for $\mathcal{T}(z)$. Since the upper-bound in Eq.~\eqref{eq:37} is independent of the size of the chain, using Eq.~\eqref{eq:20b}, it implies\footnote{Equivalently, this follows from the fact that the error committed by truncating $\tau_z^{[a,b]}(Q)$ to $B_{m,z}^{[a,b],R}(Q) $ is uniform in $[a,b]$ and it decays with $m$ and $R$. Since $B_{m,z}^{[a,b],R}(Q) $ is defined on a finite-dimensional Hilbert space, it is automatically entire. Taking the limit gives the claim.} that the complex time evolution is an entire function in the thermodynamic limit for all $\xi>0$. 
	
	This proves Eq.~\eqref{eq:tauEstimate} to the case of $s := |{\rm supp}(Q)| =1$. For the general case we can directly lift the construction just presented as follows. Let $T_n^{(i)}$ be the set of all trajectories stemming from $i\in {\rm supp}(Q)$. Then, a simple upper-bound on $T_n$ (the number of trajectories associated to $s>1$) in this case is:
	\begin{align}
		T_n \leq \sum_{\substack{n_i\geq0\\n_1+\dots + n_s=n}} \binom{n}{n_1,\dots,n_s} \prod_{i=1}^s \; T_{n_i}^{(i)} \,,
	\end{align}
	which directly translates into the inequality at the level of generating function:
	\begin{align}
		\mathcal{T}(|z|)\leq (\mathcal{T}^{(i)}(|z|) )^s\leq \mathcal{B}_\xi(e^{|z|q_\xi}|z|)^{2s}\,,\label{eq:41}
	\end{align}
	proving Eq.~\eqref{eq:tauEstimate}. 
    
    Finally, we can use Eq.~\eqref{eq:41} and Eq.~\eqref{eq:32} to estimate the convergence of the commutator series. Let us split the complex time evolution as:
	\begin{align}
		\tau_z^{[a,b]}(Q) = \sum_{n=0}^{m} \; \frac{(iz)^n}{n!}\,C^n_{H_{[a,b]}}(Q) + \Delta_m(z)\,,\label{eq:39}
	\end{align}
	where $\Delta_m(z)$ is implicitly defined as the rest of the series. The operator norm of $\Delta_m(z)$ can be upper-bounded as:
	\begin{align}
		\|\Delta_m(z)\| \leq \|Q\|\sum_{n=m+1}^{\infty} \; e^{-2n}\frac{(2e^2|z|)^n}{n!}T_n \leq e^{-(m+1)} \norbra{e^{-(m+1)}\mathcal{B}_\xi(2|z|e^{2e^2 M|z| q_\xi+2} )^{2s}}\,,
	\end{align}
	where in the last step we isolated the factor $e^{-2(m+1)}$, and then extended the sum to all integers, giving back $\mathcal{B}_\xi(z)$. This proves exponential convergence for every $m> 2s\log\mathcal{B}_\xi(2|z|e^{2e^2 |z| q_\xi+2} )$, proving Eq.~\eqref{eq:DeltaBound} (this condition is only needed to upper-bound the quantity inside of the parenthesis above by a constant).
	
	We identify the sum in Eq.~\eqref{eq:39} with $D^{[a,b]}_{m,z}(Q)$. Moreover, we can decompose each nested commutator as $C^n_{H_{[a,b]}}(Q) := C^{n,R}_{H_{[a,b]}}(Q) +\overline{C}^{n,R}_{H_{[a,b]}}(Q)$, where $C^{n,R}_{H_{[a,b]}}(Q)$ denotes the nested commutator for which each interaction term connects points that are at most $R$ sites apart. This allows the rewriting of $D^{[a,b]}_{m,z}(Q)$ as:
	\begin{align}
		D^{[a,b]}_{m,z}(Q) = \norbra{\sum_{n=0}^{m} \; \frac{(iz)^n}{n!}\,C^{n,R}_{H_{[a,b]}}(Q) }+\norbra{\sum_{n=0}^{m} \; \frac{(iz)^n}{n!}\,\overline{C}^{n,R}_{H_{[a,b]}}(Q) } =: B_{m,z}^{[a,b],R}(Q) + \Gamma_{m,z}^{[a,b],R}(Q)\,,
	\end{align}
	where we implicitly defined $B_{m,z}^{[a,b],R}(Q)$ and $\Gamma_{m,z}^{[a,b],R}(Q)$. By construction, $B_{m,z}^{[a,b],R}(Q)$ has support on sites that are at a distance of at most $(m\cdot R)$ from the support of $Q$. On the other hand, we can upper-bound the operator norm of $\Gamma_{m,z}^{[a,b],R}(Q)$ as described in what follows. 
    
    First, we restrict to the case in which $Q$ has support on a single site. Define $T^{\xi,R}_{n}$ to be the weighted sum of all trajectories from $T_n^{\xi}$ that have at least one jump longer than $R$ (here $T_n^{\xi}=T_n$, so to highlight the dependency on the parameter $\xi$). Let $w_\xi(\tau)$ be the weight associated to the trajectory $\tau$, and $L_\tau$ be the sum of the lengths of each jump from $\tau$. Then, for any $0<\xi'<\xi$ it holds that:
	\begin{align}
		w_\xi(\tau) \leq w_{\xi'}(\tau)\,.
	\end{align}
	Moreover, if $\tau$ has at least one jump of length $R+1$ it satisfies:
	\begin{align}
		w_\xi(\tau) \leq e^{-(\xi-\xi') R} w_{\xi'}(\tau)\,,
	\end{align}
	where we singled out the long jump and used the relation $e^{-\xi R} = e^{-(\xi-\xi')R} e^{-\xi' R}$.
	Since all the trajectories in $\Gamma_{m,z}^{[a,b],R}(Q)$ have at least one jump longer than $R+1$, we can upper-bound:
	\begin{align}
		\|\Gamma_{m,z}^{[a,b],R}(Q)\| &\leq \|Q\|\sum_{n=0}^{m} \; \frac{(2|z|)^n}{n!}\,T^{\xi,R}_{n} \leq e^{-(\xi-\xi') R}\|Q\|\sum_{n=0}^{\infty} \; \frac{(2|z|)^n}{n!}\,T^{\xi'}_{n} \leq\label{eq:47}
		\\
		&\leq e^{-(\xi-\xi') R}\|Q\| \mathcal{B}_{\xi'}(2|z|e^{2|z|q_{\xi'}})^2\,.\label{eq:48}
	\end{align}
	Choosing $\xi' = \xi/2$ gives Eq.~\eqref{eq:GammaDecay} for a single-site observable $Q$. To prove the general case, notice that we can interpret the first sum in Eq.~\eqref{eq:47} as the difference between two generating functions truncated at order $m$, namely $\mathcal{T}(z)$ and $\mathcal{T}_R(z)$. That is, the generating function of all trajectories with jumps of length at most $R$. Then, for general observables, we have:
	\begin{align}
		\mathcal{T}(|z|) - \mathcal{T}_R(|z|) \leq (\mathcal{T}^{(i)}(|z|))^s - (\mathcal{T}^{(i)}_R(|z|))^s \leq s(\mathcal{T}^{(i)}(|z|))^{s-1} \norbra{\mathcal{T}^{(i)}(|z|)-\mathcal{T}^{(i)}_R(|z|)} 
	\end{align}
	where we denoted by $\mathcal{T}^{(i)}(z)$ and $\mathcal{T}^{(i)}_R(z)$  be the generating function associated to only trajectories starting from site $i\in {\rm supp}(Q)$, and used the fact that $\mathcal{T}^{(i)}_R(|z|)\leq \mathcal{T}^{(i)}(|z|)$. Then, using Eq.~\eqref{eq:48} and the estimate in Eq.~\eqref{eq:37} gives:
	\begin{align}
		\|\Gamma_{m,z}^{[a,b],R}(Q)\|\leq e^{-(\xi-\xi') R}\|Q\| \mathcal{B}_{\xi'}(2|z|e^{2|z|q_{\xi'}})^{2s}\,,
	\end{align}
	proving the claim.
\end{proof}

\begin{remark}
	By sending $\xi\rightarrow\infty$ one recovers the case of a finite-range model with nearest-neighbor interactions~\cite{bouch2015complex, avdoshkin2020euclidean}.Since the only activation steps can happen at the endpoints, $T_n = E_n$,  and $F(r)=0$ unless $r=1$. This gives the equality in Eq.~\eqref{eq:20} and Eq.~\eqref{eq:21} by setting $q_\xi = 2$, $p_\xi=0$ (with the convention $p_\xi^0 = 1$). In this case $A_k=2^k $ (and $A_j^{>}=1$, since there is only one positive end-point), and Eq.~\eqref{eq:23} gives $T_n = 2^n B_{n}$. This recovers the result from~\cite{bouch2015complex, avdoshkin2020euclidean}. Moreover, we can also explicitly solve Eq.~\eqref{eq:BdiffEq} for $\mathcal{B}_\xi(z)$, obtaining $\mathcal{B}_\infty(z) = e^{z}$. Then, with this choice, the condition on $m> 2\log\mathcal{B}_\xi(2|z|e^{2e^2 |z| q_\xi+2} ) =4 |z| \exp(4e^2 |z|+2)$ qualitatively matches the estimate from~\cite{bouch2015complex}, i.e., $m> \exp(480 e^2 |z|)$.
\end{remark}

\begin{remark}
	Even if our proof explicitly used the assumption that the interaction is  $2$-body, one can lift this result to the complex time evolution of exponentially decaying $k$-bodies potentials. We defer this argument to App.~\ref{app:kBodiesExp}.
\end{remark}

\begin{remark}
	Consider a quasi-exponentially decaying function $F(r) = \bigo{\exp\norbra{-\xi r^{\varepsilon}}}$, with $0<\varepsilon<1$.  Then, we can repeat the construction for the dominating process by changing Eq.~\eqref{eq:20} and Eq.~\eqref{eq:21} to:
	\begin{align}
		\sum_{y \in S_{n-1}} F(d(x, y)) &\leq 2\norbra{q_{\xi,\varepsilon}\,
			d(x, S_{n-1})^{1-\varepsilon}e^{-\xi (d(x, S_{n-1})^\varepsilon-1)}}\,;
		\\
		\sum_{x,y\in S_{n}} F(d(x,y))&\leq 2 \,q_{\xi,\varepsilon}(|S_n|-1) \,,
	\end{align}
	where $q_{\xi, \varepsilon}>0$ is chosen to be large enough for the first inequality to hold for any distance.
	This allows us to identify $q_\xi\rightarrow 2q_{\xi,\varepsilon} $, but there is no quantity that takes the role of $p_\xi$. Then, Eq.~\eqref{eq:29} becomes:
	\begin{align}
		A_{j+1}^{>} &\leq 2q_{\xi,\varepsilon}\sum_{m=0}^j \sum_{\ell =0}^m \binom{j}{m}\binom{m}{\ell} A_{j-m}^{>}A_{\ell}^{>}A_{m-\ell}^{>} \sum_{r\geq m+1}  (r)^{1-\varepsilon} e^{-\xi (r^\varepsilon-1)}= 
		\\
		&= q_{\xi,\varepsilon}\widetilde{q}_{\xi,\varepsilon}\sum_{m=0}^j \sum_{\ell =0}^m \binom{j}{(j-m),(m-\ell),\ell}w_m\,A_{j-m}^{>}A_{m-\ell}^{>}A_{\ell}^{>}\,,\label{eq:50}
	\end{align}
	where we introduced the function $w_m$ defined as:
	\begin{align}
		\sum_{r\geq m+1}
		r^{1-\varepsilon}e^{-\xi (r^\varepsilon-1)}
		&\leq	\frac{\widetilde q_{\xi,\varepsilon}}{2} w_m := 
		\frac{\widetilde q_{\xi,\varepsilon}}{2}
		(m+1)^{2-2\varepsilon}
		e^{-\xi(m+1)^\varepsilon} \,,
	\end{align}
	where $\widetilde{q}_{\xi,\varepsilon}$ is chosen to be large enough for the inequality to hold for any $m$.
	Eq.~\eqref{eq:50} should be compared with the appearance of $p_\xi^{m}$ in Eq.~\eqref{eq:29}. Imposing equality in this case does not define the coefficients of an entire function. Indeed, Eq.~\eqref{eq:30} translates to:
	\begin{align}
		\frac{B_{j+1}}{j!} = q_{\xi,\varepsilon}\widetilde{q}_{\xi,\varepsilon}\sum_{m=0}^j \frac{B_{j-m}}{(j-m)!}\sum_{\ell =0}^m w_m\,\frac{B_{m-\ell}}{(m-\ell)!}\frac{B_{\ell}}{\ell!}\,.\label{eq:49b}
	\end{align}
	Since $\sup_m w_m< \infty$, the generating function satisfies $\mathcal{B}_{\xi,\varepsilon}(z)\leq\widetilde{\mathcal{B}}_{\xi,\varepsilon}(z)$, where $\widetilde{\mathcal{B}}'_{\xi,\varepsilon}(z) = (\sup_m w_m)q_{\xi,\varepsilon}\widetilde{q}_{\xi,\varepsilon} \widetilde{\mathcal{B}}_{\xi,\varepsilon}(z)^3$. We can show that:
	\begin{align}
		\limsup_{n\rightarrow\infty} \left|b_n\right|^{1/n} >0\,,\label{eq:50b}
	\end{align}
	where $b_n := \frac{B_n}{n!}$. Applying Cauchy-Hadamard theorem, this implies a finite radius of convergence. Indeed, setting $j=2N$ in Eq.~\eqref{eq:49b}, and retaining only the terms $m=N$ and $\ell \in\{0,N\}$ from the sum, we have:
	\begin{align}
		(2N+1)b_{2N+1} \geq 2{q_{\xi,\varepsilon}\widetilde{q}_{\xi,\varepsilon}} (N+1)^{2-2\varepsilon} e^{-\xi (N+1)^\varepsilon}b_N^2\label{eq:51}
	\end{align}
	where we used the fact that $b_0=1$. Choose the sequence $N_k := 2^{k+1}-1$. Notice that $N_{k+1}\equiv 2 N_k +1$. Then, we can rewrite Eq.~\eqref{eq:51} as:
	\begin{align}
		b_{N_{k+1}} \geq {q_{\xi,\varepsilon}\widetilde{q}_{\xi,\varepsilon}} 2^{(1-2\varepsilon)(k+1)} e^{-\xi 2^{\varepsilon(k+1)}}b_{N_k}^2 \,,
	\end{align}
	where we implicitly used $(N+1)/(2N+1) \geq  1/2$.
	Solving the iteration gives:
	\begin{align}
		b_{N_k} \geq b_1^{2^k}
		\norbra{{q_{\xi,\varepsilon}\widetilde{q}_{\xi,\varepsilon}}}^{N_{k-1}}
		2^{(1-2\varepsilon)(N_k-(k+1))}\exp\left[
		-\xi\,
		\frac{
			2^{k+\varepsilon-1}
			\left(1-2^{-(1-\varepsilon)k}\right)
		}{
			1-2^{-(1-\varepsilon)}
		}
		\right]\,.\label{eq:53}
	\end{align}
	Then, taking the limit in Eq.~\eqref{eq:50b} gives:
	\begin{align}
		\limsup_{n\to\infty}|b_n|^{1/n}
		&\geq \liminf_{k\to\infty}b_{N_k}^{1/N_k} \geq
		b_1^{1/2}
		\norbra{{q_{\xi,\varepsilon}\widetilde{q}_{\xi,\varepsilon}}}^{1/2}
		2^{1-2\varepsilon}
		\exp\left[
		-\xi\,
		\frac{2^{\varepsilon-2}}
		{1-2^{-(1-\varepsilon)}}
		\right]
		>0\,,
	\end{align}
	 proving the claim. This shows where our method fails, but it is not enough to conclude that $\mathcal{T}(z)$ or the complex time evolution are not entire. In the next subsection we prove that this is not just a by-product of the proof, but rather a genuine obstruction.
\end{remark}

\subsection{Non-analyticity of quasi--exponentially decaying interactions}\label{subsec:poly}

In analogy with the work of Bouch on two-dimensional lattice Hamiltonians~\cite{bouch2015complex}, we prove the non-entireness of the complex time evolution: first, we show that the cluster expansion does not converge (Thm.~\ref{thm:nonAnalyticityT}); then, we provide an explicit construction of a Hamiltonian for which $\tau_z^{[a,b]}(Q)$ is not defined in the thermodynamic limit for low enough temperature. We refer to the cluster expansion as the series using the coefficients $T_n$ in Eq.~\eqref{eq:19}, which we report here for convenience:
\begin{align}
	\|\tau_z^{[a,b]}(Q)\| \leq \sum_{n=0}^{\infty} \; \frac{|z|^n}{n!}\,\|C^n_{H_{[a,b]}}(Q)\| \leq \|Q\|\sum_{n=0}^{\infty}\;\frac{(2|z|)^n }{n!}T_n\,.\label{eq:54}
\end{align}
Then, our first result is:
\begin{theorem}\label{thm:nonAnalyticityT}
	Assume an interaction satisfying $F(r)= \exp\norbra{-\xi r^{\varepsilon}}$ for some $\xi>0$ and $0<\varepsilon<1$. Let $Q$ be an observable with compact support, let $[a,b]$ be a finite interval, and $T_n$ be the coefficient of the cluster expansion of $\tau_z^{[a,b]}(Q)$, as defined in Eq.~\eqref{eq:54}. Denote by $\mathcal{T}_{\xi,\varepsilon}(z)$  the generating function for $T_n$. Then, we have that:
	\begin{enumerate}
		\item the complex time evolution is analytic in the thermodynamic limit on the disk $\norbra{\frac{4\Gamma(1/\varepsilon)|z|}{\varepsilon\,\xi^{1/\varepsilon}}}<1$, where $\Gamma(z)$ is the Gamma function. Moreover, there exist constants $C_1$, $C_2$ and $C_3$ independent of the system size, such that $\tau_z^{[a,b]}(Q)$ can be decomposed as:\label{it:poly1}
		\begin{align}
			\tau_z^{[a,b]}(Q) =B_{m,z}^{[a,b],R}(Q) + \Gamma_{m,z}^{[a,b],R}(Q) +  \Delta_{m,z}^{[a,b]}(Q)\,,
		\end{align}
		where $B_{m,z}^{[a,b],R}(Q)$ stays within a distance $(m\cdot R)$ of the support of $Q$, whereas $\Delta_{m,z}^{[a,b]}(Q)$ and $\Gamma_{m,z}^{[a,b],R}(Q)$ satisfy the bound:
		\begin{align}
			\|\Delta_{m,z}^{[a,b]}(Q)\| &\leq \|Q\| \cdot C_1\, e^{-m \,C_2}\,;\label{eq:DeltaBound2}
			\\
			\Norm{\Gamma_{m,z}^{[a,b],R}(Q)} &\leq  \|Q\| \cdot C_3\, R^{1-\varepsilon} e^{-\xi R^\varepsilon}\,.\label{eq:GammaDecay2}
		\end{align}
		\item the function $\mathcal{T}_{\xi,\varepsilon}(z)$  is not entire in the thermodynamic limit for any $\xi>0$ and $0<\varepsilon<1$. \label{it:poly2}
	\end{enumerate}
\end{theorem}

\begin{proof}
	\underline{Item~\ref{it:poly1}:} For the moment, restrict to the case in which $Q$ has single-site support. We begin by proving that $\tau_z^{[a,b]}(Q)$ has a finite radius of convergence. First, notice that:
	\begin{align}
		\sum_{r=1}^\infty F(r) \leq \int_0^{\infty}\de x\; e^{-\xi x^\varepsilon} = \frac{\Gamma(1/\varepsilon)}{\varepsilon\,\xi^{1/\varepsilon}} =: C_{\xi,\varepsilon}\,.\label{eq:60}
	\end{align}
	Then, we can give the simple overestimation $T_n\leq \norbra{2C_{\xi,\varepsilon}}^n n!$, by using Eq.~\eqref{eq:60} and over-counting the number of active points before the $n$-th transition to be exactly $n$. This proves the estimate. Then, it holds that:
	\begin{align}
		\|\tau_z^{[a,b]}(Q)\| \leq \|Q\|\sum_{n=0}^{\infty}\;\norbra{4C_{\xi,\varepsilon}|z|}^n\,.\label{eq:67b}
	\end{align}
	The series is convergent for $\norbra{\frac{4\Gamma(1/\varepsilon)|z|}{\varepsilon\,\xi^{1/\varepsilon}}}<1$, which improves the bounds on the convergence radius from \cite{sanchez-segovia_high-temperature_2025}. Moreover, we can truncate the series and obtain an error:
	\begin{align}
		\sum_{n=m+1}^{\infty}\;\norbra{4C_{\xi,\varepsilon}|z|}^n =\frac{e^{-(m+1)\log\norbra{\frac{1}{4C_{\xi,\varepsilon}|z|}}}}{1- 4C_{\xi,\varepsilon}|z|}\,.
	\end{align}
	This proves Eq.~\eqref{eq:DeltaBound2}. On the other hand, in analogy with the previous section, we can decompose each nested commutator as $C^n_{H_{[a,b]}}(Q) := C^{n,R}_{H_{[a,b]}}(Q) +\overline{C}^{n,R}_{H_{[a,b]}}(Q)$, where $C^{n,R}_{H_{[a,b]}}(Q)$ denotes the nested commutator for which each interaction term connects points that are at most $R$ sites apart. With this notation, we define:
	\begin{align}
		\Gamma_{m,z}^{[a,b],R}(Q) =\norbra{\sum_{n=0}^{m} \; \frac{(iz)^n}{n!}\,\overline{C}^{n,R}_{H_{[a,b]}}(Q) } \,.
	\end{align}
	Denote by $T^{\xi,\varepsilon,R}_{n}$ the weighted sum of all possible trajectories in the corresponding cluster expansion. Since at least one of the jump has weight at most $\widetilde{q}_{\xi,\varepsilon} R^{1-\varepsilon} e^{-\xi R^\varepsilon}$, we have that $T^{\xi,\varepsilon,R}_{n}\leq n\widetilde{q}_{\xi,\varepsilon}R^{1-\varepsilon} e^{-\xi R^\varepsilon}(2C_{\xi,\varepsilon})^{n-1} n!$ (the additional combinatorial factor $n$ comes from choosing the position of the long jump). This gives:
	\begin{align}
		\|\Gamma_{m,z}^{[a,b],R}(Q)\| \leq \frac{\widetilde{q}_{\xi,\varepsilon}}{C_{\xi,\varepsilon}} R^{1-\varepsilon} e^{-\xi R^\varepsilon}\|Q\|\sum_{n=0}^{m}\;n(4C_{\xi,\varepsilon}|z|)^n  \leq  R^{1-\varepsilon} e^{-\xi R^\varepsilon}\|Q\| \frac{\widetilde{q}_{\xi,\varepsilon}(4C_{\xi,\varepsilon}|z|)}{C_{\xi,\varepsilon}(1-(4C_{\xi,\varepsilon}|z|))^2}\,.
	\end{align}
	This proves Eq.~\eqref{eq:GammaDecay2}. The case of $Q$ with general finite support can be proven by similar arguments as the ones in Thm.~\ref{thm:timeEvDeco}.
	
	\begin{figure}
		\centering
		\includegraphics[width=1\linewidth]{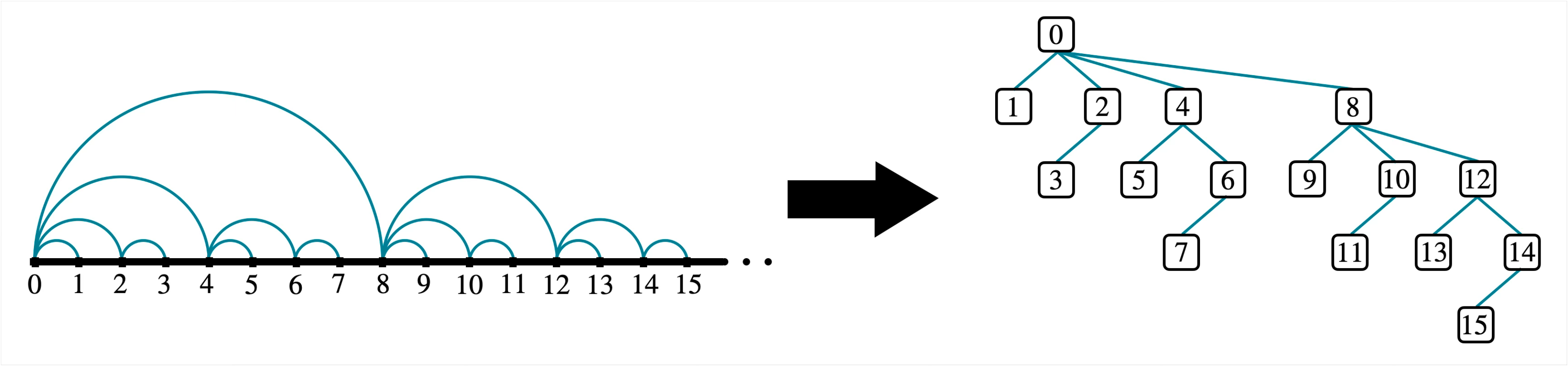}
		\caption{Exemplification of the tree construction needed for our example for $k=4$. All the integers from $0$ to $2^{k}-1$ become activated, and each is connected by at most $k$ vertices to the origin.}
		\label{fig:tree}
	\end{figure}
	
	\underline{Item~\ref{it:poly2}:} In order to prove the claim, we construct a subgroup of trajectories from $T_n$ for which we can prove a factorial scaling. This demonstrates that the estimate used for the proof of item~\ref{it:poly1} is essentially optimal. We only focus on the case in which $n_k = 2^{k}-1$, and we define a tree $G_k$ iteratively in $k$ steps as follows: we start with $0$ as the root of the process; then, at step $\ell$, we translate a copy of the tree by $2^{\ell-1}$ and we connect the base point to $0$ (see Fig.~\ref{fig:tree}). This gives a tree rooted at the origin which covers completely the range $\{0,\dots,n_k\}$. It also means that each step is an activation move. 
	
	We are going to focus only on trajectories that have edges from $G_k$. By construction, they all have the same weight, which we denote by $w_k$. In order to compute it, notice that thanks to the symmetry of $G_k$, we have that:
	\begin{align}
		w_1 = e^{-\xi}\,; \qquad\qquad\qquad\qquad w_{k+1}= \exp\norbra{-\xi 2^{\varepsilon k}} w_k^2\,.
	\end{align}
	Solving the recursion gives:
	\begin{align}
		w_k &= \exp\norbra{-\xi \,\sum_{j=0}^{k-1} \; 2^{k-j-1} 2^{j\varepsilon}} =  \exp\norbra{-\xi \,2^{k-1}\norbra{ \frac{1-2^{-(1-\varepsilon)k}}{1-2^{-(1-\varepsilon)}}}} 
		\\
		&=\exp\norbra{-\xi \,\norbra{ \frac{(n_{k}+1)-(n_{k}+1)^{\varepsilon}}{2(1-2^{-(1-\varepsilon)})}}}\,,
	\end{align}
	where in the last step we used the fact that $n_k+1 = 2^k$ to simplify the expression. Let us also introduce the constant $c_\varepsilon := \norbra{2(1-2^{-(1-\varepsilon)})}^{-1}$. 
	Then, the only remaining issue is the combinatorial factor associated to the ways in which $G_k$ can be constructed. Following \cite{bouch2015complex}, we apply the tree hook length formula (Lemma 6.2 in~\cite{bouch2015complex}), which gives an exact counting of the ways of constructing a tree. Let $\{v_0, v_1, \dots, v_n\}$ be the vertices in a tree, with $v_0$ the root, and denote by $s(v)$ the number of vertices that appear below $v$ (counting itself). Then, the tree hook length formula states that the ways of constructing the tree are exactly:
	\begin{align}
		\frac{n!}{\prod_{v \neq v_0} s(v)}\,.\label{eq:treeHook}
	\end{align}
	Once again, the special structure of $G_k$ allows us to compute inductively the quantity in the denominator, which we denote by $W_k$. In this case we obtain the relation:
	\begin{align}
		W_1 =1\,;\qquad\qquad\qquad\qquad W_{k+1}= 2^k W_k^2\,,
	\end{align}
	since in $G_{k+1}$ there are two copies of $G_k$, with the additional contribution coming from the translated root, namely $s(2^{k-1})=2^{k-1}$. Similarly to Eq.~\eqref{eq:treeHook}, solving the recursion gives $W_k = 2^{n_k-k}$.
	
	Then, putting everything together we obtain that:
	\begin{align}
		T_{n_k} > n_k!\norbra{\frac{1}{2^{n_k-k}}\exp\norbra{-\xi c_\varepsilon \,\norbra{ (n_{k}+1)-(n_{k}+1)^{\varepsilon}}}}\,,\label{eq:65}
	\end{align}
	which implies that:
	\begin{align}
		\limsup_{k\rightarrow\infty}\, \left|\frac{T_{n_k}}{n_k!}\right|^{1/n_k} \geq \limsup_{k\rightarrow\infty}\,2^{-\frac{n_k-k}{n_k}}\exp\norbra{-\xi c_\varepsilon\,\norbra{ \frac{(n_{k}+1)-(n_{k}+1)^{\varepsilon}}{n_k}}} = \frac{e^{-\xi c_\varepsilon}}{2}>0\,.
	\end{align}
	Thanks to the Cauchy-Hadamard theorem this implies that the radius of convergence $R_\mathcal{T}$ of $\mathcal{T}(z)$ is upper-bounded by $2e^{\xi c_\varepsilon}$. Together with the result from Item~\ref{it:poly1}, we also obtain  $(2 C_{\xi,\varepsilon})^{-1}\leq R_\mathcal{T}<2e^{\xi c_\varepsilon}$. This concludes the proof.
\end{proof}

This theorem implies that upper-bounding the complex time evolution through a cluster expansion gives a non-analytic result. Still, this does not rule out the existence of some cancellation mechanism that would allow for an analytic complex time evolution, while having a divergent upper-bound. As noted by Bouch~\cite{bouch2015complex}, this is exactly what needs to happen for real times (i.e., for $\tau_{t}^{[a,b]}(Q)$, with $t\in\RR$), since we know that unitary dynamics is defined in the thermodynamic limit. The fact that this is a genuine divergence is proved in the following:
\begin{theorem}\label{thm:nonAnalyticityH}
	Let $\mathcal{H}_{[a,b]} := \bigotimes_{x \in [a,b]} \mathcal{H}_x$ be the Hilbert space obtained by having a qubit in each site of the lattice (that is, $\mathcal{H}_x = \mathbb{C}^2$).
	Consider the family of Hamiltonians $H_{[a,b];\xi,\varepsilon}$:
	\begin{align}
		H_{[a,b];\xi,\varepsilon} = \sum_{\substack{j\geq 0, x \in [a,b]\\ x+ 2^j\in [a,b]}}\; e^{-\xi (2^j)^\varepsilon} V_{x, x+2^j}\,,\label{eq:HTree}
	\end{align}
	with the interaction Hamiltonian:
	\begin{align}
		V_{x,y} := \ketbra{1}{1}_x \otimes X_y +  X_x\otimes\ketbra{1}{1}_y\,,
	\end{align}
	where $X_x$ is the Pauli matrix $X_x = \ketbra{1}{0}_x +\ketbra{0}{1}_x$ on site $x$. Then, for any $\xi>0$, $0<\varepsilon<1$, there exists a compactly supported observable $Q$ for which the complex time evolution $\|\tau_z^{[a,b]}(Q)\|$ diverges in norm in the thermodynamic limit along the imaginary axis for $|\Im[z]|\geq 2 e^{\xi c_\varepsilon}$, where $c_\varepsilon := \norbra{2(1-2^{-(1-\varepsilon)})}^{-1}$.
\end{theorem}

\begin{proof}
	The proof of this fact is based on the simple observation that the operator norm of a matrix $M$ satisfies $\|M\|\geq |\!\sandwich{v}{M}{w}\!|$, for any two normalized vectors $\ket{v}$ and $\ket{w}$. Then, by carefully choosing $\ket{v}$ and $\ket{w}$, we can single out the same tree trajectories that were used in the proof of the previous theorem. This, together with the proof of the fact that the expansion of $\sandwich{v}{\tau_z^{[a,b]}(Q)}{w}$ only has positive coefficients along the positive imaginary line, gives the claim.
	
	Before doing so, let us explore how $V_{x,y}$ behaves on $\mathcal{H}_x\otimes\mathcal{H}_y$, namely:
	\begin{align}
		V_{x,y} \ket{00}_{x,y} = 0\,;\;\;\;\;\;\;\;\;\;\;\qquad&\qquad V_{x,y} \ket{01}_{x,y} =\ket{11}_{x,y}\,;\nonumber
		\\
		V_{x,y} \ket{10}_{x,y} = \ket{11}_{x,y}\,;\qquad&\qquad V_{x,y} \ket{11}_{x,y} = \ket{10}_{x,y}+\ket{01}_{x,y}\,.\label{eq:69}
	\end{align}
	For any subset $S\subseteq[a,b]$, let $\ket{S}$ be a vector in the computational basis, with $1$ exactly in the sites from $S$. Then, from Eq.~\eqref{eq:69} it follows directly that:
	\begin{align}
		V_{x,y} \ket{S} = \chi_S(x) \ket{(S\Delta y)} +\chi_S(y) \ket{(S\Delta x)}
	\end{align}
	where $\chi_S$ is the indicator function associated to the set $S$ and $\Delta$ denotes the flip operation. This shows the important feature that $V_{xy}$ only has positive coefficients when projected onto vectors in the computational basis.
	
	We are now ready to prove the claim. Let $[a_k,b_k] := [-2^{k},2^k]$, $Q:= X_0$, and let $\tilde z :=iz$ satisfy  $\tilde{z}={\rm Re}[\tilde{z}]>0$. Also choose $\ket{v} := \ket{\emptyset}$ and $\ket{w} := \ket{\{0,\dots, 2^{k}-1\}}$. We begin by noticing that:
	\begin{align}
		\|\tau_z^{[a_k,b_k]}(Q)\|&\geq |\sandwich{v}{\tau_z^{[a_k,b_k]}(Q)}{w}| =\left|\sandwich{v}{e^{\tilde{z}H_{[a_k,b_k]}}\,Q\, e^{-\tilde{z}H_{[a_k,b_k]}}}{\emptyset}\right|=\left|\sandwich{v}{e^{\tilde{z}H_{[a_k,b_k]}}\,Q}{\emptyset}\right|=
		\\
		&=|\sandwich{\{0,\dots, 2^{k}-1\}}{e^{\tilde{z}H_{[a_k,b_k]}}}{\{0\}}|\label{eq:72b}
	\end{align}
	where in the first step we used the fact that $H_{[a_k,b_k]} \ket{\emptyset} = 0$, so $e^{-\tilde{z}H_{[a_k,b_k]}}\ket{\emptyset} =\ket{\emptyset} $.
	By expanding Eq.~\eqref{eq:72b} in series, we obtain:
	\begin{align}
		|\sandwich{\{0,\dots, 2^{k}-1\}}{e^{\tilde{z}H_{[a_k,b_k]}}}{\{0\}}| &= \left|\sum \frac{\tilde{z}^n}{n!} \sandwich{\{0,\dots, 2^{k}-1\}}{H_{[a_k,b_k]}^n}{\{0\}}\right| =
		\\
		&=\sum \frac{\tilde{z}^n}{n!} \sandwich{\{0,\dots, 2^{k}-1\}}{H_{[a_k,b_k]}^n}{\{0\}}\geq\label{eq:74}
		\\
		&\geq\frac{\tilde{z}^{n_k}}{{n_k}!} \sandwich{\{0,\dots, n_k\}}{H_{[a_k,b_k]}^{n_k}}{\{0\}}\label{eq:75b}
	\end{align}
	where in Eq.~\eqref{eq:74} we used the fact that all the coefficients are positive, and in the last line we introduced $n_k = 2^{k}-1$ (in analogy with the proof of the previous theorem). It should be noticed that each application of $H_{[a_k,b_k]}$ either creates or destroys a $1$. Since we are multiplying it with $\ket{\{0,\dots, n_k\}}$, all the non-zero contributions arise solely from the case in which the Hamiltonian creates a new site at each time-step. This means that Eq.~\eqref{eq:75b} can be decomposed as a sum of all the possible ways of connecting $\{0\} =: S_0\rightarrow S_1 \rightarrow \dots\rightarrow  S_{n_k} = \{0,\dots, n_k\}$, each weighted by the product of all the transition weights associated to each step. A lower bound to this quantity is given by trajectories that are compatible with the tree construction described in the proof of Thm.~\ref{thm:nonAnalyticityT}.\ref{it:poly2}. Their total weight is exactly the expression appearing in Eq.~\eqref{eq:65}, so by plugging this estimate in Eq.~\eqref{eq:75b} we obtain:
	\begin{align}
		\|\tau_z^{[a_k,b_k]}(Q)\|&\geq \norbra{\frac{\tilde{z}}{2} \exp\norbra{-\xi c_\varepsilon\,\norbra{ \frac{(n_{k}+1)-(n_{k}+1)^{\varepsilon}}{n_k}}} }^{n_k} 2^{k}\,.
	\end{align}
	Then, for any $\tilde{z}\geq 2 e^{\xi c_\varepsilon}$, the limit $k\rightarrow\infty$ diverges, proving the claim.
\end{proof}

\begin{remark}
	As explained in the introduction, this result shows a separation of different related concepts: thermal phase transitions and complex time evolution. One-dimensional systems are the only class of lattices for which one can prove the absence of thermal phase transitions at all temperatures for any interaction decaying faster than $\bigo{1/r^2}$ (as we demonstrate in Sec.~\ref{sec:analytic} below). However, the corresponding complex time evolution ceases to be entire already for quasi-exponential decaying potentials. As discussed in Sec.~\ref{sec:transferOperator}, the original proof of the absence of phase transitions for quantum short-range models relied on the fact that $\tau_{z}(Q)$ is entire in that case, mistakenly suggesting that the two facts might be equivalent. That this separation occurs is a perhaps surprising phenomenon with no classical counterpart (as, trivially, there is no definition of a complex time evolution in this setting).
\end{remark}

\begin{remark}\label{re:dmax}
    We can give an information theoretic interpretation to the divergence just demonstrated. To this end, define the max-relative entropy as~\cite{datta2009min,berta2017variational}:
    \begin{align}
        D_{\rm max}(\rho||\sigma) := \log \inf\left\{\lambda\,|\,\rho\leq \lambda \sigma\right\} = \log\sup_{\substack{0\leq E\leq \idO\\ E\neq 0} }\,\frac{\Tr{E\rho}}{\Tr{E\sigma}}\,.\label{eq:DmaxDef}
    \end{align}
    Moreover, for $\rho$ and $\sigma$ full-rank, it also holds that $D_{\rm max}(\rho||\sigma) = \log\|\sigma^{-\frac{1}{2}}\rho\sigma^{-\frac{1}{2}}\|$. Then, choose $\sigma := \frac{e^{-\beta H_{[a,b]}}}{\mathcal{Z}_{[a,b]}}$ and let $\rho = U_0\sigma U^\dagger_0$, where $U_0$ is a unitary acting on the origin alone. Then, this directly gives:
    \begin{align}
        D_{\rm max}(\rho||\sigma) = \log\|(e^{\beta H_{[a,b]}/2}U_0e^{-\beta H_{[a,b]}/2})(e^{-\beta H_{[a,b]}/2} U_0^\dagger e^{\beta H_{[a,b]}/2})\| = 2 \log \|\tau_{-i\beta}^{[a,b]}(U_0)\|\,.
    \end{align}
    It directly follows from Thm.~\ref{thm:nonAnalyticityH}, that for a Hamiltonian as in Eq.~\eqref{eq:HTree} and $U_0 = X_0$, the max-relative entropy diverges in the thermodynamic limit for $\beta\geq 2 e^{\xi c_\varepsilon}$. Thanks to  Eq.~\eqref{eq:DmaxDef}, this can interpreted as the fact that for low temperatures one can perfectly distinguish between $\rho$ and $\sigma$ when using the best possible measurement (even if this could, in principle, be very non-local). 
    
    By contrast, lower-order R\'enyi divergences remain uniformly bounded at all temperatures for any Hamiltonian of the form in Eq.~\eqref{eq:hamiltonianDef} with $F_0 < \infty$. Indeed, denoting by $V_0$ the sum of all interaction terms acting non-trivially on the origin (so that $\|V_0\| \le 2F_0$ and $[H_{[a,b]} - V_0, U_0] = 0$), unitary invariance of the von Neumann entropy gives for the $\gamma = 1$ (Umegaki) relative entropy:
\begin{align}
    D(\rho\|\sigma) &= \mathrm{Tr}\left[\rho(\log \rho - \log \sigma)\right]
    = \beta\,\mathrm{Tr}\left[\sigma\left(U_0^\dagger H_{[a,b]} U_0 - H_{[a,b]}\right)\right]
    \\ &= \beta\,\mathrm{Tr}\left[\sigma\left(U_0^\dagger V_0 U_0 - V_0\right)\right]
    \le 2\beta \|V_0\| \le 4\beta F_0 \, .
\end{align}
Moreover, by monotonicity of the Sandwiched R\'enyi divergences in $\alpha$~\cite{muller-lennert_quantum_2013,wilde_strong_2014}, the same bound immediately controls the $\alpha = 1/2$ case (the Uhlmann fidelity $F(\rho,\sigma) := \|\sqrt{\rho}\sqrt{\sigma}\|_1$):
\begin{equation}
    -2\log F(\rho,\sigma) = \widetilde{D}_{1/2}(\rho\|\sigma) \le D(\rho\|\sigma) \le 4\beta F_0 \, .
\end{equation}
This abrupt divergence of $D_{\max} = \widetilde{D}_\infty$ despite $\widetilde{D}_{1/2}$ and $\widetilde{D}_1$ staying finite at all temperatures points to a potentially different type of purely quantum phase transition.

    %This abrupt change in the max-relative entropy is a new type of purely quantum phase transition. The fact that a physical property of the state can have such a divergent behavior while not presenting any thermal phase transition deserves further exploration, which we leave for future work.
\end{remark}

\begin{remark}\label{re:work}
    We also provide a thermodynamic interpretation to Thm.~\ref{thm:nonAnalyticityH} associated to the appearance of heavy tails in the distribution of work. The treatment is specific to the Hamiltonian studied, but it demonstrates that a divergence in the complex time evolution can have physical consequences. 

    To this end, consider the sequence of lattices $[a_k,b_k] := [-2^k, 2^k]$, and let $H_{[a_k,b_k]}$ be defined as in Eq.~\eqref{eq:HTree}. We study the work output associated to applying the unitary $U= X_0$ on the thermal state $\omega^{[a_k,b_k]} := \frac{e^{-\beta H_{[a_k,b_k]}}}{\mathcal{Z}_{[a_k,b_k]}}$. This is defined in terms of the usual two-point measurement (TPM) scheme~\cite{talknerFluctuationTheoremsWork2007}, namely as 
    \begin{align}
        p(w) := \sum_{E_f-E_i =w} \bra{E_f} U \ketbra{E_i}{E_i}\omega^{[a_k,b_k]}\ketbra{E_i}{E_i}U^\dagger \ket{E_f}\,.
    \end{align}
    The identity above can be interpreted as measuring $\ketbra{E_i}{E_i}$ at the beginning of the protocol, then applying the unitary, and finally measuring again the energy associated to $\ketbra{E_f}{E_f}$. Since the system is closed, the change of energy is purely associated to the work inputted by the action of $U$. Then, we can explicitly express the moment generating function associated to $p(w)$ as:
    \begin{align}
        \mathbb{E}[e^{\lambda w}] &= \int \de w \; p(w) e^{\lambda w} =\sum_{w} \sum_{E_f-E_i =w} \bra{E_f} U \ketbra{E_i}{E_i}\omega^{[a_k,b_k]}\ketbra{E_i}{E_i}U^\dagger \ket{E_f} e^{\lambda (E_f-E_i)} =
        \\
        & =\sum_{E_i, E_f} \bra{E_f} U \ketbra{E_i}{E_i}\omega^{[a_k,b_k]}\ketbra{E_i}{E_i}U^\dagger \ket{E_f} e^{\lambda (E_f-E_i)} =\label{eq:92b}
        \\
        &=\Tr{(e^{\lambda H_{[a_k,b_k]}/2} U e^{-\lambda H_{[a_k,b_k]}/2}) \omega^{[a_k,b_k]} (e^{-\lambda H_{[a_k,b_k]}/2} U^\dagger e^{\lambda H_{[a_k,b_k]}/2})}\,,\label{eq:93b}
    \end{align}
    where the last equality simply follows from summing the coordinate expansion in Eq.~\eqref{eq:92b}. 
    
    We now proceed to argue that $\mathbb{E}[e^{\lambda w}] $ is not defined in the thermodynamic limit outside of a small interval $|\lambda|\leq\lambda^*$. Indeed first notice that we can give the lower-bound $\omega^{[a_k,b_k]}\geq \frac{1}{\mathcal{Z}_{[a_k,b_k]}}\ketbra{\emptyset}{\emptyset}$, which can be inserted in Eq.~\eqref{eq:93b} to give:
    \begin{align}
        \mathbb{E}[e^{\lambda w}]&\geq \frac{\Tr{(e^{\lambda H_{[a_k,b_k]}/2} U e^{-\lambda H_{[a_k,b_k]}/2}) \ketbra{\emptyset}{\emptyset}(e^{-\lambda H_{[a_k,b_k]}/2} U^\dagger e^{\lambda H_{[a_k,b_k]}/2})}}{\mathcal{Z}_{[a_k,b_k]}} = 
        \\
        &=\frac{\sandwich{\{0\}}{e^{\lambda H_{[a_k,b_k]}} }{\{0\}}}{\mathcal{Z}_{[a_k,b_k]}} \geq \frac{|\sandwich{\{0,\dots, 2^{k}-1\}}{e^{\lambda H_{[a_k,b_k]}/2} }{\{0\}}|^2}{\mathcal{Z}_{[a_k,b_k]}}\,,
    \end{align}
    where we used the fact that $X_0 e^{-\lambda H_{[a,b]}/2}\ket{\emptyset}=\ket{\{0\}}$ and, in the last step, that  $\idO\geq \ketbra{\{0,\dots, 2^{k}-1\}}{\{0,\dots, 2^{k}-1\}}$. Thanks to Eq.~\eqref{eq:75b}, the numerator above is lower-bounded for positive $\lambda$ by:
    \begin{align}
        |\sandwich{\{0,\dots, 2^{k}-1\}}{e^{\lambda H_{[a_k,b_k]}/2} }{\{0\}}|^2 \geq  2^{k}\norbra{\frac{\lambda}{2}}^{n_k} e^{ c_\varepsilon\,\norbra{(n_{k}+1)-(n_{k}+1)^{\varepsilon}}}\,,
    \end{align}
    where $n_k = 2^{k}-1$. On the other hand, we can upper-bound the partition function as:
    \begin{align}
        \mathcal{Z}_{[a_k,b_k]} \leq 2^{2n_k+2} e^{\beta \|H_{[a_k,b_k]}\|} \leq 2^{2n_k+2} e^{\beta(2n_k+2)\|V_{x,y}\| F_0}\,,
    \end{align}
    where in the first step $2^{2n_k+2}$ accounts for the number of energy levels, and $e^{\beta \|H_{[a_k,b_k]}\|}$ is an upper-bound on each factor, and then we simply gave an upper-bound on $\|H_{[a_k,b_k]}\|$. Then, putting everything together we obtain:
    \begin{align}
        \mathbb{E}[e^{\lambda w}] \geq e^{-2\beta\|V_{x,y}\| F_0} 2^{k-2} e^{ c_\varepsilon\,\norbra{(n_{k}+1)-(n_{k}+1)^{\varepsilon}}} \exp\norbra{2n_k \norbra{\frac{1}{2}\log\norbra{\frac{\lambda}{2}}-\log(2)-\beta \|V_{x,y}\| F_0}}\,.
    \end{align}
    For all fixed $\beta$, there exists a $\lambda^*$ large enough for the exponent in the last parenthesis to become positive, proving a divergence of $\mathbb{E}[e^{\lambda w}]$ for $\lambda\geq \lambda^*$ as $k\rightarrow\infty$. 

    On the other hand, all the moments $\mathbb{E}[|w|^n]$ stay bounded. Indeed, we can give an upper-bound as:
    \begin{align}
        \mathbb{E}[|w|^n]\leq \sqrt{\mathbb{E}[w^{2n}]} \leq (2C_{\xi,\varepsilon}\|V_{x,y}\|)^n n!\,,\label{eq:99b}
    \end{align}
    where the first inequality is simply given by Cauchy-Schwarz. 
    Indeed, notice that it follows from the definition of $p(w)$ that:
    \begin{align}
        \mathbb{E}[w^{2n}] &= \sum_{E_f,E_i} \bra{E_f} U \ketbra{E_i}{E_i}\omega^{[a_k,b_k]}\ketbra{E_i}{E_i}U^\dagger \ket{E_f} (E_f-E_i)^{2n}=
        \\
        &=\sum_{E_f,E_i} \sandwich{E_i}{\omega^{[a_k,b_k]}}{E_i} |\sandwich{E_f}{C^n_{H_{[a_k,b_k]}}(U)}{E_i}|^2 
        \\
        &= \Tr{\omega^{[a_k,b_k]} (C^n_{H_{[a_k,b_k]}}(U))^\dagger C^n_{H_{[a_k,b_k]}}(U)} \leq \|C^n_{H_{[a_k,b_k]}}(U)\|^2
    \end{align}
    Then, using the estimate from Eq.~\eqref{eq:67b} gives the claim in Eq.~\eqref{eq:99b}.

    What we have just proved is the following: despite the existence of all the moments of the distribution, the moment generating function is undefined. This kind of behavior signals the emergence of heavy tails, for which all the polynomial expectations are bounded, but whose exponential moments are dominated by rare events.
\end{remark}
	
	\section{The quantum transfer operator method}\label{sec:transferOperator}

We now analyze how to define and characterize the Gibbs state of a translationally invariant one-dimensional system. In light of the results from the previous section, we first motivate why the canonical approach of Araki using \emph{expansionals}~\cite{araki1969gibbs, perez2023locality} cannot work in general; then, in Sec.~\ref{subsec:QBP} we propose a new definition of a transfer operator based on the quantum belief propagation (QBP) operator, and in Sec.~\ref{subsec:KMS} we apply it to prove that the free energy density of a Gibbs state is at least $C^1$. Finally, in Sec.~\ref{subsec:DecayOfCorrelations} we prove that the same methods can also be used to prove decay of correlations (Thm.~\ref{thm:clusteringCorrelations}). The proof ideas of this section are closely inspired by the classical paper of Ruelle~\cite{ruelle1968statistical}.

\begin{figure}
    \centering
    \includegraphics[width=1.0\linewidth]{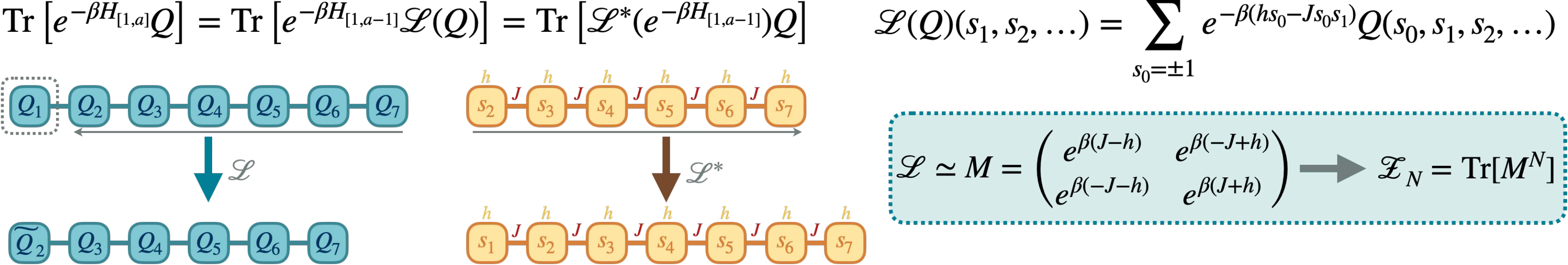}
    \caption{Exemplification of the action of the transfer operator for an Ising model with Hamiltonian $H_{[1,a]} = -J\sum_{i=1}^{a-1} s_is_{i+1} + h \sum_{i=1}^a s_i$. The action of $\lind$ in this case corresponds to taking the thermal partial expectation of $Q_1$, modify $Q_2\rightarrow\widetilde Q_2$, and a final shift to the left, so that the resulting observable has the same thermal expectation value as $Q$. On the other hand, the action of $\lind^*$ can be interpreted as translating the state to the right, and then adding an extra site in such a way that the total state is still an exponential of $H_{[1,a]}$. By construction, then, it follows that $\omega^{\N} \propto \lind^*\circ\omega^{\N}$. Moreover, in this particular case, the transfer operator can be expressed in terms of a $2\times2$ matrix, whose spectrum is given by $\lambda_{\pm} = e^{\beta J}\cosh(\beta h)\pm \sqrt{\Delta}$, with $\Delta:= e^{2\beta J} \sinh^2(\beta h)+e^{-2\beta J}$. Thanks to the relation $\mathcal{Z}_N = \lambda_+^N\Tr{\lambda_+^{-N}M^N}$, it follows that $\tfrac{1}{N}\log \mathcal{Z}_N\rightarrow \log \lambda_+$. This identity rests on the fact that $M$ has a gap equal to $(\lambda_+-\lambda_-)= 2\sqrt{\Delta}$. Then, analyticity follows from the fact that $\Delta\neq0$ in a disk in the complex plane around any positive $\beta>0$. This simplified example shows how the existence of a transfer operator translates questions about the properties of the thermodynamic limit into the spectral analysis of a linear operator.}
    \label{fig:TrasnferIsing}
\end{figure}

To build intuition, let us first restrict to the case of a half-chain with Hamiltonian $H_{[1,a]}$, and consider an arbitrary observable $Q$. Let the thermal expectation value be given by:
\begin{align}
	\omega_\beta^{[1,a]}(Q) := \frac{\Tr{e^{-\beta H_{[1,a]}}Q}}{\Tr{e^{-\beta H_{[1,a]}}}}\,.\label{eq:thermalExp}
\end{align}
We define a transfer operator $\lind_{(n,a)}:\A_{[1,a]}\rightarrow\A_{[1,a-n]}$ to be a completely positive linear map such that:
\begin{align}
	\Tr{e^{-\beta H_{[1,a]}}Q} =  \Tr{e^{-\beta H_{[1,a-n]}}\mathcal{L}_{(n,a)}(Q)}\,,
\end{align}
which allows us to express $\omega_\beta^{[1,a]}(Q) $ only in terms of expectations on a smaller half-chain:
\begin{align}
	\omega_\beta^{[1,a]}(Q) = \frac{\Tr{e^{-\beta H_{[1,a-n]}}\mathcal{L}_{(n,a)}(Q)}}{\Tr{e^{-\beta H_{[1,a-n]}}\mathcal{L}_{(n,a)}(\idO)}} = \frac{\omega_\beta^{[1,a-n]}(\mathcal{L}_{(n,a)}(Q))}{\omega_\beta^{[1,a-n]}(\mathcal{L}_{(n,a)}(\idO))}\,.\label{eq:transferOperatorDef}
\end{align}
Then, the main idea of the transfer operator method is that, in the limit $a\rightarrow\infty$, the relation above becomes an eigenvalue equation for $\omega_\beta^{\Z_+}$. This allows to translate  questions about the physical properties of the Gibbs state to the much simpler problem of characterizing the spectrum of the operator $\lind_{(n,a)}$. In this context, a general ansatz for $\lind_{(n,a)}$ is given by:
\begin{align}
	\mathcal{L}_{(n,a)}(Q) := T_{-n} \TrR{[1,n]}{e^{-\beta H_{[1,n]}}{O}_{(n,a)}^\dagger Q{O}_{(n,a)}}\,,\label{eq:transferOperatorAnsatz}
\end{align} 
where we remind the reader that $T_{-n}$ is the lattice translation homomorphism. By construction, the map above is completely positive, and maps $\A_{[1,a]}\rightarrow\A_{[1,a-n]}$.  Moreover, requiring this form is equivalent to finding an operator $O_{(n,a)}$ satisfying:
\begin{align}
	e^{-\beta H_{[1,a]}} = O_{(n,a)} e^{-\beta(H_{[1,n]} + H_{[n+1,a]})} O_{(n,a)}^\dagger\,.\label{eq:defOna}
\end{align}
In the seminal paper~\cite{araki1969gibbs} a solution to this problem was given in terms of what are now known as Araki expansionals:
\begin{align}
	O_{(n,a)} \equiv E_{(n,a)} := e^{-\frac{\beta}{2}H_{[1,a]}}e^{\frac{\beta}{2}(H_{[1,n]}+H_{[1+n,a]})} \,.\label{eq:expansionals}
\end{align}
With this choice he proved the analyticity of the free energy density, and the decay of correlation for short-range translational invariant models. Later, the same method was extended to exponentially decaying interactions at high temperatures~\cite{perez2023locality}, but the absence of a characterization of the complex time evolution for low temperatures or for algebraically decaying interactions prevented the use of this method for general one-dimensional systems. Indeed, a key step in the study of expansionals is the characterization of the Dyson series:
\begin{align}
	{E}_{(n,a)} 
	&= \id + \sum_{k=1}^\infty \norbra{-\frac{\beta}{2}}^k\int_{0}^{1} \de t_1\int_{0}^{t_1} \de t_2\dots \int_{0}^{t_{k-1}} \de t_k\;\tau_{it_1}^{[1,a]}(V_{[1,a]|n})\dots\tau_{it_k}^{[1,a]}(V_{[1,a]|n})\,,\label{eq:dysonExp}
\end{align}
where the imaginary time evolution appears explicitly. In light of the results from Sec.~\ref{sec:complexTime}, it is clear that, even if expansionals can be applied to exponentially decaying interactions at all temperatures, this method will break down in other cases, including quasi--exponential decay. For this reason, in the next section we present a transfer operator based on an alternative solution to Eq.~\eqref{eq:defOna} first found in~\cite{hastings2007quantum}.

\subsection{The quantum belief propagation operator and the transfer operator}\label{subsec:QBP}

Let us introduce the Hamiltonian $H_{n,a}(\tau) :=  H_{[1,n]}+H_{[n+1,a]} +\tau V_{[1,a]|n}$, so that $H_{n,a}(0)$ is just the sum of non-interacting Hamiltonians, and $H_{n,a}(1) = H_{[1,a]}$. The QBP operator~\cite{hastings2007quantum} is defined as the time-ordered exponential:
\begin{align}
	\Phi_{(n,a)}(\tau) = \T \exp\norbra{-\frac{\beta}{2}\int_0^\tau\de s \;\varphi_{(n,a)}(s)}\,,\label{eq:defQBP}
\end{align}
which solves the equation:
\begin{align}
	e^{-\beta H_{n,a}(\tau)} = \Phi_{(n,a)}(\tau) e^{-\beta H_{n,a}(0)}(\Phi_{(n,a)}(\tau) )^\dagger\,.\label{eq:QBPdef}
\end{align}
For simplicity let us write $\Phi_{(n,a)}:= \Phi_{(n,a)}(1)$. By definition, this operator satisfies Eq.~\eqref{eq:defOna}. Additionally, there is an explicit expression for the integrand in Eq.~\eqref{eq:defQBP}, namely:
\begin{align}
	\varphi_{(n,a)}(s) :=  \int_{-\infty}^{\infty}\de t \; f_\beta(t) \,\tau_{t}^{H_{n,a}(s)} ( V_{[1,a]|n})\,,\quad{\rm where} \quad f_\beta(t) := \frac{2}{\beta \pi }\log\norbra{\frac{e^{\pi |t|/\beta}+1}{e^{\pi |t|/\beta}-1}}\,.
\end{align}
Contrary to the series in Eq.~\eqref{eq:dysonExp}, the interaction is evolved in real time. For this reason, rather than needing locality estimates for the complex time evolution, standard Lieb-Robinson results \cite{lieb_finite_1972,hastings_spectral_2006,foss2015nearly,else2020improved} are enough to control $\Phi_{(n,a)}$. This is the key ingredient that makes the construction work at all temperatures. 

The central quantity that we now need is the function:
\begin{align}
	G(r,t) := \sup_{\substack{Q \;{\rm single \;site},\\ \|Q\|=1}}\; \|\tau_t^H (Q) - \EE_{B_r({\rm supp}(Q))}[\tau_t^H (Q)]\|\,,\label{eq:LRdefG}
\end{align}
where $B_r({\rm supp}(Q))$ is a ball of radius $r$ around the support of $Q$, and $\EE_X$ is the conditional expectation acting as $\EE_X[Q] := \widehat{{\rm Tr}}_{X^c}\sqrbra{Q} \otimes \idO_{X^c}$, where $\widehat{{\rm Tr}}_{X^c}$ is the normalized partial trace. The function $G(r,t)$ does not depend on the details of the Hamiltonian, but rather on the decay speed of the interactions. In App.~\ref{app:LRbounds} we give a quantitative estimate of $G(r,t)$  for the three cases of (i)~exponentially decaying interactions; (ii) polynomially decaying interactions; and (iii) polynomially decaying two-body interactions. With this in hand, we prove the following:
\begin{lemma}\label{lemma:QBPprop}
	Let $\Phi_{(n,a)}:= \Phi_{(n,a)}(1)$ be the quantum belief propagation operator defined in Eq.~\eqref{eq:QBPdef}, and let $K:= e^{\beta F_1/2}$. Define the function $\Xi(x)$ depending on the type of interaction as:
	\begin{align}
		\text{(exponential)}\quad\;\; &\qquad\qquad\qquad\qquad\qquad\qquad\qquad \Xi(x) = e^{-\nu |x|}\,;\nonumber
		\\
		\text{(algebraic)}\quad\;\;\;\; &\quad\;\;\;\;\Xi(x) = \min\left\{\frac{n}{(1+|x|)^{\alpha-1}},\frac{1}{(1+|x|)^{\alpha-2}}\right\}+\norbra{\frac{\log(e+|x|)}{(1+|x|)}}^{\alpha-1}\,;\label{eq:XiDef}
		\\
		\text{(algebraic, two body)} &\qquad\qquad \;\;\;\;\qquad\Xi(x) =\min\left\{\frac{n}{(1+|x|)^{\alpha-1}},\frac{1}{(1+|x|)^{\alpha-2}}\right\}\,,\nonumber
	\end{align}
	where $\nu$ is a constant depending on $\xi$ and the Lieb-Robinson parameters. It holds that:
	\begin{enumerate}
		\item the norm of $\Phi_{(n,a)}$ and of its inverse are bounded uniformly in $n$ and $a$, i.e.,  $\|\Phi_{(n,a)}^{\pm 1} \|\leq K$;\label{it:QBP1}
		\item let $b> a>1$. Then it holds that:\label{it:QBP2}
		\begin{align}
			\|\Phi_{(n,a)}-\Phi_{(n,b)}\|\lesssim \Xi(a-n)  \label{eq:QBPthermoLimit}
		\end{align}
		Moreover, the limit $\Phi_{n}:=\lim_{a\rightarrow\infty} \Phi_{(n,a)}$ exists and is bounded
		\item let $\Phi_{(n,a)|\ell}^\rightarrow$ be the QBP operator generated by $\EE_{[1,n+\ell]}[\varphi_{(n,a)}(s)]$. Then, $\Phi_{(n,a)|\ell}^\rightarrow\in\A_{[1,n+\ell]}$ for all $a$, and the limit $\Phi_{n|\ell}^\rightarrow:=\lim_{a\rightarrow\infty} \Phi_{(n,a)|\ell}^\rightarrow$ exists and satisfies:
		\begin{align}
			\|(\Phi_{n|\ell}^\rightarrow)^{\pm 1}\|\leq K\,, \qquad {\rm and} \qquad
			\|\Phi_{n|\ell}^\rightarrow-\Phi_{n}\|\lesssim \Xi(\ell)\label{eq:QBPrestricted}
		\end{align}
		Similarly, one can define $\Phi_{(n,a)|\ell}^\leftarrow$ to be the QBP operator generated by $\EE_{[n-\ell,a]}[\varphi_{(n,a)}(s)]$, which is bounded in the same way as $\Phi_{(n,a)|\ell}^\rightarrow$, has support on $\A_{[n-\ell,a]}$, and its tails are bounded as:\label{it:QBP3}
		\begin{align}
			\|\Phi_{n|\ell}^\leftarrow-\Phi_{n}\|\lesssim \Xi(\ell)\label{eq:leftTails}\,.
		\end{align}
	\end{enumerate}
\end{lemma}
\begin{proof}
	\underline{Item~\ref{it:QBP1}.} This follows directly from the fact that:
	\begin{align}
		\|\varphi_{(n,a)}(s)\| \leq  \int_{-\infty}^{\infty}\de t \; f_\beta(t) \,\|\tau_{t}^{H_{n,a}(s)} ( V_{[1,a]|n})\| = \|V_{[1,a]|n}\|\int_{-\infty}^{\infty}\de t \; f_\beta(t) \leq F_1\,,
	\end{align}
	where we used the unitary invariance of the operator norm, together with the fact that $f_\beta(t)$ is a probability distribution. Then, by expanding in Dyson series Eq.~\eqref{eq:defQBP} and repeatedly applying the bound just obtained gives:
	\begin{align}
		\|\Phi_{(n,a)}(\tau)\| \leq e^{\beta |\tau| F_1/2}\,.
	\end{align}
	Setting $\tau = 1$ proves the result. The same procedure can also be applied to its inverse.
	
	\underline{Item~\ref{it:QBP2}.} First, notice that we can rewrite the difference in Eq.~\eqref{eq:QBPthermoLimit} as:
	\begin{align}
		\Phi_{(n,a)}-\Phi_{(n,b)} = -\frac{\beta}{2}\int_0^1\de x \; \T e^{\norbra{-\frac{\beta}{2}\int_0^x\de s \;\varphi_{(n,a)}(s)}}\norbra{\varphi_{(n,a)}(s)-\varphi_{(n,b)}(s)}\T e^{\norbra{-\frac{\beta}{2}\int_x^1\de s \;\varphi_{(n,b)}(s)}}\,,
	\end{align}
	so that the operator norm can be bounded as:
	\begin{align}
		\|	\Phi_{(n,a)}-\Phi_{(n,b)} \| &\leq \frac{\beta K^2}{2}\, \sup_{s}\|\varphi_{(n,a)}(s)-\varphi_{(n,b)}(s)\|
		\\
		&\leq \frac{\beta K^2}{2}\,\sup_{s}\int_{-\infty}^{\infty}\de t \; f_\beta(t) \,\|\tau_{t}^{H_{n,a}(s)} ( V_{[1,a]|n})-\tau_{t}^{H_{n,b}(s)} ( V_{[1,b]|n})\|\,.\label{eq:93}
	\end{align}
	Let us now expand $V_{[1,b]|n}$ explicitly: 
	\begin{align}
		V_{[1,b]|n}= V_{[1,a]|n}+ \sum_{r=a-n+1}^{b-n}\; F(r)\sum_{\substack{x\in [1,n], \; y\in[a+1,b]\\
				d(x,y)=r}}\; h_{x,y}\,.
	\end{align}
	The latter term can be upper-bounded in norm as:
	\begin{align}
		\|	V_{[1,b]|n}- V_{[1,a]|n}\|&\leq \sum_{r=a-n+1}^{b-n}\; F(r)\sum_{\substack{x\in [1,n], \; y\in[a+1,b]\\
				d(x,y)=r}}\; \|h_{x,y}\|\leq
			\\
			&\leq \sum_{x=1}^n \sum_{y = a+1}^\infty F(y-x) = 
			\\
			&=\sum_{x=1}^n \mathcal{R}((a-n) - (x-n)) = \sum_{u=0}^{n-1} \mathcal{R}((a-n)+u) =: D_n(a-n)\,,\label{eq:111b}
	\end{align}
	where we used the definition of $\mathcal{R}(\ell)$ from Eq.~\eqref{eq:Fconstants} and we implicitly defined $D_n(a-n)$. This is the error resulting from substituting $V_{[1,b]|n}$ with $V_{[1,a]|n}$ inside Eq.~\eqref{eq:93}.
	
	To control the remaining term, let  us implicitly define the correction $W_{n,b|a}(s)$ to satisfy  $H_{n,b}(s):=H_{n,a}(s) + H_{[a+1,b]}+W_{n,b|a}(s)$. Then, by deriving and integrating again, we obtain:
	\begin{align}
		\tau_{t}^{H_{n,b}(s)} ( V_{[1,a]|n})-\tau_{t}^{H_{n,a}(s)} ( V_{[1,a]|n}) &=i\int_{0}^{t}\de u \;\tau_{u}^{H_{n,b}(s)} ([W_{n,b|a}(s),  \tau_{t-u}^{H_{n,a}(s)} ( V_{[1,a]|n})])\,,
	\end{align}
	where one implicitly uses the commutation between $H_{[a+1,b]}$ and $V_{[1,a]|n}$. At this point, going back to Eq.~\eqref{eq:93} we obtain:
	\begin{align}
		\|	\Phi_{(n,a)}&-\Phi_{(n,b)} \|\leq
		\\
		&\leq \frac{\beta K^2}{2}\,\norbra{D_n(a-n) +\sup_{s}\int_{-\infty}^{\infty}\de t \; f_\beta(t) \,\int_{0}^{|t|}\de u\; \|[W_{n,b|a}(s),  \tau_{u}^{H_{n,a}(s)} ( V_{[1,a]|n})]\|}\,,
	\end{align}
	as $f_\beta(t)$ is a probability distribution. It remains to control the operator norm inside of the integral. First, notice that the correction $W_{n,b|a}(s)$ can be explicitly expanded as $W_{n,b|a}(s)= V_{[n+1, b]|a}+ s(V_{[1, b]|n}-V_{[1, a]|n})$. Then, a trivial bound on the commutator gives:
	\begin{align}
		\|[W_{n,b|a}(s),  \tau_{u}^{H_{n,a}(s)} ( V_{[1,a]|n})]\| \leq  2s F_1D_n(a-n) + \|[V_{[n+1, b]|a},  \tau_{u}^{H_{n,a}(s)} ( V_{[1,a]|n})]\|\,.
	\end{align}
	By expanding the two interaction terms, we also get:
	\begin{align}
		\|[V_{[n+1, b]|a}, & \tau_{u}^{H_{n,a}(s)} ( V_{[1,a]|n})]\|\leq
		\\
		& \leq\sum_{\substack{x\in [n+1,a], \\ y\in[a+1,b]}}\sum_{\substack{w\in [1,n], \\ z\in[n+1,a]}} F(y-x)F(z-w)\| [h_{x,y} ,\tau_{u}^{H_{n,a}(s)} ( h_{w,z}) ]\|\,.\label{eq:101}
	\end{align}
	Notice that since $H_{n,a}(s)$ acts non-trivially only on $[1,a]$, so $\tau_{u}^{H_{n,a}(s)} ( h_{w,z}) $ automatically commutes with the part of the interaction in $y$. On the other hand, setting $r:= \min\{|x-w|-1,|x-z|-1\}$, and using Eq.~\eqref{eq:LRdefG}, we also have:
	\begin{align}
		\| [h_{x,y} ,\tau_{u}^{H_{n,a}(s)} ( h_{w,z}) ]\| = \| [h_{x,y} ,(\tau_{u}^{H_{n,a}(s)} ( h_{w,z}) - \EE_{B_{r}}[\tau_{u}^{H_{n,a}(s)} ( h_{w,z})])]\| \leq  2 G(r,u)\,.
	\end{align}
	Then, by reintroducing the integrals and rearranging the sums, we obtain:
	\begin{align}
		\int_{-\infty}^{\infty}\de t \; f_\beta(t) &\,\int_{0}^{|t|}\de u\;	({\rm Eq.~\ref{eq:101}}) \leq \nonumber
		\\
		&\leq 2\sum_{x \in [1,a]}\sum_{w \in [1,a]}\sum_{r_1 \geq |a-x|}\sum_{r_2 \geq |n-w|}  F(r_1)F(r_2) \,\overline{G}(|x-w|)\leq 
		\\
		&\leq 2\sum_{x \in [1,a]}\sum_{w \in [1,a]}  \mathcal{R}( |a-x|)\mathcal{R}(|n-w|) \,\overline{G}(|x-w|) \leq 2\gamma(a,n)
	\end{align}
	where we implicitly defined $\overline{G}(r)$ and $\gamma(a,n)$. The calculation of these quantities in the three settings (exponential, polynomial, and polynomial two-body decay) is deferred to App.~\ref{app:LRbounds}. Putting everything together we obtain:
	\begin{align}
		\|	\Phi_{(n,a)}&-\Phi_{(n,b)} \|\leq \frac{\beta K^2}{2}\,D_n(a-n) (1+ 2\beta F_1 ) + \gamma(a,n)\,.
	\end{align}
	At this point, let us bound $D_n(\ell)$ as:
	\begin{align}
		D_n(\ell) = \sum_{u=0}^{n-1} \sum_{r=\ell+u+1}^\infty F(r) = \sum_{r> \ell} \min\{n, r-\ell\} F(r) \leq \min\{n \mathcal{R}(\ell), \sum_{r>\ell} (r-\ell)F(r)\}\,,\label{eq:124}
	\end{align}
	where the second equality follows from counting the number of bonds for each length ($r-\ell$ for the first $n-1$ bonds, and $n$ from that point on). Then, depending on the decay rate, we have:
	\begin{align}
		D_n(\ell) \leq 
		\begin{cases}
			\min\left\{\frac{n}{1-e^{-\xi}}, \,\frac{1}{(1-e^{-\xi})^2}\right\}e^{-\xi (\ell+1)}& \qquad\text{(exponential)}
			\\
			\min\left\{\norbra{\frac{n}{\alpha-1}}(\ell+1)^{1-\alpha},  \,\norbra{\frac{\left(1+\frac{\alpha -2}{\ell+1}\right)}{\alpha ^2-3 \alpha +2}}(\ell+1)^{2-\alpha } \right\}&\qquad\text{(algebraic)}
		\end{cases}\,.
	\end{align}
	Plugging in the expressions for $\gamma(a,n)$ from App.~\ref{app:LRbounds} and simplifying the constants gives the results.
	
	\underline{Item~\ref{it:QBP3}.} First, notice that the bound on the norm of $\Phi_{(n,a)|\ell}^\rightarrow$ follows directly from the fact that $\|\EE_{[1,n+\ell]}[\varphi_{(n,a)}(s)]\|\leq \|\varphi_{(n,a)}(s)\|$ and the same kind of arguments used for $\Phi_{(n,a)}$. In the same way, we can also prove that the convergence speed for $\Phi_{(n,a)|\ell}^\rightarrow\rightarrow \Phi_{n|\ell}^\rightarrow$ is the same as for $\Phi_{(n,a)}$. In analogy with Eq.~\eqref{eq:93}, we also have that:
	\begin{align}
		\|\Phi_{(n,a)|\ell}^\rightarrow-\Phi_{(n,a)}\|\leq \frac{\beta K^2}{2}\,\sup_{s}\int_{-\infty}^{\infty}\de t \; f_\beta(t) \,\|\tau_{t}^{H_{n,a}(s)} ( V_{[1,a]|n})-\EE_{[1,n+\ell]}[\tau_{t}^{H_{n,a}(s)} ( V_{[1,a]|n})]\|
	\end{align}
	Let us split $V_{[1,a]|n}$ as $V_{[1,a]|n}= V_{[1,n+\ell/2]|n}+\widetilde{V}_{a,(\ell/2)|n}$,  where $\widetilde{V}_{a,\ell|n}$ is implicitly defined. Then, we can control the norm in the integral above as:
	\begin{align}
		\|(\idO - &\EE_{[1,n+\ell]})[\tau_{t}^{H_{n,a}(s)} ( V_{[1,n+\ell/2]|n}+\widetilde{V}_{a,(\ell/2)|n})]\| \leq \nonumber
		\\
		&\qquad\qquad\qquad\qquad\qquad\leq 2\, D_n(\ell/2)+ \|(\idO - \EE_{[1,n+\ell]})[\tau_{t}^{H_{n,a}(s)} (V_{[1,n+\ell/2]|n})]\|\,.\label{eq:111}
	\end{align}
	  The norm above can be upper-bounded as:
	\begin{align}
		\|(\idO -& \EE_{[1,n+\ell]})[\tau_{t}^{H_{n,a}(s)} (V_{[1,n+\ell/2]|n})]\|\leq 
		\\
		&\qquad\leq 2 \sum_{\substack{x\leq n,\, \\ n<y\leq n+\ell/2}}\; F(y-x)\|(\idO - \EE_{B_{r}([1, n+\ell])})[\tau_{t}^{H_{n,a}(s)} (h_{x,y})]\|\leq 2F_1 G((\ell/2),t)\,,
	\end{align}
	where we used the definition of $ G(r,t)$ from Eq.~\eqref{eq:LRdefG} with the choice $r= (\ell -|y-n|)\geq \ell/2$. Putting everything together, and using the definition of $\overline{G}(r)$ and $\Xi(r)$, we obtain:
	\begin{align}
		\|\Phi_{(n,a)|\ell}^\rightarrow-\Phi_{(n,a)}\|\lesssim \Xi(\ell/2-1)\lesssim\Xi(\ell)\,,
	\end{align}
	where we slightly abused the notation in the second inequality (for the exponential case, this inequality is true only by changing the decay rate $\nu$ between the first and the second $\Xi(\ell)$). 
	Then, by triangle inequality, we also have that:
	\begin{align}
		\|\Phi_{n|\ell}^\rightarrow-\Phi_{n}\| \leq\|\Phi_{n|\ell}^\rightarrow-\Phi_{(n,a)|\ell}^\rightarrow\| + \|\Phi_{(n,a)|\ell}^\rightarrow-\Phi_{(n,a)}\| + \|\Phi_{(n,a)}-\Phi_{n}\|\lesssim \Xi(\ell) + \Xi(a-n)\,.
	\end{align}
	Since $a$ is arbitrary, we can take the limit $a\rightarrow\infty$ to obtain the claim in Eq.~\eqref{eq:QBPrestricted}. The proofs for $\Phi_{n|\ell}^\leftarrow$ are completely analogous, but the contribution from the tail has to be evaluated differently. By doing a similar split $V_{[1,a]|n}= V_{[n-\ell,a]|n}+\widetilde{V}'_{a,\ell|n}$, the norm of the second term is bounded by:
	\begin{align}
		\|\widetilde{V}'_{a,\ell|n}\|\leq \sum_{\substack{x\in [1,n-\ell-1],\\ y \in [n+1,a]}} F(y-x)\|h_{x,y}\| \leq \sum_{u=0}^{n-\ell}\sum_{y=\ell+1+u}^\infty F(r)  = D_{n-\ell}(\ell)\,.
	\end{align} 
	Since $D_{n-\ell}(\ell)\leq D_n(\ell)$, this proves the same scaling.
\end{proof}

Let $N$ be an arbitrary positive integer that will be specified later during the derivation (see Lemma~\ref{lemma:localization}), and will set the length of a finite interval on the chain. We define the transfer operator $\lind_{(N,a)}$ to be
\begin{align}
	\mathcal{L}_{(N,a)}(Q) := T_{-N} \TrR{[1,N]}{e^{-\beta H_{[1,N]}}{\Phi}_{(N,a)}^\dagger Q\Phi_{(N,a)}}\,.
\end{align} 
By construction, it satisfies Eq.~\eqref{eq:transferOperatorDef} and it is completely positive. It is also useful to introduce the auxiliary maps $\mathcal{L}_{(a)|\ell}^{\rightarrow}, \mathcal{L}_{(a)|\ell}^{\leftarrow}$, defined as:
\begin{align}
	\mathcal{L}_{(N,a)|\ell}^{\rightarrow}(Q) :&= T_{-N} \TrR{[1,N]}{e^{-\beta H_{[1,N]}}({\Phi}_{(N,a)|\ell}^\rightarrow)^\dagger Q\Phi_{(N,a)|\ell}^\rightarrow}\,,
\end{align} 
and analogously for $\mathcal{L}_{(N,a)|\ell}^{\leftarrow}(Q)$. These satisfy the following properties:
\begin{lemma}\label{lemma:transferOp}
	Let $\mathcal{L}_{(N,a)}^{X} \in\{\mathcal{L}_{(N,a)},\mathcal{L}_{(N,a)|\ell}^{\rightarrow},\mathcal{L}_{(N,a)|\ell}^{\leftarrow}\}$ be defined as above. It holds that:
	\begin{enumerate}
		\item  $\mathcal{L}_{(N,a)}^{X}$  is uniformly bounded in $a$, i.e., $\mathcal{Z}_NK^{-2} \|Q\|\leq\|\lind_{(N,a)}^X(Q)\| \leq\mathcal{Z}_NK^2 \|Q\|$. Moreover, it holds that:\label{it:TransferOpeIt1}
		\begin{align}
			\mathcal{Z}_NK^{-2}\idO \leq \lind_{(N,a)}^X (\idO)\leq  \mathcal{Z}_N K^2\idO\,;\label{eq:135}
		\end{align} 
		\item consider the limit $\lind^X_N :=\lim_{a\rightarrow\infty}\mathcal{L}_{(N,a)}^X$. The limiting map exists and is bounded, and we can approximate the infinite volume limit with an error:\label{it:TransferOpeIt2}
		\begin{align}
			\|\mathcal{L}_{(N,a)}^X(Q)-\mathcal{L}^X_N(Q)\|\lesssim K\,\mathcal{Z}_N \|Q\|\;\Xi(a-N)\,;\label{eq:approxInfiniteVol}
		\end{align}
		\item the difference between $\mathcal{L}_N$ and $\mathcal{L}_{N|\ell}^{\rightarrow}$ scales as\label{it:TransferOpeIt3}
		\begin{align}
			\|\mathcal{L}_N(Q)-\mathcal{L}_{N|\ell}^{\rightarrow}(Q)\|\lesssim K \mathcal{Z}_N \|Q\| \Xi(\ell)\,.\label{eq:rightApprox}
		\end{align}
		The same conclusion also holds for $\mathcal{L}_{N|\ell}^{\leftarrow}$.
		Moreover, $\mathcal{L}_{N|\ell}^{\rightarrow}: \A_{[1,N+\ell]}\rightarrow\A_{[1,\ell]}$, and, for arbitrary $X$ and $Y$, it satisfies:
		\begin{align}
			\mathcal{L}_{N|\ell}^{\rightarrow}(X T_{N+\ell}(Y)) = \mathcal{L}_{N|\ell}^{\rightarrow}(X)T_{\ell}(Y)\,.\label{eq:transferOperatorTranslation}
		\end{align}
	\end{enumerate}
\end{lemma}

\begin{proof}
	We prove the first two items only for $\lind_{(N,a)}$, but the arguments are completely analogous for $\mathcal{L}_{(N,a)|\ell}^{\rightarrow}$ and $\mathcal{L}_{(N,a)|\ell}^{\leftarrow}$. First, item~\ref{it:TransferOpeIt1} follows straightforwardly from the fact that:
	\begin{align}
		\|\lind_{(N,a)}(Q)\| &= \left\|\TrR{[1,N]}{e^{-\beta H_{[1,N]}}{\Phi}_{(N,a)}^\dagger Q\Phi_{(N,a)}}\right\| \leq \TrR{[1,N]}{e^{-\beta H_{[1,N]}}}\|{\Phi}_{(N,a)}^\dagger Q\Phi_{(N,a)}\|\leq 
		\\
		&\leq\mathcal{Z}_NK^2 \|Q\|\,,
	\end{align}
	where we applied Hölder's inequality and Lemma~\ref{lemma:QBPprop}.\ref{it:QBP1}. Similarly, in the case of $\lind_{(N,a)}(\idO)$ we have:
	\begin{align}
		\lind_{(N,a)}(\idO)=\TrR{[1,N]}{e^{-\beta H_{[1,N]}}{\Phi}_{(N,a)}^\dagger\Phi_{(N,a)}}\,.
	\end{align}
	Then, the norm bounds from Lemma~\ref{lemma:QBPprop}.\ref{it:QBP1} give the claim (since $\Phi_{(N,a)}\geq \|\Phi_{(N,a)}^{-1}\|^{-1}\idO\geq K^{-2} \idO$).
	
	For item~\ref{it:TransferOpeIt2} a simple manipulation gives
	\begin{align}
		\|\lind_{(N,a)}(Q)-&\lind_N (Q)\| = 
		\\
		&=\left\|\TrR{[1,N]}{e^{-\beta H_{[1,N]}}\norbra{({\Phi}_{(N,a)}-\Phi_N)^\dagger Q\Phi_{(N,a)} + \Phi_N^\dagger Q({\Phi}_{(N,a)}-\Phi_N)}}\right\|\leq
		\\
		&\leq\mathcal{Z}_N\norbra{\|({\Phi}_{(N,a)}-\Phi_N)^\dagger Q\Phi_{(N,a)}\|+\|\Phi_N^\dagger Q({\Phi}_{(N,a)}-\Phi_N)\|}\lesssim
		\\
		&\lesssim 2K\,\mathcal{Z}_N \|Q\|\;\Xi(a-N)\,.
	\end{align}
	where we implicitly applied the triangle inequality, Hölder, and Lemma~\ref{lemma:QBPprop}.\ref{it:QBP1}--\ref{it:QBP2}.
    
	Finally, for item~\ref{it:TransferOpeIt3}, we repeat similar manipulations as  above, and apply Lemma~\ref{lemma:QBPprop}.\ref{it:QBP3} to obtain the claim. Notice that, by construction, $\Phi_{N|\ell}^\rightarrow \in A_{[1, N+\ell]}$ and  $\Phi_{N|\ell}^\leftarrow \in A_{[N-\ell, \infty]}$. Then, Eq.~\eqref{eq:transferOperatorTranslation} follows from the direct computation:
	\begin{align}
		\mathcal{L}_{N|\ell}^{\rightarrow}(X T_{N+\ell}(Y)) = T_{-N} \TrR{[1,N]}{e^{-\beta H_{[1,N]}}({\Phi}_{N|\ell}^\rightarrow)^\dagger (X T_{N+\ell}(Y))\Phi_{N|\ell}^\rightarrow} &= 
		\\
		=T_{-N} \norbra{\TrR{[1,N]}{e^{-\beta H_{[1,N]}}({\Phi}_{N|\ell}^\rightarrow)^\dagger (X \Phi_{N|\ell}^\rightarrow} }T_{-N} \norbra{T_{N+\ell}(Y))} &= \mathcal{L}_{N|\ell}^{\rightarrow}(X) T_{\ell}(Y)\,,
	\end{align}
	where we used the fact that $T_{N+\ell}(Y)\in \A_{[N+\ell+1,\infty]}$ to factor it out of the trace.
\end{proof}

\begin{remark}
	We point out a key difference between our construction and that of Araki's original paper~\cite{araki1969gibbs, perez2023locality}. Consider a transfer operator defined in terms of the  expansionals in Eq.~\eqref{eq:expansionals}, i.e., 
	\begin{align}
		\mathcal{L}^E_{(n,a)}(Q) := T_{-n} \TrR{[1,n]}{e^{-\beta H_{[1,n]}}{E}_{(n,a)}^\dagger Q{E}_{(n,a)}}\,.
	\end{align}
	In the thermodynamic limit $\lind^E_n = (\lind_1^E)^n$, a property called \emph{compositionality}. This can be straightforwardly verified by noticing that:
	\begin{align}
		\mathcal{L}^E_{(1,a)}\mathcal{L}^E_{(n,a+n)}(Q) &= T_{-1}\TrR{1}{ \tilde{E}_{(1,a)}^{\dagger}T_{-n} \TrR{[1,n]}{\tilde{E}_{(n,a+n)}^{\dagger} Q\tilde{E}_{(n,a+n)}}\tilde{E}_{(1,a)}}=
		\\
		&=T_{-(n+1)} \TrR{[1,n+1]}{\norbra{(T_n[\tilde{E}_{(1,a)}^{\dagger}])\tilde{E}_{(n,a+n)}^{\dagger} }Q\norbra{\tilde{E}_{(n,a+n)}(T_n[\tilde{E}_{(1,a)}])}}\,,
	\end{align}
	where we implicitly defined $\tilde{E}_{(a,n)} = \norbra{E_{(n,a)}e^{-\frac{\beta}{2}H_{[1,n]}}} = e^{-\frac{\beta}{2}H_{[1,a]}}e^{\frac{\beta}{2}H_{[1+n,a]}}$. Then, the claim follows from the identity:
	\begin{align}
		\bigg(\tilde{E}_{(n,a+n)}&(T_n[\tilde{E}_{(1,a)}])\bigg)=\norbra{ e^{-\frac{\beta}{2}H_{[1,a+n]}}e^{\frac{1}{2}H_{[1+n,a+n]}}} \norbra{T_n\sqrbra{e^{-\frac{\beta}{2}H_{[1,a]}}e^{\frac{\beta}{2}H_{[2,a]}} }} =
		\\
		&\qquad\quad= \norbra{ e^{-\frac{\beta}{2}H_{[1,a+n]}}\cancel{e^{\frac{\beta}{2}H_{[1+n,a+n]}}}}\norbra{\cancel{e^{-\frac{\beta}{2}H_{[1+n,a+n]}}}e^{\frac{\beta}{2}H_{[2+n,a+n]}} } = \tilde{E}_{(n+1,a+n)}
	\end{align}
	and by taking the limit $a\rightarrow\infty$. This should be contrasted with what happens for the transfer operator defined in terms of QBP. In this case $\lind_{N}^n \neq \lind_{(nN)}$ in general, since this would be equivalent to:
	\begin{align}
		\bigg(\tilde{\Phi}_{(n,a+n)}&(T_n[\tilde{\Phi}_{(1,a)}])\bigg) \overset{?}{=} \tilde{\Phi}_{(n+1,a+n)}\,,
	\end{align}
	where we have defined
	$\tilde{\Phi}_{(n,a)} = \norbra{{\Phi}_{(n,a)}e^{-\frac{\beta}{2}H_{[1,n]}}}$. Without further assumptions on the Hamiltonian (e.g., commutativity), the equality above can be false, so the QBP transfer operator fails to be compositional in general.
\end{remark}

This difference prevents us from having direct control over the spectrum of the transfer operator. Compositionality allows to lift Lemma~\ref{lemma:transferOp}.\ref{it:TransferOpeIt1}
into a uniform control on powers of the transfer operator:
\begin{align}
	\|(\lind^E)^n_N(Q)\| = \|\lind_{nN}^E(Q)\|\leq \mathcal{Z}_{nN} K_E^2 \|Q\|\,.
\end{align}
However, without assuming it, the best estimate one can give from Lemma~\ref{lemma:transferOp}.\ref{it:TransferOpeIt1} is  $\|\lind^n_N(Q)\| \leq (\mathcal{Z}_N K^2)^n\|Q\|$. Since in order for Araki's construction to work one needs to control the spectral gap of the transfer operator, this approach breaks down in our framework. For this reason, in the following sections we proceed in two steps: first, we adapt the ideas originally used by Ruelle in the classical setting~\cite{ruelle1968statistical} to prove the existence of a KMS state satisfying decay of correlations; then, we extend the renormalization method initially introduced in~\cite{cassandro1981renormalization} to quantum systems to give a proof of the analyticity of the free energy based density.

\subsection{The thermodynamic limit}\label{subsec:KMS}

We are now ready to state and prove a result analogous to Thm.~1 from~\cite{ruelle1968statistical}. The building blocks of the proof are a series of technical lemmas, which are deferred to Sec.~\ref{subsec:technicalLemmas}.
\begin{theorem}
	\label{thm:thermodynamic-limit}
	Consider $H_{[a,b]}$ to be a family of translationally invariant Hamiltonians defined on $\Z\big|_{[a,b]}$, with decay rate $F(r)$ faster than $\bigo{1/r^\alpha}$ (with $\alpha> 2$). Let $\beta>0$ be the inverse temperature. Then:
	\begin{enumerate}
		\item Define the half-chain Gibbs limit $ \omega_\beta ^\N:=\lim_{a\rightarrow\infty}\omega_\beta^{[1,a]}$. For every $N$ satisfying the hypothesis of Lemma~\ref{lemma:localization}, and every state satisfying $\rho_H(\lind_N(Q)) = \mu_N\rho_H(Q)$, one has $\omega^\N_\beta = \rho_H$. Moreover, there exists a unique extension to a translationally invariant state $\omega^{\mathbb Z}$ on the
		two-sided chain. This coincides with the unique KMS state on $\Z$.\label{it:thmRuelle1}
		\item The free energy density in the thermodynamic limit exists and is given by: \label{it:thmRuelle2}
		\begin{align}
		(-\beta)\mathcal{F}_\beta(H_\Z)=\lim_{a,b\to\infty}\frac{1}{b-(-a)}\log\Tr {e^{-\beta H_{[-a,b]}}}
		=\frac1N\log\mu_N\,.\label{eq:freeEnergyLimit}
		\end{align}
		The limit value is independent of $N$.
	\end{enumerate}
\end{theorem}

\begin{proof}
	\underline{Item~\ref{it:thmRuelle1}:} Let $a_n := m + nN$. We introduce the sequential product:
	\begin{align}
		\lind_{(N,a_n)}^{[n]} := \lind_{(N,a_n-(n-1)N)}\circ\lind_{(N,a_n-(n-2)N)}\circ\dots\circ \lind_{(N,a_n)}\,.
	\end{align}
	It follows directly from Eq.~\eqref{eq:transferOperatorDef} that:
	\begin{align}
		\omega^{[1,a_n]}_\beta (Q)  = \frac{\omega^{[1,m]}_\beta (\lind_{(N,a_n)}^{[n]}(Q))}{\omega^{[1,m]}_\beta (\lind_{(N,a_n)}^{[n]}(\idO))}\,.\label{eq:138}
	\end{align}
	Applying Lemma~\ref{lemma:finiteVolume}.\ref{it:finiteV2}, we obtain the first result:
	\begin{align}
		\lim_{a\rightarrow\infty} \;|\omega^{[1,a_n]}_\beta (Q) - \rho_H(Q)|=\lim_{m,n\rightarrow\infty}\;\left|\frac{\omega^{[1,m]}_\beta (\lind_{(N,a_n)}^{[n]}(Q))}{\omega^{[1,m]}_\beta (\lind_{(N,a_n)}^{[n]}(\idO))}-\rho_H(Q)\right| = 0\,.
	\end{align}
	Since the limit on the left is independent of $N$, the same holds for $\rho_H$. At this point notice that translational invariance gives $\omega_\beta^{[-a,b]} = \omega_\beta^{[1,b]}\circ T_{a+1}$. Moreover, $\omega^{[-a,b]}_\beta $ satisfies the KMS condition with the same $\beta$, and for the finite volume dynamics $\tau^{[a,b]}_t$. Notice that for $T>0$ and $|t|\leq T$, the time evolution converges uniformly as $\tau^{[a,b]}_t(Q)\rightarrow \tau_t^\Z(Q)$ for any local $Q$ (thanks to the existence of Lieb-Robinson bounds), so the weak-* limit of $\{\omega^{[-a,b]}_\beta \}_{a,b\rightarrow\infty}$ is a $(\tau^{\Z}, \beta)$-KMS state (see Prop.~5.3.25 from~\cite{bratteli2012operator}). Then, thanks to the uniqueness result of~\cite{araki1975uniqueness,kishimoto1976uniqueness}, we can identify this limit point with the state obtained as $\omega_\beta^\Z(Q):= \lim_{k\rightarrow\infty} \omega_\beta^\N(T_k(Q))$
	
	\underline{Item~\ref{it:thmRuelle2}:} for simplicity, we prove the result on the half-chain, since the argument for $\Z$ is completely analogous due to translational invariance. We can use a relation akin to Eq.~\eqref{eq:138} to express the ratio between partition functions $\mathcal{Z}_{[1,a]}/\mathcal{Z}_{[1,m]}$ as:
	\begin{align}
		\frac{\mathcal{Z}_{[1,a_n]}}{\mathcal{Z}_{[1,m]}} = \frac{\TrR{[1,a_n]}{e^{-\beta H_{[1,a_n]}}}}{\mathcal{Z}_{[1,m]}} =\TrR{[1,m]}{ \frac{e^{-\beta H_{[1,m]}}}{\mathcal{Z}_{[1,m]}} \lind^{[n]}_{(N,a_n)}(\idO)} = \omega^{[1,m]}_\beta(\lind^{[n]}_{(N,a_n)}(\idO))\,.
	\end{align}
	Then, taking the logarithm of both sides gives:
	\begin{align}
		\log \mathcal{Z}_{[1,a_n]} &= \log \mathcal{Z}_{[1,m]} + \log\norbra{\omega^{[1,m]}_\beta(\mu_N^{-n}\lind^{[n]}_{(N,a_{n})}(\idO))} + n\log \mu_N\,.
	\end{align}
	Dividing both sides of the equation by $a_n$ and taking the limit $n\rightarrow\infty$ gives:
	\begin{align}
		(-\beta)\mathcal{F}_\beta(H_\N)&=\lim_{n\rightarrow\infty} \frac{1}{a_n} \log \mathcal{Z}_{[1,a_n]}= \frac{1}{N} \log \mu_N + \norbra{\lim_{n\rightarrow\infty} \frac{1}{a_n} \log\norbra{\omega^{[1,m]}_\beta(\mu_N^{-n}\lind^{[n]}_{(N,a_{n})}(\idO))}}\,.
	\end{align}
	It remains to estimate the correction inside the parenthesis. First, let $h$ be the eigenoperator satisfying $\lind_N(h)=\mu_N h$.  Lemma~\ref{lemma:finiteVolume}.\ref{it:finiteV1} together with Thm.~\ref{thm:loc3} give that:
	\begin{align}
		\limsup_{n\rightarrow\infty}\|\mu_N^{-n} \lind_{(N,a_n)}^{[n]}(\idO) - \EE_{[1,m]}(h)\| \leq C S_{N}(m)\,,
	\end{align}
    where $S_N(m) := \sum_{j\geq0} \tilde{C}\,\Xi(k+j N)$, with $\Xi(\ell)$ defined in Eq.~\eqref{eq:XiDef}.
	Choose $m$ large enough for $C S_{N}(m)\leq 1/(2D)$ to hold. Thanks to Eq.~\eqref{eq:hFixedPoint}, the operator $h$ satisfies $D^{-1} \idO\leq \EE_{[1,m]}(h)\leq D\, \idO$. Then, for $n$ large enough, it holds that:
	\begin{align}
		\frac{1}{2D}\leq \omega^{[1,m]}_\beta(\mu_N^{-n}\lind^{[n]}_{(N,a_{n})}(\idO))\leq D+\frac{1}{2D}\,.
	\end{align} 
	This shows that the argument of the logarithm is uniformly bounded, which implies that:
	\begin{align}
		\lim_{n\rightarrow\infty} \frac{1}{a_n} \log\norbra{\omega^{[1,m]}_\beta(\mu_N^{-n}\lind^{[n]}_{(N,a_{n})}(\idO))} =0\,,
	\end{align}
	proving the claim. Finally, since the limit is independent of $N$, the same holds true for the right hand side of Eq.~\eqref{eq:freeEnergyLimit}.
\end{proof}

\subsection{The thermodynamic limit: supporting Lemmas}\label{subsec:technicalLemmas}

In this section we adapt the technical lemmas introduced in~\cite{ruelle1968statistical} to the quantum setting. The main goal is to prove that the repeated application of the rescaled transfer operator $\widehat{\lind}_N :=\mu_N^{-1}\lind_N$ converges to a projection. Since we do not have control over its spectrum, we introduce the Ruelle cone in Eq.~\eqref{eq:RuelleCone}. For $N$ large enough, it can be proven that the Ruelle cone is stable under the action of the transfer operator. This allows us to characterize both the state satisfying $\rho_H=\widehat{\lind}_N^*(\rho_H) $ and the operator $h=\widehat{\lind}_N(h)$ (see Theorem~\ref{thm:fixedPoint}). Then, in Lemma~\ref{lemma:localization} we introduce a CP modification of the transfer operator which allows us to characterize its contraction properties with respect to both the local and the spectral diameter semi-norm. This result directly implies Theorem~\ref{thm:loc3}, which shows the desired pointwise convergence of  $\widehat{\lind}_N^n$ to a projection $\Pi (Q):= \rho_H(Q) h$. Finally, in  Lemma~\ref{lemma:finiteVolume}, we adapt the results obtained for $\lind_N$ to the finite volume version of the transfer operator $\lind_{(N,a)}$. This a key ingredient in connecting the behavior of $\omega^{[1,a]}$ with its thermodynamic limit.

Let us begin by defining the Ruelle cone.
Define $\mathcal{S}_k$ be the set of all pairs $(\rho, \rho')$ of states on $\A_{\N}$  such that $\rho\big|_{\A_{[1,k]}} = \rho'\big|_{\A_{[1,k]}}$. Moreover, let $\vec{A}:=\{A_k\}_{k\in\{0,1,\dots\}}$ be a decreasing sequence such that $\forall \,k$, $A_k\geq 1$. We define the Ruelle cone $\mathcal{C}(\vec{A})$ associated to $\vec{A}$ as the set:
\begin{align}
	\mathcal{C}(\vec{A}) := \{Q\geq 0\,,\,Q\neq 0 \,| \;\forall k\,,\,\forall (\rho, \rho')\in \mathcal{S}_k,\,\; \rho(Q)\leq A_k \rho'(Q)\}\,.\label{eq:RuelleCone}
\end{align}
This has the following properties:
\begin{lemma}\label{lemma:RuelleCone}
	Let $Q\in \mathcal{C}(\vec{A})$. Then it holds that:
	\begin{enumerate}
		\item $Q$ is bounded from above and from below as $\|Q^{-1}\|\| Q\| \leq A_0$;\label{it:cone0}
		\item $Q$ is related to its conditional expectation by the relation:\label{it:cone1}
		\begin{align}
			A_k^{-1} \EE_{[1,k]}(Q)\leq Q\leq A_k \EE_{[1,k]}(Q)\,.\label{eq:coneBound}
		\end{align}
		Moreover, it also holds that:
		\begin{align}
			\|Q-\EE_{[1,k]}(Q)\|\leq (A_k - 1)\|\EE_{[1,k]}(Q)\|\leq (A_k - 1)\|Q\|\,.\label{eq:coneLoc}
		\end{align} 
		\setcounter{IndexCounter}{\value{enumi}}
	\end{enumerate}
	Let  $\tilde{C}$ is defined to be the largest constant such that all the inequalities in Lemma~\ref{lemma:transferOp} are satisfied with $\leq$ instead of $\lesssim$. Introduce the constants $D = 4K^4>1$ and $c = 4K^2D^2$, and the function $S_N(k) := \sum_{j\geq0} \tilde{C}\,\Xi(k+j N)$ (where $\Xi(\ell)$ is defined as in Eq.~\eqref{eq:XiDef}). Then, define the sequence $\vec{A}$ as:
    \begin{align}
        \vec{A} := \Big\{(\min\{D, \exp\norbra{c S_N(k)}\})\Big\}_{k\in\{0,1,\dots\}}\,.\label{eq:RuelleSeq}
    \end{align}
    With this definition, we have that:
	\begin{enumerate}
		\setcounter{enumi}{\value{IndexCounter}}
		\item choose any two integers $N$ and $\ell$ such that the two conditions 
        \begin{align}
            \Xi(\ell) \leq \frac{1}{16\sqrt{2} K^6 \tilde{C}}\,;\qquad\qquad  S_N(N-\ell-1) \leq \frac{1}{2c}\,\log 2\,
        \end{align}
        hold at the same time. Then, with this choice, the Ruelle cone $\mathcal{C}(\vec{A})$ corresponding to the sequence in Eq.~\eqref{eq:RuelleSeq} is stable under the action of the transfer operator, i.e., $\lind_N\mathcal{C}(\vec{A})\subseteq \mathcal{C}(\vec{A})$.\label{it:cone2}
	\end{enumerate}
\end{lemma}
\begin{proof}
	Item~\ref{it:cone0} follows directly from the definition of $\mathcal{C}(\vec{A})$, together with the fact that $\mathcal{S}_0$ contains every pair of states.  Indeed, this implies that:
	\begin{align}
		\|Q\| = \sup_\rho \rho(Q)\leq A_0 \inf_{\rho'} \rho'(Q)   = A_0 \|Q^{-1}\|^{-1}\,.
	\end{align}
	Rearranging gives the claim.
	
	The proof of item~\ref{it:cone1} is also relatively straightforward. Notice that for any state $\rho$, the state $\EE_{[1,k]}^*(\rho) := \rho(\EE_{[1,k]}(\cdot))$ coincides with $\rho$ on the first $k$ entries. Thus $(\rho, \EE_{[1,k]}^*(\rho) )\in\mathcal{S}_k$. By the definition of $\mathcal{C}(\vec{A})$ this implies that for $Q\in \mathcal{C}(\vec{A})$:
	\begin{align}
		\begin{cases}
			\rho(Q) \leq A_k \rho(\EE_{[1,k]}(Q))\\
			\rho(\EE_{[1,k]}(Q)) \leq A_k \rho(Q)
		\end{cases}\quad\quad\implies\quad\quad A_k^{-1}\rho(\EE_{[1,k]}(Q))\leq\rho(Q) \leq A_k \rho(\EE_{[1,k]}(Q))\,.
	\end{align}
	Since this holds for any $\rho$, the relation above directly implies Eq.~\eqref{eq:coneBound}. Moreover, Eq.~\eqref{eq:coneLoc} is a direct consequence of this fact, as:
	\begin{align}
		-(A_k-1)\EE_{[1,k]}(Q)\leq -(1-A_k^{-1})\EE_{[1,k]}(Q)\leq Q-\EE_{[1,k]}(Q)\leq (A_k-1) \EE_{[1,k]}(Q)\,,
	\end{align}
	where we used $(A_k-1) \geq (1-A_k^{-1})$. Since for any self-adjoint operator $A$ and any positive operator $B$, it holds that $-B\leq A\leq B \implies \|A\| \leq \|B\|$, the relation above proves the claim.
	
	In order to prove item~\ref{it:cone2}, let us introduce the set of constants:
	\begin{align}
		\tilde{A}_k := \inf \{C\geq 1\,| \; \forall (\rho, \rho')\in \mathcal{S}_k,\,\forall Q\in \mathcal{C}(\vec{A}),\,\;\rho(\lind_N(Q))\leq C \rho'(\lind_N(Q))\}\,.
	\end{align}
	Then, proving $\lind_N\mathcal{C}(\vec{A})\subseteq \mathcal{C}(\vec{A})$ is equivalent to showing that $\tilde{A}_k\leq A_k$. We divide this task in two parts. First we show that $\tilde{A}_k\leq D$. In particular, notice that since $\mathcal{S}_k \subseteq\mathcal{S}_{k-1} \subseteq \dots\subseteq\mathcal{S}_0$, $\tilde{A}_k$ is decreasing in $k$. For this reason, it is sufficient to prove that $\tilde{A}_0 \leq D$. Let $m:= N-\ell-1\geq 0$, where $\ell$ will be specified during the proof. Thanks to the complete positivity of  $\lind_N$ , it follows from Eq.~\eqref{eq:coneBound} that:
	\begin{align}
		A_m^{-1}\lind_N( \EE_{[1,m]}(Q))\leq \lind_N(Q)\leq A_m\lind_N( \EE_{[1,m]}(Q))\,.
	\end{align} 
	At this point, it is useful to approximate the left and the right hand side of the equation in terms of $\mathcal{L}_{N|\ell}^{\leftarrow}$. Indeed, it should be noticed that the action of this operator on $\EE_{[1,m]}(Q)$ is given by:
	\begin{align}
		\mathcal{L}_{N|\ell}^{\leftarrow}(\EE_{[1,m]}(Q)) &= T_{-N} \TrR{[1,N]}{e^{-\beta H_{[1,N]}}({\Phi}_{N|\ell}^\leftarrow)^\dagger \EE_{[1,m]}(Q)\Phi_{N|\ell}^\leftarrow}  =
		\\
		&= T_{-N} \TrR{[1,N]}{\sqrt{\EE_{[1,m]}(Q)}e^{-\beta H_{[1,N]}} \sqrt{\EE_{[1,m]}(Q)}({\Phi}_{N|\ell}^\leftarrow)^\dagger\Phi_{N|\ell}^\leftarrow}\,,
	\end{align}
	since $\Phi_{N|\ell}^\leftarrow\in\A_{[N-\ell, \infty]}$, implying that the QBP operator commutes with $\EE_{[1,m]}(Q)$. Then, using Lemma~\ref{lemma:QBPprop}.\ref{it:QBP3} we have:
	\begin{align}
		K^{-2} X_Q \idO\leq \mathcal{L}_{N|\ell}^{\leftarrow}(\EE_{[1,m]}(Q))  \leq K^2 X_Q\idO\,.\label{eq:147}
	\end{align}
    where we have introduced the scalar $X_Q := \TrR{[1,N]}{e^{-\beta H_{[1,N]}} \EE_{[1,m]}(Q)}$. By applying the result in item~\ref{it:cone0} to $\EE_{[1,m]}(Q)$ with $k=0$, we obtain the  lower bound $X_Q\geq (\mathcal{Z}_{[1,N]}\|Q\|)/A_0$. Then, putting everything together, and 
	applying Lemma~\ref{lemma:transferOp}.\ref{it:TransferOpeIt3} to account for the approximation error in going from $\mathcal{L}_{N}^{}$ to $\mathcal{L}_{N|\ell}^{\leftarrow}$, we obtain:
	\begin{align}
		A_m^{-1}X_Q K^{-2}\norbra{  1 - \frac{\mathcal{Z}_{[1,N]} \|Q\|}{X_Q} K^2\tilde{C}\Xi(\ell)}\idO\leq \mathcal{L}_{N}(Q)  \leq A_mX_QK^{2}\norbra{  1 + \frac{\mathcal{Z}_{[1,N]} \|Q\|}{X_QK^2} \tilde{C}\Xi(\ell)}\idO\,,\label{eq:178}
	\end{align} 
	where we introduced $\tilde{C}$ to be the largest constant such that all the inequalities in Lemma~\ref{lemma:transferOp} are satisfied with $\leq$ instead of $\lesssim$. This is enough to estimate $\tilde{A}_0$. Indeed, it holds that:
	\begin{align}
		\tilde{A}_0 := \frac{\sup_{\rho}\rho(\lind_N(Q))}{\inf_{\rho'}\rho'(\lind_N(Q))} \leq  A_m^2K^4\norbra{\frac{1+(\tilde{C}\Xi(\ell)A_0 A_m )/K^2 }{1-K^2A_0 A_m \tilde{C}\Xi(\ell)}}\,,\label{eq:148}
	\end{align}
	where we rearranged Eq.~\eqref{eq:178} and explicitly used the lower bound on $X_Q$.
	In order for the inequality above to be meaningful, we need to impose  that $(K^2(A_0 A_m\tilde{C})\Xi(\ell))\leq 4K^6A_m \tilde{C}\Xi(\ell) <1$. Thanks to the assumption on $\ell$, this inequality is satisfied. Moreover, thanks to the 
	assumption on $N$, we also have that $A_m\leq e^{cS_{N}(N-\ell-1)}\leq \sqrt{2}$. With this choice, Eq.~\eqref{eq:148} becomes:
	\begin{align}
		\tilde{A}_0 \leq 2 K^4	\norbra{\frac{1+1/4}{1-1/4}}\leq 4 K^4 = D\,.
	\end{align}
	This proves the first upper-bound. 
	
	We now turn to the proof of $\tilde{A}_k \leq e^{c S_N(k)}$. To this end, notice that for any operator $Q\in\A_{[1,N+k]}$, it also holds that $\norbra{({\Phi}_{N|k}^\rightarrow)^\dagger Q\Phi_{N|k}^\rightarrow}\in \A_{[1,N+k]}$, which implies that $\lind_{N|k}^\rightarrow(Q)\in \A_{[1,k]}$. Then, for any $(\rho, \rho')\in \mathcal{S}_k$, this means that:
	\begin{align}
		\norbra{(\lind_{N|k}^\rightarrow)^*(\rho)}(Q) = \rho(\lind_{N|k}^\rightarrow(Q)) = \rho'(\lind_{N|k}^\rightarrow(Q))=\norbra{(\lind_{N|k}^\rightarrow)^*(\rho')}(Q)\,,
	\end{align}
	that is, $\norbra{\tfrac1 z (\lind_{N|k}^\rightarrow)^*(\rho),\tfrac1 z (\lind_{N|k}^\rightarrow)^*(\rho')}\in\mathcal{S}_{N+k}$, where $z$ is the common normalization\footnote{Notice in fact that, since $\idO\in\mathcal{S}_j$ for every $j$, it holds that $z = \norbra{(\lind_{N|k}^\rightarrow)^*(\rho)}(\idO)=\norbra{(\lind_{N|k}^\rightarrow)^*(\rho')}(\idO)$.}. Then, for all $Q\in \mathcal{C}(\vec{A})$ this implies that:
	\begin{align}
		\rho(\lind_{N|k}^\rightarrow(Q)) \leq A_{N+k} \,\rho'(\lind_{N|k}^\rightarrow(Q))\,.
	\end{align}
	Together with Lemma~\ref{lemma:transferOp}.\ref{it:TransferOpeIt3}, this gives the bound:
	\begin{align}
		\rho(\lind_N(Q))&\leq \rho(\lind_{N|k}^\rightarrow(Q)) + \mathcal{Z}_N \|Q\| \Xi(k)\leq  A_{N+k} \,\rho'(\lind_{N|k}^\rightarrow(Q))+ \mathcal{Z}_N \|Q\| \Xi(k)\leq
		\\
		&\leq A_{N+k} \,\rho'(\lind_{N}(Q))+ (1+A_{N+k})\mathcal{Z}_N \|Q\| \Xi(k)\,.
	\end{align}
	Dividing both sides by $\rho'(\lind_{N}(Q))$ and using the fact that $\rho'(\lind_{N}(Q)) \geq (\mathcal{Z}_N\|Q\|)/(K^2 A_0) $ we obtain:
	\begin{align}
		\tilde{A}_k &= \sup_{\rho, \rho'} \frac{\rho(\lind_N(Q))}{\rho'(\lind_{N}(Q))}
		\leq A_{N+k} +K^2 A_0(1+A_{N+k})\Xi(k) 
		\\
		&\leq A_{N+k} + 2K^2 D^2 \Xi(k) \leq A_{N+k}e^{c \Xi(k)} \leq \exp\norbra{c(S_N(k+N)+\Xi(k))} = e^{cS_N(k)}
	\end{align}
	where we used $1<A_{N+k}\leq A_0\leq D$, the fact that $c\geq 2K^2 D^2$, and finally the relation $S_N(k) = (S_N(k+N)+\Xi(k))$. This concludes the proof of the second case. Then, $\tilde{A}_k\leq A_k$, which implies that $\lind_N\mathcal{C}(\vec{A})\subseteq \mathcal{C}(\vec{A})$.
\end{proof}

The Lemma above is particularly important because it allows us to find an operator $h$ such that $\lind_N(h)\propto h$, as shown in the next theorem. Here and in the following we use the definition of $\vec{A}$ in Eq.~\eqref{eq:RuelleSeq}.
\begin{theorem}\label{thm:fixedPoint} 
	Let $N$ be an integer satisfying the bound in Lemma~\ref{lemma:RuelleCone}.
	There exists a state $\rho_{H}$ over $\mathcal{A}_{\mathbb{N}}$ and a real number $\mu_N$ such that for all $Q\in \mathcal{A}_{\mathbb{N}}$, it holds that:
	\begin{align}
		\rho_{H}(\lind_N(Q)) = \mu_N \rho_{H}(Q)\,.\label{eq:rhoFixedPoint}
	\end{align}
	Moreover, $\mu_N = \rho_H(\lind(\idO))$ satisfies:
	\begin{align}
		K^{-2} \mathcal{Z}_N\leq \mu_N\leq K^{2} \mathcal{Z}_N\,. \label{eq:muBound}
	\end{align}
	There also exists an operator $h\in\mathcal{C}(\vec{A})$ (with the sequence defined in Lemma~\ref{lemma:RuelleCone}) such that:
	\begin{align}
		\lind_N(h) = \mu_N h\,, \qquad\qquad\qquad \rho_H(h)=1\,, \qquad\qquad D^{-1}\idO\leq h\leq D\idO\,.\label{eq:hFixedPoint}
	\end{align}
	Finally, it also holds that:
	\begin{align}
		D^{-1}\mu_N^n \idO\leq \lind_N^n(\idO) \leq D \mu_N^n\idO\,,\qquad{\rm and}\qquad \|\lind_N^j(Q)\| \leq D\mu_N^j\|Q\|\,.\label{eq:boundPowersL}
	\end{align}
\end{theorem}

\begin{proof}
	Notice that $\lind_N$ is a CP bounded linear operator on $\mathcal{A}_{\mathbb{N}}$, so its dual operator $\lind^*_N:\mathcal{A}_{\mathbb{N}}^*\rightarrow\mathcal{A}_{\mathbb{N}}^*$ is weak*-weak* continuous. Denote by $\mathcal{S}$ the space of states, i.e., the elements of the dual that are positive and for which $\phi(\id)=1$. It should be noticed that $\mathcal{S}$ is weak* compact and convex. Then, define the positive map $\widehat{\lind}^*_N :\mathcal{S}\rightarrow \mathcal{S}$ acting on any state $\sigma$ as: 
	\begin{align}
		\widehat{\lind}^*_N(\sigma) := \frac{{\lind}^*_N(\sigma)}{\sigma(\lind_N(\idO))}\,.\label{eq:176}
	\end{align}
    This is well defined thanks to the existence of a $\gamma>0$ for which $\lind_N(\idO)\geq \gamma \,\idO$ (see Lemma~\ref{lemma:transferOp}.\ref{it:TransferOpeIt1}). This also implies that $\widehat{\lind}^*_N$ is {weak*-weak*} continuous and, by definition, it maps $\mathcal{S}$ into itself. This allows us to apply Schauder–Tychonov theorem, which guarantees the existence of a fixed point $\rho_H=\widehat{\lind}^*_N(\rho_H)$. Moreover, it follows from the definition in Eq.~\eqref{eq:176} that:
	\begin{align}
		\rho_{H}(\lind_N(Q))  = \rho_H(\lind_N(\idO))\,\frac{[\lind^*_N(\rho_{H})](Q)}{\rho_H(\lind_N(\idO))} = \rho_H(\lind_N(\idO))\,\rho_{H}(Q)\,.
	\end{align}
	This allows for the identification $\mu_N = \rho_H(\lind_N(\idO))$. Then, Eq.~\eqref{eq:muBound} directly follows from Eq.~\eqref{eq:135}.
	
	We can now move on to characterizing $h$. Thanks to Eq.~\eqref{eq:coneLoc} we have the inclusion:
	\begin{align}
		\mathcal{C}_1(\vec{A}) \subset A_0(\mathbb{B}_{\mathcal{A}_{[1,k]}}\cap\mathcal{A}_{[1,k]} + (A_k-1) \mathbb{B}_{\mathcal{A}_\N})\,,
	\end{align}
	where $\mathcal{C}_1(\vec{A}) := \{Q \in \mathcal{C}(\vec{A})\,|\, \rho_H(Q) = 1\}$, and 
	where $\mathbb{B}_{\mathcal{A}_{[1,k]}}$ is the closed unit ball of $\mathcal{A}_{[1,k]}$ (and $\mathbb{B}_{\mathcal{A}_\N}$ has similarly defined). Since $\mathbb{B}_{\mathcal{A}_{[1,k]}}$ is finite dimensional and bounded, it is totally bounded as well. Then, due to the property $A_k\rightarrow1$ for $k\rightarrow\infty$, the decomposition above shows that total boundedness can be lifted to $\mathcal{C}_1(\vec{A})$ as well (as the contribution from $\mathbb{B}_{\mathcal{A}_\N}$ can be made negligible). This directly implies that $\mathcal{C}_1(\vec{A})$ is also compact, so that the Schauder–Tychonov theorem applies to the restriction $\widehat{\lind}_N|_{\mathcal{C}_1(\vec{A})}$, proving the existence of $h\in \mathcal{C}_1(\vec{A})$ such that $\lind_N(h) = \mu_N h$. Then, due to the inclusion $h\in \mathcal{C}_1(\vec{A})$ it follows that $\rho_H(h) = 1$ and $D^{-1} \idO\leq h \leq D\idO$ (see Eq.~\eqref{eq:coneBound}). Finally, due to the invariance of $\mathcal{C}(\vec{A})$ we have $\lind_N^n(\idO)\in \mathcal{C}(\vec{A})$, which implies:
	\begin{align}
		D^{-1}\mu^j=D^{-1}\rho_H (\lind_N^j(\idO))\leq \rho (\lind_N^j(\idO)) \,;
		\qquad\qquad
		\rho' (\lind_N^j(\idO))\leq D\rho_H (\lind_N^j(\idO))= D\mu^j\,.
	\end{align}
	Since these conditions hold for all states $\rho$ and $\rho'$, this proves Eq.~\eqref{eq:boundPowersL}.
\end{proof}

Both $h,\mu_N$ allow us to establish the next key Lemma, which characterizes the contractivity of the transfer operator.
\begin{lemma}\label{lemma:localization}
	Define the map acting as:
	\begin{align}
		P (Q) := \mu_N^{-1} \norbra{h^{-1/2}\lind_N(h^{1/2}Qh^{1/2})h^{-1/2}}\label{eq:Pdef}\,.
	\end{align}
    Then, it holds that:
    \begin{enumerate}
        \item $P$ is a unital completely positive map.\label{it:loc1}
    \end{enumerate}
    Moreover, choose any two integers $N$ and $\ell$ such that both of the following inequalities hold:
    \begin{align}
            &\qquad\qquad\qquad\qquad\qquad\Xi(\ell) \leq \min\left\{\frac{1}{16\sqrt{2} K^6 \tilde{C}},\frac{1}{5K^6D^3\tilde{C}}\right\}\,;\\
            &S_N(N-\ell-1) \leq \min\left\{\frac{1}{2c}\,\log 2,\,\frac{1}{c}\log\norbra{1+\frac{1}{6K^6D^3}}, \, \frac{1}{12 K^4 D^2(2D^2 K^2+2c)}\right\}\,.\label{eq:SNbound}
    \end{align}
	Then, we also have that
	\begin{enumerate}[resume]
		\item the map $P$ contracts the spectral diameter seminorm (see Eq.~\eqref{eq:seminormSpectDiam}) up to a small correction:\label{it:loc2}
		\begin{align}
			\|P(Q)\|_{sp}\leq (1-\tfrac{1}{3}\delta) \|Q\|_{sp} + 4 \|Q\|_{N-\ell-1}\,,\label{eq:167}
		\end{align}
		for $\delta = \frac{1}{K^4 D^2}<\frac{1}{16}$.
		Additionally, there exists a decreasing function $g_N(k)\lesssim S_N(k)$ such that $P$ acts on the local semi-norm (see Eq.~\eqref{eq:seminorm}) as:
		\begin{align}
			\|P^n(Q)\|_k \lesssim g_N(k)\|Q\|_{sp} + \|Q\|_{k+nN}\,.\label{eq:168}
		\end{align}
	\end{enumerate}
\end{lemma}

We defer the proof of this result to App.~\ref{app:tiltedOp}. 
We can direct implication:
\begin{theorem} 
	Let $\widehat{\lind}_N :=\mu_N^{-1}\lind_N$. Under the same assumptions of Lemma~\ref{lemma:localization}, 
	define the projection $\Pi (Q):= \rho_H(Q) h$. The map $\widehat{\lind}_N^n$ converges pointwise in norm to $\Pi$, that is:\label{thm:loc3}
	\begin{align}
		\limsup_{n\rightarrow\infty}\;\| \widehat{\lind}_N^n(Q) - \Pi(Q) \| =0\,.
	\end{align}
\end{theorem}
\begin{proof}
	We introduce the state $\rho^h_H(Q) = \rho_H (h^{1/2}Qh^{1/2})$. It should be noticed that with $P$ defined in Eq.~\eqref{eq:Pdef}, by construction it holds that $\rho^h_H(P(Q))=\rho^h_H(Q)$. Define the sequence $\{\|P^i(Q)\|_{sp}\}_{i\in\N}$. Since it is positive and non-increasing, so there exists a limiting point $p_\infty$. Applying  Eq.~\eqref{eq:167} and Eq.~\eqref{eq:168} it follows that (setting $m=N-\ell -1$):
	\begin{align}
		\|P^{i+j+1}(Q)\|_{sp}&\leq (1-\tfrac{1}{3} \delta)\|P^{i+j}(Q)\|_{sp} + 4 \|P^{i+j}(Q)\|_{m}\leq
		\\
		&\leq (1-\tfrac{1}{3} \delta)\|P^{i+j}(Q)\|_{sp} + 4(g_N(m)\|P^{i}(Q)\|_{sp} + \|P^{i}(Q)\|_{m+jN})\,.
	\end{align}
	In the limit $j\rightarrow\infty $, it holds that $\|P^{i}(Q)\|_{m+jN}\rightarrow 0$ (since $P^{i}(Q)$ is a quasilocal operator). Then, taking the limit $i\rightarrow\infty$ as well, the equation above simplifies to:
	\begin{align}
		0\leq (4g_N(m)- \tfrac{1}{3} \delta )p_\infty\,.
	\end{align}
	Thanks to the last condition in Eq.~\eqref{eq:SNbound}, we have that $g_N(N-\ell-1)< \tfrac{1}{12}\delta$, meaning that the quantity in the parenthesis above is negative. This implies that $p_\infty = 0$ (since $p_\infty\geq0$).
	
	At this point, notice that for any state $\rho$, the spectral diameter seminorm satisfies:
	\begin{align}
		\|Q - \rho(Q) \idO\| \leq \|Q\|_{sp}  \,,\label{eq:204}
	\end{align}
	for any self-adjoint $Q$ (the general case can be obtained by splitting $Q$ in real and imaginary part).
	Applying this relation to the operator $P^i(Q)$ and the state $\rho_H^h$, we obtain:
	\begin{align}
		\|P^i(Q) - \rho_H^h(Q) \idO\| = \|P^i(Q) - \rho_H^h(P^i(Q)) \idO\|\leq \|P^i(Q)\|_{sp} \xrightarrow{i\to\infty}0\,,
	\end{align}
	where in the first step we used the fact that $P$ stabilizes $\rho_H^h$. Let $\widetilde Q = h^{-1/2}Qh^{-1/2}$. Then, we can use the relation above to prove that:
	\begin{align}
		D^{-1}\|\widehat{\lind}_N^i(Q) - \rho_H(Q)h \|\leq \|h^{-1/2}(\widehat{\lind}_N^i(Q) - \rho_H(Q)h )h^{-1/2}\| =\|P^i(\widetilde Q) - \rho_H^h(\widetilde Q) \idO\| \xrightarrow{i\to\infty}0\,.
	\end{align}
	This proves the claim.
\end{proof}

All the lemmas and theorems proven so far apply to the transfer operator $\lind_N$. Still, in order to bridge the finite size scaling with the thermodynamic limit we need the following result:
\begin{lemma}\label{lemma:finiteVolume}
	Given $m,n\in\N$, let $a_n := m + nN$. Let $\widehat{\lind}_N :=\mu_N^{-1}\lind_N$, and define the sequential product:
	\begin{align}
		\lind_{(N,a_n)}^{[n]} := \lind_{(N,a_n-(n-1)N)}\circ\lind_{(N,a_n-(n-2)N)}\circ\dots\circ \lind_{(N,a_n)}\,.\label{eq:seqProduct}
	\end{align}
	which maps $\lind_{(N,a_n)}^{[n]}: \A_{[1,a_n]}\rightarrow \A_{[1,m]}$. Then, it holds that:
	\begin{enumerate}
		\item for all fixed local $Q\in \A_{[1,a_n]}$ it holds that:\label{it:finiteV1}
		\begin{align}
			\|\mu_N^{-n} \lind_{(N,a)}^{[n]}(Q) - \rho_H(Q)\EE_{[1,m]}(h)\| \leq \|\widehat{\lind}_N^n(Q) - \rho_H(Q)h\| + C S_{N}(m)\|Q\|.
		\end{align}
		\item for every state $\rho$ on $\A_{[1,m]}$, it holds that: \label{it:finiteV2}
		\begin{align}
			\frac{\rho(\lind_{(N,a_n)}^{[n]}(Q))}{\rho(\lind_{(N,a_n)}^{[n]}(\idO))}\xrightarrow{n,m\rightarrow\infty}\rho_H(Q)\,.\label{eq:218}\,,
		\end{align}
		uniformly in $m$.
		\item for any $k> 0$ and arbitrary $X, Y\in\A_{\N}$, the transfer operator acts as:\label{it:finiteV3}
		\begin{align}
			\|\widehat{\lind}_N^n\norbra{X T_{k+nN}(Y)} - \widehat{\lind}_N^n\norbra{X}T_k(Y)\| \leq C S_N(k)\|X\|\|Y\|\,.
		\end{align}
	\end{enumerate}
\end{lemma}

\begin{proof}
	\underline{Item~\ref{it:finiteV1}:} To simplify the notation, let us introduce the index $b_j := m + (j+1)N$ for $j \in \{0,\dots, n-1\}$, so that $a_n-j N = m + (n-j)N = b_{n-1-j}$. Then, we can rewrite the sequential product in Eq.~\eqref{eq:seqProduct} as:
	\begin{align}
		\lind_{(N,a_n)}^{[n]} := \lind_{(N, b_0)}\circ\lind_{(N,b_1)}\circ\dots\circ \lind_{(N,b_{n-1})}\,.\label{eq:219}
	\end{align}
	Then, let us define the error term $E_j := \lind_{(N, b_j)} - \lind$. Thanks to Eq.~\eqref{eq:approxInfiniteVol}, we can upper-bound its norm as:
	\begin{align}
		\|E_j(Q)\| \leq 2K\,\mathcal{Z}_N \|Q\|\;\tilde{C}\Xi(b_j-N) \leq 2K^3\mu_N \|Q\|\;\tilde{C}\,\Xi(m+jN)\,,\label{eq:220}
	\end{align}
	where we used the identity $b_j-N = m + j N$, together with  Eq.~\eqref{eq:muBound} to bound $\mathcal{Z}_N \leq K^2\mu_N$. Then, we can rewrite Eq.~\eqref{eq:219} as:
	\begin{align}
		\lind_{(N,a_n)}^{[n]}  &= (\lind_N + E_0)\circ(\lind_N + E_1)\circ \dots \circ(\lind_N + E_{n-1}) = 
		\\
		&=\lind_N^n +\sum_{k = 1}^{n} \sum_{(\sum_i r_i = n-k)} \lind_N^{r_0} \circ E_{q_1} \circ\lind_N^{r_1} \circ \dots \circ E_{q_{k}}\circ  \lind_N^{r_{k}}\,,
	\end{align}
	where we implicitly introduced the index $q_j := (j-1)+\sum_{i=0}^{j-1} r_i$. Each error term in the sum can be bounded as:
	\begin{align}
		\|\lind_N^{r_0} \circ E_{q_1} \circ\lind_N^{r_1} \circ \dots \circ E_{q_{k}}\circ  \lind_N^{r_{k}}(Q)\| \leq \|Q\| D^{k+1} \mu_N^{n-k} \prod_{j=1}^k \norbra{2K^3\mu_N \;\tilde{C}\Xi(m+q_jN)}\,,
	\end{align}
	where we used the bound $\|\lind_N^{r_i}(Q)\| \leq D\mu^{r_i}_N$ (see Eq.~\eqref{eq:boundPowersL}) together with Eq.~\eqref{eq:220}. This allows us to give the following estimate:
	\begin{align}
		\mu_N^{-n} \| &\lind_{(N,a_n)}^{[n]}(Q)  - \lind_N^n(Q)\|\leq D\|Q\|\sum_{k=1}^n \sum_{(\sum_i r_i = n-k)} \prod_{j=1}^k \norbra{2K^3D\;\tilde{C}\,\Xi(m+q_jN)} \leq 
		\\
		&\leq D\|Q\|\prod_{j=0}^{n-1} \norbra{1 + \norbra{2K^3D\;\tilde{C}\,\Xi(m+jN)}} -1\leq
		\\
		& \leq D\|Q\| \norbra{e^{2K^3D\;\sum_{j=1}^n\tilde{C}\,\Xi(m+jN)}-1} \leq D\|Q\| \norbra{e^{2K^3D\;S_N(m)}-1}\leq C\|Q\| S_{N}(m)\,,
	\end{align}
	where in the last step we enlarged the constant enough such that $(2K^3D\;S_N(m))>1$. 
	
	We are now ready to prove the claim. First, notice that for $Q\in \A_{[1,a_n]}$, $\lind_{(N,a_n)}^{[n]}(Q) = \EE_{[1,m]}(\lind_{(N,a_n)}^{[n]}(Q))$, since $\lind_{(N,a_n)}^{[n]}(Q) \in \A_{[1,m]}$. Then, a simple triangle inequality gives:
	\begin{align}
		\|\mu^{-n}_N \lind_{(N,a_n)}^{[n]}(Q) - &\rho_H(Q)\EE_{[1,m]}(h)\| \leq 
		\\
		&\leq \mu^{-n}_N\|\EE_{[1,m]} (\lind_{(N,a_n)}^{[n]}(Q) -\lind_N^n(Q))\|+ \|\EE_{[1,m]}(\widehat{\lind}_N^n(Q) - \rho_H(Q)h)\|\leq
		\\
		&\leq C\|Q\| S_{N}(m) + \|\widehat{\lind}_N^n(Q) - \rho_H(Q)h\|\,,
	\end{align}
	where in the last step we applied the contractivity of the conditional expectation. This proves the claim.
	
	\underline{Item~\ref{it:finiteV2}:} Let us introduce the operator:
	\begin{align}
		R_{(a_n)}^{[n]}(Q) := (\mu_N^{-n}\lind_{(N,a_n)}^{[n]}(Q) - \rho_H(Q)\EE_{[1,m]}(h))\,.
	\end{align}
	Then, we can rewrite Eq.~\eqref{eq:218} as:
	\begin{align}
		&\norbra{\frac{\rho(\mu_N^{-n}\lind_{(N,a_n)}^{[n]}(Q))}{\rho(\mu_N^{-n}\lind_{(N,a_n)}^{[n]}(\idO))} -\rho_H(Q)}=
		\\
		&\qquad\qquad= \frac{\norbra{\cancel{\rho(\EE_{[1,m]}(h))\rho_H(Q)}+\rho(R_{(a_n)}^{[n]}(Q))}-\norbra{\cancel{\rho(\EE_{[1,m]}(h))} +\rho(R_{(a_n)}^{[n]}(\idO))} \rho_H(Q)}{\rho(\EE_{[1,m]}(h)+R_{(a_n)}^{[n]}(\idO))} =
		\\
		&\qquad\qquad= \frac{\rho(R_{(a_n)}^{[n]}(Q))  - \rho(R_{(a_n)}^{[n]}(\idO)) \rho_H(Q)}{\rho(\EE_{[1,m]}(h)+R_{(a_n)}^{[n]}(\idO))}
	\end{align}
	We can lower bound the denominator by noticing that:
	\begin{align}
		\rho(\EE_{[1,m]}(h)+R_{(a_n)}^{[n]}(\idO))\geq  \frac{1}{D} - \|R_{(a_n)}^{[n]}(\idO)\| \geq \frac{1}{2D}\,,
	\end{align}
	where in the first inequality we lower-bounded $\EE_{[1,m]}(h)\geq D^{-1}\idO$ and, then implictly made use item~\ref{it:finiteV1} and Thm.~\ref{thm:loc3} by setting $m$ and $n$ sufficiently large. For this reason, it is sufficient to show that in the limit $n,m\rightarrow\infty$ the numerator goes to zero. The same two lemmas give the claim.
	
	\underline{Item~\ref{it:finiteV3}:} Notice that for right-localized transfer operators this relation holds exactly (see 
	Eq.~\eqref{eq:transferOperatorTranslation}). Then, using the definition of $M_{n,k}$:
	\begin{align}
		M_{n,k} := \lind^\rightarrow_{N|k}\circ \lind^\rightarrow_{N|k+N}\circ\dots\circ \lind^\rightarrow_{N|k+(n-1)N}\,,
	\end{align}
	we can obtain the identity:
	\begin{align}
		M_{n,k}&\norbra{X T_{k+nN}(Y)} = \lind^\rightarrow_{N|k}\circ \lind^\rightarrow_{N|k+N}\circ\dots\circ \lind^\rightarrow_{N|k+(n-1)N} \Big(X T_{N+(k+(n-1)N)}(Y)\Big)  = 
		\\
		&=\lind^\rightarrow_{N|k}\circ \lind^\rightarrow_{N|k+N}\circ\dots\circ \lind^\rightarrow_{N|k+(n-2)N} \Big(\lind^\rightarrow_{N|k+(n-1)N} (X )T_{N+(k+(n-2)N)}(Y) \Big) = 
		\\
		&= M_{n,k}(X) T_k(Y)\,.
	\end{align}
	Due to Eq.~\eqref{eq:200}, we also know that:
	\begin{align}
		\mu^{-n}_N \|\lind_N^n(Q) - M_{n,k}(Q)\| \leq 4 K^2 D^2 S_N(k) \|Q\|\,.
	\end{align}
	Then, a triangle inequality yields the claim.
\end{proof}

\subsection{Decay of correlations}\label{subsec:DecayOfCorrelations}

In this section we prove the following:
\begin{theorem}\label{thm:decayCorr}
	    For any two operators $X\in A_{[1, b]}$ and $Y\in\A_{[b+r, a]}$, where $b+r\leq a$ it holds that:
	\begin{align}
		|\omega_\beta^{[1,a]} (XY) - \omega_\beta^{[1,a]}(X)\omega_\beta^{[1,a]}(Y)| \lesssim \Delta(r)\|X\|\|Y\|\,,\label{eq:252}
	\end{align}
	where $\Delta(r)$ is a decreasing function depending on the regime of interaction decay as:
	\begin{align}
		&\,\,\quad\text{exponential} & \Delta(r) \lesssim e^{-\nu' r}\,;\qquad\;
		\\
		&\qquad\text{algebraic} & \Delta(r)\lesssim \frac{\log^{\alpha-1}(1+r)}{(1+r)^{\alpha-2}}\,;
		\\
		&\text{algebraic, 2-bodies} & \qquad\Delta(r)\lesssim \frac{1}{ (1+r)^{\alpha-2}}\,.\;\;
	\end{align}
    Moreover, let $\omega_\beta^\Z$ be the state obtained in Thm.~\ref{thm:thermodynamic-limit}. Then, the same kind of decay of correlations also apply to $\omega^\Z_\beta$ and for any observables $X\in A_{(-\infty, b]}$ and $Y\in\A_{[b+r, \infty)}$.
\end{theorem}

To prove this we first need a technical Lemma akin to Lemma~\ref{lemma:localization}, where we again define a map whose contractivity and locality properties can be controlled:
\begin{lemma}\label{lemma:decCorr}
	Given $n\in\N$, let $a_n := m + nN$, and $b_j := m+(j+1)N$, with $m:=N-\ell -1$. Define the operators $\{\gamma_{j}\}_{j\in \{-1,0,\dots,n-1\}}$ through the iteration:
	\begin{align}
		\begin{cases}
			\gamma_{n-1} := \idO\\
			\lambda_k := \|\lind_{(N, b_k)}(\gamma_k)\|\\
			\gamma_{k-1}:= \lambda_k^{-1}\,\lind_{(N, b_k)}(\gamma_k)
		\end{cases}\,.\label{eq:gammalambdaDef}
	\end{align}
	Also introduce the map:
	\begin{align}
		\widetilde{P}_k (Q) := \lambda_k^{-1} \gamma_{k-1}^{-1/2}\lind_{(N, b_k)}(\gamma_k^{1/2}Q\gamma_k^{1/2})\gamma_{k-1}^{-1/2}\,,
	\end{align}
	and its sequential power $\widehat{P}^{[i\to j]}:=\widehat{P}_{j}\circ\dots\circ \widehat{P}_{i+1}$, for $i<j$. Then, it holds that:
	\begin{enumerate}
		\item $\forall j \in \{0,\dots,n-1\}$, $\gamma_j\in \mathcal{C}(\vec{A})$, which implies that $D^{-1} \idO\leq \gamma_j\leq \idO$. Moreover, $\lambda_j = \Omega(\mathcal{Z}_N)$.\label{it:decCorr1}
		\item the map $\widetilde{P}_k$ is unital and completely positive, and it contracts the spectral diameter seminorm up to a small correction:\label{it:decCorr2}
		\begin{align}
			\|\widetilde{P}_k(Q)\|_{sp}\leq (1-\tfrac{1}{3}\delta) \|Q\|_{sp} + 4 \|Q\|_{m}\,.\label{eq:257}
		\end{align}
		Moreover, there exists a decreasing function $g_N(k)\lesssim S_N(k)$ such that the map  $\widetilde{P}^{[1\rightarrow j]}:\A_{[1,a_n]}\rightarrow\A_{[1,b_{n-1-j}]}$ acts on the seminorm from Eq.~\eqref{eq:seminorm} as:
		\begin{align}
			\|\widetilde{P}^{[1\rightarrow j]}(Q)\|_k \leq c_0 (g_N(k)\|Q\|_{sp} + \|Q\|_{k+jN})\,.\label{eq:258}
		\end{align}
		\item for all $X\in\A_{[1,jN]}$ and $Y \in \A_{[jN+r,a_n]}$ it holds that:\label{it:decCorr3}
		\begin{align}
			\| \widetilde{P}^{[(n-j)\rightarrow n]}(XY) - \widetilde{P}^{[(n-j)\rightarrow n]}(X)T_{-jN}(Y)\|\lesssim g_N(r)\|X\|\|Y\|\,.\label{eq:259}
		\end{align}
	\end{enumerate}
\end{lemma}
The proof of this fact is deferred to App.~\ref{app:tiltedOp}.
	
	\begin{proof}[Proof of Thm.~\ref{thm:decayCorr}]
		Let us introduce the convex set $\mathcal{X}(r)$ defined as:
		\begin{align}
			\mathcal{X}_C(r) := \{X = X^\dagger\in \mathcal{A}_{\N} \,|\; \|X\|_{sp}\leq r,\,\forall k\; \|X\|_k\leq C r g_N(k)\}\,,
		\end{align}
		where $C>c_0$ is an arbitrary constant and $g_N(k)$ is the function defined in Lemma~\ref{lemma:decCorr}. Then, let us introduce the forgetting coefficient:
		\begin{align}
			\eta_N(j) := \sup_{i,r> 0, X\in\mathcal{X}_C(r) } \;\frac{\|\widetilde{P}^{[i\rightarrow i+j]}(X)\|_{sp}}{r} \,.\label{eq:forgetCoeff}
		\end{align}
		This will play a crucial role in the estimation of the correlation decay.

        \begin{figure}
			\centering
			\includegraphics[width=.9\linewidth]{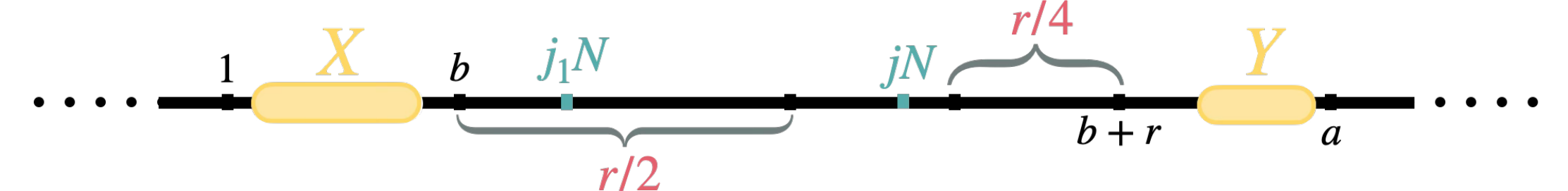}
			\caption{Depiction of the setting needed for the proof. We suppos that $X$ has support on $[1,b]$ and $Y$ on $[b+r,a]$, where we assume $a\geq b+r$, with $r$ large enough for $r\geq 4N$. Then, choose $(j_1N)$ and $(j N)$ to be the minimal multiples of $N$ greater than $b$ and $b+\tfrac{r}{2}$ respectively. Thanks to the assumption on $r$, $(jN)$ is at least at distance $(b+r)-(b+\tfrac{r}{2}+N) = \tfrac{r}{2}-N \geq \tfrac{r}{4}$ from the right boundary.}
			\label{fig:decaycorr}
		\end{figure}
        
		Consider the finite half-chain case, that is $X\in A_{[1, b]}$ and $Y\in\A_{[b+r, a]}$. We suppose $r\geq 4N$ (the regime where this is not the case can be covered by trivially enlarging the constant in Eq.~\eqref{eq:252}). Define $j_1$ to be the minimum integer such that $(j_1 N)\geq b$, and choose $j_2$ so that:
		\begin{align}
			jN := (j_1+j_2)N \in \sqrbra{b+\frac{r}{2}, b+\frac{r}{2} +N}\,.
		\end{align}
		Thanks to the assumption on $r$, $jN$ has a minimum distance of $r/4$ from the right boundary (see Fig.~\ref{fig:decaycorr}). Moreover, it holds that $j_2 \geq \frac{r}{2N}$. Let us introduce the state:
		\begin{align}
			\vartheta_j (Q) := \frac{\TrR{[1,a-jN]}{e^{-\beta H_{[1,a-jN]}} \gamma_{n-j-1}^{1/2}Q\gamma_{n-j-1}^{1/2}}}{\TrR{[1,a-jN]}{e^{-\beta H_{[1,a-jN]}} \gamma_{n-j-1}}}\,.
		\end{align}
		By construction $\omega^{[1,a]}_\beta (Q) =\vartheta_j  (\widetilde{P}^{[1\rightarrow j]}(Q)) $. This allows us to rewrite the expectation value of $XY$ as:
		\begin{align}
			\omega_\beta^{[1,a]} (XY) &= \vartheta_j  (\widetilde{P}^{[1\rightarrow j]}(XY))=
			\\
			&=  \vartheta_j  (\widetilde{P}^{[1\rightarrow j]}(X)T_{-jN}(Y))  + \norbra{\vartheta_j  (\widetilde{P}^{[1\rightarrow j]}(XY)-\widetilde{P}^{[1\rightarrow j]}(X)T_{-jN}(Y))}\,.\label{eq:266}
		\end{align}
        By construction $X\in\A_{[1,jN]}$ and $Y \in \A_{[jN + (r/4), a]}$, so that we can apply Eq.~\eqref{eq:259} to bound the parenthesis by $c_1g_N(r/4)\|X\|\|Y\|$. Then, consider for the moment the case in which $X=\idO$. Then, thanks to unitality of $\widetilde{P}^{[1\rightarrow j]}$, the relation above implies:
		\begin{align}
			|\omega_\beta^{[1,a]} (Y) -\vartheta_j  (T_{-jN}(Y)) |\leq c_1 g_N(r/4)\|Y\|.
		\end{align} 
		Also notice that $\vartheta_j  (\widetilde{P}^{[1\rightarrow j]}(X)) = \omega_{\beta}^{[1,a]}(X)$ exactly. Then, we can further simplify the expression in Eq.~\eqref{eq:266} since:
		\begin{align}
			 \hspace{-0.3cm}\vartheta_j  &(\widetilde{P}^{[1\rightarrow j]}(X)T_{-jN}(Y))  =
             \\
             &=\vartheta_j  (\widetilde{P}^{[1\rightarrow j]}(X))\vartheta_j  (T_{-jN}(Y)) +  \vartheta_j  \norbra{(\widetilde{P}^{[1\rightarrow j]}(X)-\vartheta_j  (\widetilde{P}^{[1\rightarrow j]}(X)) \idO)T_{-jN}(Y)}=
			\\
			&= \omega_\beta^{[1,a]} (X)  \omega_\beta^{[1,a]} (Y) + \norbra{\vartheta_j  ((\widetilde{P}^{[1\rightarrow j]}(X)-\vartheta_j  (\widetilde{P}^{[1\rightarrow j]}(X)) \idO)T_{-jN}(Y)) }\,,
		\end{align}
		where the norm of term inside of the last parenthesis is bounded as
        \begin{align}
            \left|\vartheta_j  ((\widetilde{P}^{[1\rightarrow j]}(X)-\vartheta_j  (\widetilde{P}^{[1\rightarrow j]}(X)) \idO)T_{-jN}(Y)) \right|\leq \|\widetilde{P}^{[1\rightarrow j]}(X)-\vartheta_j  (\widetilde{P}^{[1\rightarrow j]}(X))  \idO\| \|Y\|\,.
        \end{align}
		It remains to bound this quantity. Since the value of $\vartheta_j$  is a state, as noticed in Eq.~\eqref{eq:204} it holds that:
		\begin{align}
			\|\widetilde{P}^{[1\rightarrow j]}(X)-\vartheta_j  (\widetilde{P}^{[1\rightarrow j]}(X))  \idO\|\leq \|\widetilde{P}^{[1\rightarrow j]}(X)\|_{sp}\,.
		\end{align}
		In order to estimate the spectral diameter semi-norm above,  we first show that $\widetilde{P}^{[1\rightarrow j_1]}(X) \in \mathcal{X}_{C}(2\|X\|)$. Since $\widetilde{P}^{[1\rightarrow j_1]}$ is a unital, completely positive map, we have that:
		\begin{align}
			\|\widetilde{P}^{[1\rightarrow j_1]}(X) \|_{sp}\leq \|X\|_{sp}\leq 2 \|X\|\,.
		\end{align}
		Moreover, by applying Eq.~\eqref{eq:258}, we also have:
		\begin{align}
			\|\widetilde{P}^{[1\rightarrow j_1]}(X) \|_k \leq c_0(g_N(k)\|X\|_{sp} + \|X\|_{k+j_1N})\leq  2c_0 g_N(k)\|X\|\,,
		\end{align}
		where in the last step we used the fact that $X\in\A_{[1,j_1N]}$, which means that $\|X\|_{k+j_1N} = 0$ for all $k\geq 0$. This proves the membership of $\widetilde{P}^{[1\rightarrow j_1]}(X)$ in $\mathcal{X}(2\|X\|)$. This allows us to give the upper-bound:
		\begin{align}
			\|\widetilde{P}^{[1\rightarrow j]}(X) \|_{sp} = \|\widetilde{P}^{[j_1\rightarrow (j_1+j_2)]}(\widetilde{P}^{[1\rightarrow j_1]}(X))\|_{sp}\leq 2 \eta_N(j_2)\|X\|\,,
		\end{align}
		where we used the definition of forgetting coefficient. Then, putting everything together gives:
		\begin{align}
			|\omega_\beta^{[1,a]} (XY) -\omega_\beta^{[1,a]} (X)  \omega_\beta^{[1,a]} (Y) |\lesssim \norbra{\eta_{N}\norbra{\left \lfloor\frac{r}{2N}\right\rfloor}+g_N\norbra{\frac{r}{4}}}\|X\|\|Y\|\label{eq:275}
		\end{align}

		It remains to give an estimate of the quantities on the right hand side of the equation above. First, notice that $g_N(r)\lesssim S_N(r) = \sum_{j\geq0} \Xi(r+j N)$, where $\Xi(r)$ was defined in Eq.~\eqref{eq:XiDef}. Then, in the three cases of interest we have:
		\begin{align}
			&\text{\underline{exponential:}}\nonumber 
			\\
			 &g_N(r)\lesssim e^{-\nu r}\sum_{j\geq 0 } e^{-j\nu N} \lesssim e^{-\nu r}\,;\qquad\qquad\;\;\,
			\\
			&\text{\underline{algebraic:}} \nonumber
			\\
			 &g_N(r)\lesssim \sum_{j\geq 0 } \min\left\{\frac{N}{(1+r+j N)^{\alpha-1}},\frac{1}{(1+r+j N)^{\alpha-2}}\right\}+\norbra{\frac{\log(e+r+j N)}{(1+r+j N)}}^{\alpha-1}\lesssim \nonumber
			 \\
			 &\qquad\;\;\lesssim \frac{\log^{\alpha-1}(e+r)}{(1+r)^{\alpha-2}}\,;
			\\
			&\text{\underline{algebraic, 2-bodies:}} \nonumber
			\\
			 &g_N(r)\lesssim \sum_{j\geq 0 }\min\left\{\frac{N}{(1+r+j N)^{\alpha-1}},\frac{1}{(1+r+j N)^{\alpha-2}}\right\}\lesssim \frac{1}{ (1+r)^{\alpha-2}}\,.
		\end{align}
		Then, the last element missing to estimate is the forgetting coefficient. 
		In the case of an exponential decaying interaction, we can estimate $\eta_N(j)$ by first noticing that for all $Q\in\mathcal{X}_C(r)$:
		\begin{align}
			\|\widetilde{P}_j(Q)\|_{sp}&\leq (1-\tfrac{1}{3}\delta + 4C g_N(m)) r\,;
			\\
			\|\widetilde{P}_j(Q)\|_{k}&\leq C  \norbra{\frac{c_0}{C}+ \frac{g_N(k+N)}{g_N(k)}}g_N(k) r\,,\label{eq:280}
		\end{align}
		where we applied Eq.~\eqref{eq:257} and Eq.~\eqref{eq:258}, together with the definition of $\mathcal{X}_C(r)$ and we introduced the integer $m:= a-jN$. Let us choose $N$ and $a$ large enough so that:
		\begin{align}
			4C g_N(m)\leq \frac{\delta}{6}\,; \qquad\qquad\qquad\norbra{\frac{c_0}{C}+ \frac{g_N(k+N)}{g_N(k)}}= (1-\tfrac{\delta}{6})\,.
		\end{align}
		This is possible for exponentially decaying interactions, since $\frac{g_N(k+N)}{g_N(k)} = \Omega{e^{-\nu N}}$. For such an $N$, it holds that $\widetilde{P}_j\mathcal{X}_C(r)\subseteq \mathcal{X}_C(q r)$, with $q = (1-\tfrac{\delta}{6})$.  Then, the forgetting coefficient can be upper-bounded as:
		\begin{align}
			\eta_N(j) \leq  \sup_{r\geq 0, X\in\mathcal{X}_C(r) } \;\frac{(q^j r)}{r} = e^{-j \log(1/q)} \,.
		\end{align}
		This gives the desired exponential decay for $\nu' := \min\{\nu/4, \log(1/q)/(2N)\}$ (see Eq.~\eqref{eq:275}). 
        
		The same kind of argument cannot be applied to algebraically decaying interactions, since in this case $\frac{g_N(k+N)}{g_N(k)}\rightarrow 1$ for $k\rightarrow\infty$. For this reason, we need an alternative route to relate $\eta_N(j)$ to $g_N(j)$. For bookeeping, denote by $o_j$  the seminorm $o_j:= \|\widetilde{P}^{[1\rightarrow j]}(Q)\|_{sp}$. Then, Eq.~\eqref{eq:258} and the condition $Q\in\mathcal{X}_C(r)$ gives:
		\begin{align}
			\|\widetilde{P}^{[1\rightarrow j]}&(Q)\|_m = 
            \\
            &=\|\widetilde{P}^{[j-L\rightarrow L]}(\widetilde{P}^{[1\rightarrow j-L]}(Q))\|_m\leq c_0 (g_N(m)o_{j-L} + \|\widetilde{P}^{[j-L\rightarrow j-L]}(Q)\|_{m+LN})\leq \\
			\\
			&\leq c_0 g_N(m)o_{j-L} + c_0C \norbra{\frac{c_0}{C}+ \frac{g_N(k+N)}{g_N(k)}}g_N(LN) r\,,
		\end{align}
		where the second step is akin to the one done in Eq.~\eqref{eq:280}. Let $\tilde{c} := \sup_{k,N} c_0C \norbra{\frac{c_0}{C}+ \frac{g_N(k+N)}{g_N(k)}}$. Then, we can use the estimate just obtained together with Eq.~\eqref{eq:257} to give:
		\begin{align}
			o_{j+1}\leq (1-\tfrac{1}{3}\delta) o_j + 4\|\widetilde{P}^{[1\rightarrow j]}(Q)\|_m\leq (1-\tfrac{1}{3}\delta)o_j +4c_0 g_N(m)o_{j-L}  +4 \tilde{c}g_N(LN) r\label{eq:286}
		\end{align}
		At this point, we make a key assumption on $g_N(r)$. Namely we say that $g_N$ satisfies the doubling property if:
		\begin{align}
			g_N(r)\leq D_2 \,g_N(2r)\,.
		\end{align}
		This property holds in the case of algebraic decay (both with and without logarithms), but not for the exponential case. Then, pick any $M\leq \frac{n}{2}$, and for every $j\in\{2n-M,2n-M+1,\dots,2n-1\}$, define the length $L_j := j-n$. With this choice, Eq.~\eqref{eq:286} becomes:
		\begin{align}
			o_{j+1}&\leq (1-\tfrac{1}{3}\delta) o_j + 4\norbra{c_0 g_N(m)o_{j-L_j}  + \tilde{c}g_N(L_jN) r}\leq 
			\\
			&\leq (1-\tfrac{1}{3}\delta) o_j  +4\norbra{c_0 g_N(m)o_{n} +  D_2\tilde{c}g_N(nN) r}\,,
		\end{align}
		where we implicitly used the doubling property to bound $g_N(L_jN)\leq D_2g_N(2L_jN)\leq D_2g_N(nN)$, and the last step follows from the fact that $L_j\geq \frac{n}{2} $ for all $j$ (thanks to the assumption on $M$). This gives an error term $E_n$ which is independent of $j$. Then, setting $q:=(1-\tfrac{1}{3}\delta)$, we can iterate the relation above $M$ times to get:
		\begin{align}
			o_{2n} \leq q o_{2n-1} + E_n &\leq q^2 o_{2n-2}+(1+ q) E_n \leq \dots \leq q^M o_{2n-M} +\norbra{\frac{ 1-q^M}{1-q}} E_n\leq
			\\
			&\leq \norbra{q^M +4 c_0g_N(m)\norbra{\frac{ 1-q^M}{1-q}} }o_n + \norbra{\norbra{\frac{ 1-q^M}{1-q}}D_24\tilde{c}}g_N(nN) r\,,
		\end{align}
		where in the last step we used the fact that, since $\widetilde{P}_k$ is unital, $o_{i+1}\leq o_i$ so in particular $o_{2n-M}\leq o_n$. Denote the first parenthesis above by $e_0$ and the latter by $e_1$. If we divide left and right hand side by $r$ and we take the supremum from Eq.~\eqref{eq:forgetCoeff} independently on both sides we get:
		\begin{align}
			\eta_N(2n) \leq e_0 \eta_N(n) + e_1 g_N(nN)\,\qquad\implies\qquad\frac{\eta_N(2n)}{g_N(2nN)} \leq e_0 D_2\frac{\eta_N(n)}{g_N(nN)} + e_1 D_2\,,
		\end{align}
		where we implicitly used the doubling property of $g_N$. At this point, choose $M$ and $N$ large enough, so that $e_0 D_2 \leq \tfrac{1}{2}$. Moreover, let $n_0$ be some fixed integer such that $n_0\geq M$, and denote by $n_j := 2^j n_0$. The relation above can be iterated to give:
		\begin{align}
			\frac{\eta_N(2n_j)}{g_N(2n_jN)}\leq \frac{1}{2}\norbra{\frac{\eta_N(2n_{j-1})}{g_N(2n_{j-1}N)}} + e_1 D_2 \leq \dots \leq\frac{1}{2^j}\norbra{\frac{\eta_N(2n_{0})}{g_N(2n_{0}N)}} + 2e_1D_2(1-2^{-j}) \leq C\,.
		\end{align}
		This shows that for all powers of $2$, it holds that $\eta_N(n_j) \leq C g_N(n_jN)$. Then, let $n_j\leq n\leq n_{j+1}$. We can prove the same result using the doubling property once again, since:
		\begin{align}
			\eta_N(n) \leq \eta_N(n_j) \leq C g_N(n_jN) \leq CD_2  g_N(n_{j+1}N)\leq CD_2  g_N(n N)\,,
		\end{align}
		where in the first step we used the fact that the forgetting coefficient is monotonically decreasing, and in the last the fact that $n\leq n_{j+1}$. This proves that $\eta_N(n)\lesssim g_N(n)$ also for algebraically decaying interactions. Plugging this relation in Eq.~\eqref{eq:275}  proves the theorem for half-chains of any size (including $a\rightarrow\infty$). Then, translational invariance, together with  the limit $\omega_{\beta}^\Z(Q) = \lim_{k\rightarrow\infty} \omega_{\beta}^\N(T_kQ)$, gives the second part of the claim.
	\end{proof}

	\section{From decay of correlations to analyticity}\label{sec:analytic}

In Sec.~\ref{sec:transferOperator} the use of a transfer operator method allowed for the proof of the existence of a thermodynamic limit (Thm.~\ref{thm:thermodynamic-limit}) which satisfies clustering of correlations (Thm.~\ref{thm:decayCorr}). These results are completely analogous to the ones of~\cite{ruelle1968statistical}. Still, as it happened in the classical case, this is not enough to prove the absence of phase transitions. In order to do so we need to show the analyticity of the free energy density in a bounded strip around the real axis ($\beta_0>0$). In the classical case this was done in~\cite{dobrushinAnalyticityCorrelationFunctions1973,cassandro1981renormalization}. Here, inspired by~\cite{cassandro1981renormalization}, we introduce a similar decimation technique to prove that the partition function is zero--free in a specific region independent of the system size. In particular, we show that only two ingredients are needed for this result: namely, 
\begin{enumerate}[label=(\roman*)]
	\item clustering of correlations of the type:
	\begin{align}
		\big|\omega^{[1,a]}_{\beta_0}(XY)-\omega^{[1,a]}_{\beta_0}(X)\,\omega^{[1,a]}_{\beta_0}(Y)\big|\le\Delta(r)\|X\|\|Y\|\,,\label{eq:finiteClustering}
	\end{align}
	for all $a$ and $X\in\mathcal A_{[1,b]}$, $Y\in\mathcal A_{[b+r,a]}$; and
	\item the existence of Lieb-Robinson bound of the following form: for all $T<\infty$, there exists a function $\theta_{T}(r)\rightarrow 0$ as $r\rightarrow\infty$ such that for any single-site observable $O$ and all $a$ it holds that:
	\begin{align}
		\sup_{|t|\le T}\big\|\tau^{H_{[1,a]}}_t(O)-\mathbb E_{B_r(x)}\big[\tau^{H_{[1,a]}}_t(O)\big]\big\|\le\theta_T(r)\|O\|.\label{eq:LRcondition}
	\end{align} 
\end{enumerate}

\begin{figure}
	\centering
	\includegraphics[width=1.0\linewidth]{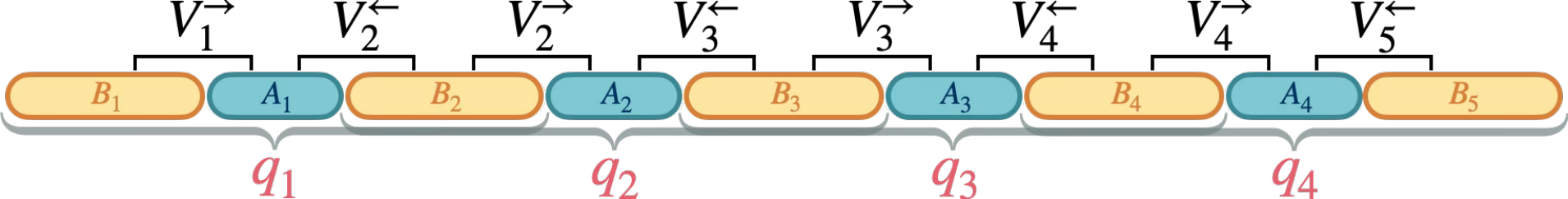}
	\caption{Schematic depiction of the decomposition used for the decimation technique in our proof. We first divide the lattice in alternating blocks, of  size $L$ (for the $A$-blocks) and $M$ (for the $B$-blocks), with $M\geq L$. Then, we decompose the Hamiltonian in three parts: $H_0$, which only contains the parts of the Hamiltonian that do not connect different blocks; $V$ containing all the interactions that connect consecutive blocks; and $W$ containing all the remaining interactions. Moreover, each $q_k(z)$ in Eq.~\eqref{eq:327a} is defined on a group of three blocks centered in $A_k$. Making $M$ large enough, makes each of these factors effectively independent from one other, preventing double counting. All the effects arising from the interactions between different $q_k(z)$ factors and from the presence of interactions connecting far away blocks is encoded in $\Xi_{\Lambda}(z, \boldsymbol{\lambda})$.}
	\label{fig:decimationscheme}
\end{figure}

This is done as follows: we partition the chain in a series of alternating blocks $\{A_i\}$ and $\{B_i\}$, so that $|A_i| = L$ and $|B_i| = M$ with $M\geq L$  (see Fig.~\ref{fig:decimationscheme}). Let $n$ be the number of $A$-blocks, and let $(n+1)$ the one of $B$-blocks, so that the full lattice is given by $\Lambda := (\sqcup_{i=1}^n A_i)\sqcup(\sqcup_{i=1}^{n+1} B_i)$. Then, we split the Hamiltonian as $H_\Lambda :=H_0 +H_1=H_0+ V + W$, where:
\begin{enumerate}
	\item $H_0$ contains all the interactions fully localized within each block, i.e., $H_0 := \sum_{X\in \{\{A_i\}, \{B_i\}\}} H_X$;
	\item $V$ contains interactions that connect nearby blocks. Moreover, we use the notation $V_i^\rightarrow$ for the interaction Hamiltonian between $B_i$ and $A_i$, and $V_i^\leftarrow$ for the one between $B_i$ and $A_{i-1}$ (see Fig.~\ref{fig:decimationscheme}). With this notation $V:= \sum_{i} (V_i^\rightarrow+V_i^\leftarrow)$, where by definition $V_1^\leftarrow = V_{n+1}^\rightarrow=0$;
	\item and finally $W$ contains the rest of the long range interactions (i.e., $W:= H - H_0 -V$).
\end{enumerate}

The main idea behind this decomposition of the Hamiltonian is that we are able to show a particular factorization of the partition function:
\begin{lemma}\label{lemma:partFDecomp}
	Let $H_\Lambda$ be a translationally invariant one-dimensional Hamiltonian, and let $\Psi_\Lambda^i := \sum_{x\in \Lambda} \sum_{r} \psi_{x,x+r}^i$ be any translationally invariant perturbation such that:
	\begin{align}
		\sum_{r\geq 1} r \, \|\psi_{0,r}^i\| <\infty\,.
	\end{align}
	Introduce the vector  of susceptibilities $\boldsymbol{\lambda}=\{\lambda_1,\dots, \lambda_m\}$, and define the generalized partition function:
	\begin{align}
		\mathcal{Z}_\Lambda (z, \boldsymbol{\lambda}):= \Tr{e^{-z( H_\Lambda + \sum_{i=1}^m \;\lambda_i \Psi_{\Lambda}^i)}} \,,
	\end{align}
	where $z\in \CC$ and $\boldsymbol{\lambda}\in \CC^m$. Then, we can express $\mathcal{Z}_\Lambda (z, \boldsymbol{\lambda})$ as:
	\begin{align}
		\mathcal{Z}_\Lambda (z, \boldsymbol{\lambda}) = \norbra{\prod_{i=1}^n\mathcal{Z}_{A_i}(z)\prod_{i=1}^{n+1}\mathcal{Z}_{B_i}(z) } \norbra{\prod_{k=1}^n q_k(z)} \Xi_{\Lambda}(z, \boldsymbol{\lambda})\,,\label{eq:partFDecomp}
	\end{align}
	where each $q_k(z)$ is given by:
	\begin{align}
		q_k(z)=
		\frac{\operatorname{Tr}\exp\!\left[-z\left(
			H_{B_k}+H_{A_k}+H_{B_{k+1}}
			+V_k^\rightarrow+V_{k+1}^\leftarrow\right)\right]}
		{Z_{B_k}(z)Z_{A_k}(z)Z_{B_{k+1}}(z)}\,,\label{eq:327a}
	\end{align}
	and $\Xi_{\Lambda}(z, \boldsymbol{\lambda})$ is the generalized partition function of a hard-core polymer gas.
\end{lemma}
This Lemma shows the main idea behind the decomposition of $H_\Lambda$: we first isolate the contribution from the non-interacting blocks (the first parenthesis in Eq.~\eqref{eq:partFDecomp}); then, we make use of the $B$-blocks to decouple the action of each interaction term from $V$, so that it can be evaluated on the $A$-blocks alone (the second parenthesis in Eq.~\eqref{eq:partFDecomp}); and finally, the remaining term can be expressed in terms of  a polymer gas whose partition function can be made zero--free by choosing $M$ and $L$ large enough (but, importantly, finite) using the Kotecky-Preiss criterion~\cite{kotecky_cluster_1986}.

With this decomposition in hand,  we are able to prove the following:
\begin{theorem}\label{thm:analyticity}
	Let $H_\Lambda$ be a translationally invariant one-dimensional Hamiltonian satisfying:
	\begin{enumerate}
		\item bounded energy across surfaces, i.e., such that  $F_1$ from Eq.~\eqref{eq:Fconstants} is finite;\label{it:thmAn1}
		\item clustering of correlations as in Eq.~\eqref{eq:finiteClustering}, for some $\Delta(r)\rightarrow0$ as $r\rightarrow\infty$;\label{it:thmAn2}
		\item a Lieb-Robinson bound as in Eq.~\eqref{eq:LRcondition}, for some  $\theta_{T}(r)\rightarrow 0$ as $r\rightarrow\infty$.\label{it:thmAn3}
	\end{enumerate} 
	Let $\Psi_\Lambda^i := \sum_{x\in \Lambda} \sum_{r} \psi_{x,x+r}^i$ be any  translationally invariant perturbation as in Lemma~\ref{lemma:partFDecomp}. Take a holomorphic branch of the logarithm normalized to agree with the real logarithm on the real slice. Then, for any $\beta_0>0$, there exist $r_\beta, r_{\boldsymbol{\lambda}}>0$ such that:
	\begin{align}
		\F_{z} (H_\Lambda, \boldsymbol{\lambda}) := \lim_{\Lambda\rightarrow\Z} \; \frac{1}{(-z)|\Lambda|}\log \Tr{e^{-z\norbra{H_\Lambda + \sum_{i=1}^m \;\lambda_i \Psi_{\Lambda}^i}}}\,\label{eq:303}
	\end{align}
	is jointly holomorphic for:
	\begin{align}
		|z-\beta_0|< r_\beta\,, \qquad\qquad |\lambda_i|<r_{\boldsymbol{\lambda}}\,,\;\;\; \forall \,i\,.
	\end{align}
\end{theorem}

\begin{proof}
	First, we prove that for any $\beta_0>0$ and real $\boldsymbol{\lambda}$ the limit converges. This follows from translational invariance, together with the assumption in item~\ref{it:thmAn1}. Indeed, let $\Lambda_{m+n} = \Lambda_m \bigcup \Lambda_n$, where $\Lambda_m/\Lambda_n$ are contiguous intervals of size $m/n$. For simplicity, denote by $H_{m+n}$ the Hamiltonian on $\Lambda_{m+n}$, and decompose it as $H_{m+n} = H_m + H_n + V_{m|n}$. Moreover, let $\Psi_{m+n}(\boldsymbol{\lambda}):= \sum_i \lambda_i\Psi_{\Lambda}^i$ be defined on $\Lambda_{m+n}$, and decompose it as $\Psi_{m+n}(\boldsymbol{\lambda}) = \Psi_{m}(\boldsymbol{\lambda}) +\Psi_{n}(\boldsymbol{\lambda}) +\Psi_{m|n}(\boldsymbol{\lambda}) $ Also denote by $Z_{m+n}(\beta_0, \boldsymbol{\lambda})$ the partition function:
	\begin{align}
		Z_{m+n}(\beta_0,\boldsymbol{\lambda}) := \Tr{e^{-\beta_0( H_{m+n}+\Psi_{m+n}(\boldsymbol{\lambda}) )}}\,.
	\end{align}
	It should be noticed that, thanks to translational invariance, $Z_{m}(\beta_0, \boldsymbol{\lambda})$ and $Z_{n}(\beta_0, \boldsymbol{\lambda})$ defined in terms of $H_m/\Psi_{m}(\boldsymbol{\lambda})$ and $H_n/\Psi_{n}(\boldsymbol{\lambda})$ respectively are actually terms from the same sequence. Then, using the QBP operator and arguments akin to the proof of Lemma~\ref{lemma:QBPprop}.\ref{it:QBP1} we have that:
	\begin{align}
		\log Z_{m+n}(\beta_0,\boldsymbol{\lambda}) &= \log \Tr{\Phi_{m|n}(\boldsymbol{\lambda})e^{-\beta_0 (H_{m}+H_n+\Psi_{m}(\boldsymbol{\lambda})+\Psi_{n}(\boldsymbol{\lambda}))}\Phi_{m|n}^\dagger(\boldsymbol{\lambda})}\leq
		\\
		&\leq \log \norbra{K^2_{\boldsymbol{\lambda}}\Tr{e^{-\beta_0 (H_{m}+\Psi_{m}(\boldsymbol{\lambda}))}}\Tr{e^{-\beta_0 (H_n+\Psi_{n}(\boldsymbol{\lambda}))}}}\leq
		\\
		&\leq\log Z_{m}(\beta_0,\boldsymbol{\lambda})+\log Z_{n}(\beta_0,\boldsymbol{\lambda})+ 2\log K_{\boldsymbol{\lambda}}\,,
	\end{align}
	for some positive constant $K_{\boldsymbol{\lambda}}$ independent of the system size.
	Let $a_{k} := \log Z_{k}(\beta_0,\boldsymbol{\lambda})+2\log K_{\boldsymbol{\lambda}}$. The relation above implies that $a_{m+n}\leq a_m + a_n$, that is, $\{a_k\}$ is a subadditive sequence. Then, by Fekete's lemma the following limit:
	\begin{align}
		\lim_{n\rightarrow\infty} \, \frac{a_n}{n} = \lim_{n\rightarrow\infty} \, \frac{\log Z_{n}(\beta_0,\boldsymbol{\lambda})+2\log K_{\boldsymbol{\lambda}}}{n} = \lim_{n\rightarrow\infty} \, \frac{\log Z_{n}(\beta_0,\boldsymbol{\lambda})}{n} \,\label{eq:308}
	\end{align}
	exists. This shows that the Eq.~\eqref{eq:303} is well-defined on the real  line and for real $\boldsymbol{\lambda}$.
	
	It remains to be proven that there exists a neighborhood for which $\F_{z} (H_\Lambda, \boldsymbol{\lambda})$ is holomorphic. First, let us apply Lemma~\ref{lemma:partFDecomp} to rewrite Eq.~\eqref{eq:303} as:
	\begin{align}
		\F_{z} (H_\Lambda, \boldsymbol{\lambda}) = \lim_{\Lambda\rightarrow\Z} \; \frac{1}{(-z)|\Lambda|}\norbra{\sum_{i}\norbra{\log \mathcal{Z}_{A_i}(z)+\log\mathcal{Z}_{B_i}(z)} +\sum_k \log q_k(z) + \log \Xi_{\Lambda}(z, \boldsymbol{\lambda})}\,.
	\end{align}
	Thanks to translational invariance $\log\mathcal{Z}_{A_i}(z)$ is independent of $i$ (and similarly for $\log\mathcal{Z}_{B_i}(z)$ and $q_k(z)$). Moreover, by construction $|\Lambda| = n(L+M)+M$, so that we can take the limit for the first three terms above to obtain:
	\begin{align}
		\lim_{\Lambda\rightarrow\Z} \; \frac{1}{(-z)|\Lambda|}&\norbra{\sum_{i}\norbra{\log \mathcal{Z}_{A_i}(z)+\log\mathcal{Z}_{B_i}(z)} +\sum_k \log q_k(z)} = \nonumber
		\\
		&\qquad\qquad\qquad\qquad\qquad=\frac{1}{(-z)(L+M)} \norbra{\log\mathcal{Z}_{A}(z)+\log\mathcal{Z}_{B}(z)+ \log q(z)}\,.
	\end{align}
	Since each term is evaluated for finite $L/M$, this part of the limit is automatically holomorphic. It remains to characterize the behavior of $\Lambda^{-1}\log \Xi_{\Lambda}(z, \boldsymbol{\lambda})$. In particular, it is shown in Lemma~\ref{lemma:KP} that $\Xi_{\Lambda}(z, \boldsymbol{\lambda})$ satisfies Kotecký–Preiss criterion\cite{kotecky_cluster_1986} for $M$ and $L$ large enough, which implies that the limit exists and is uniformly bounded~\cite{friedli2017statistical}. By applying Montel's theorem, this proves the existence of a converging subsequence whose limit is holomorphic on a disc. Now, suppose that there was more than one possible limit. These would need to agree on the intersection between the disc and the real line $\beta_0>0$ and $\boldsymbol{\lambda}\in \RR^{m}$ with the limit obtained in Eq.~\eqref{eq:308}; thanks to the identity theorem, this imply that the two functions need to coincide. This proves the uniqueness of the limit, concluding the proof.
\end{proof}

The next two subsections are dedicated to the proof of Lemma~\ref{lemma:partFDecomp} and of the Kotecký–Preiss criterion in Lemma~\ref{lemma:KP}.

\subsection{Decomposition of the partition function in blocks}

The aim of this section is to prove the decomposition in Eq.~\eqref{eq:partFDecomp}. To do so, it is useful to introduce the $\star$-time ordering operator $\T_\star$, which acts on time ordered exponentials as follows:
\begin{align}
	&\T_\star\norbra{\T\exp \norbra{\int_0^t \de s\; A(s)}\T\exp \norbra{\int_0^t \de u\; B(u)}} = \nonumber
	\\
	&=\sum_{n=0}^\infty\sum_{m=0}^\infty \int_{0}^{t}\de s_1 \dots\int_{0}^{s_{n-1}}\de s_{n}\int_{0}^{t}\de u_1 \dots\int_{0}^{u_{m-1}}\de u_{m} \; \T\norbra{A(s_1)\dots A(s_n) B(u_1)\dots B(u_m)}\,,\label{eq:starOrdering}
\end{align}
that is, as a time-ordering which acts at the same time on the time variable $s$ and $u$. The action of $\T_\star$ can naturally be extended to partial traces of time ordered exponentials in the same way. Moreover, let us also introduce the $\star$-ordered thermal expectation value $\omega_{\beta,\star}^{H} := \omega_{\beta}^{H}\circ \T_\star$, where we highlighted the dependence on the Hamiltonian used. The following lemma characterizes this operation:
\begin{lemma}\label{lemma:starComp}
	Let $\T_\star$ act on time ordered exponentials as in Eq.~\eqref{eq:starOrdering}. Then, for general time dependent observables $A(s)$ and $B(u)$, it holds that:
	\begin{align}
		\T_\star\norbra{\T\exp \norbra{\int_0^t \de s\; A(s)}\T\exp \norbra{\int_0^t \de u\; B(u)}} = \T\exp \norbra{\int_0^t \de v\; \norbra{A(v)+B(v)}}\,.\label{eq:starComp}
	\end{align}
\end{lemma}
\begin{proof}
	The equality in Eq.~\eqref{eq:starComp} directly follows from the definition of the operator $\T_\star$. Indeed, consider a single element of the sum of Eq.~\eqref{eq:starOrdering}, e.g., with $n$ terms coming from the $A$-exponential, and $m$ coming from $B$. Then, up to a zero-measure set, we can assume that $s_1\neq \dots \neq s_n \neq u_1\neq \dots \neq u_m$, so that the time-ordering is unambiguous. We can divide the domain of integration in terms of binary words $w\in\{A,B\}^*$, such that $|w| = n+m$, and the number of terms equal to $A$ is $|w_A|  =n $. In this way, each $w$ corresponds to a specific region of the integral, depending on the order induced on $\{A(s_i)\}$ and $\{B(u_j)\}$ by the time ordering operator. For example, for $n=1$ and $m=2$, the word $w = B A B$ corresponds to the term:
	\begin{align}
		\int_0^t \de u_1 \int_{0\leq s_1< u_1}\de s_1 \int_{0\leq u_2< s_1}\de u_2\; B(u_1) A(s_1) B(u_2)\,.\label{eq:307}
	\end{align}
	For compactness, associate to each word $w$ an array of time-dependent operators $C^w$, such that $C^w_i(v_i) = A(v_i)$ if $w_i = A$ (and similarly for $B$). Also, associate to each word a relabeling of $\{s_i\}_{i\in\{1,\dots n\}}$ and $\{u_i\}_{i\in\{1,\dots m\}}$ to $\{v_i\}_{i\in\{1,\dots n+m\}}$ as follows: if $i$ corresponds to the position of the $j$-th $A$ in $w$, let $v_i=s_j$; otherwise if it corresponds to the $k$-th $B$, let $v_i = u_k$. With this convention, we can rewrite Eq.~\eqref{eq:307} as:
	\begin{align}
		{\text{Eq.~\eqref{eq:307}}}= \int_0^t \de v_1\int_0^{v_{1}}\de v_2 \int_0^{v_{2}}\de v_3 \; C^{BAB}_1(v_1) C^{BAB}_2(v_2)C^{BAB}_3(v_3)\,.
	\end{align}
	More generally, Eq.~\eqref{eq:starOrdering} takes the compact form:
	\begin{align}
		&\T_\star\norbra{\T\exp \norbra{\int_0^t \de s\; A(s)}\T\exp \norbra{\int_0^t \de u\; B(u)}} = \nonumber
		\\
		&\qquad=\sum_{n=0}^\infty\sum_{m=0}^\infty \sum_{\substack{w\in\{A,B\}^*, \,|w| = n+m\\
				|w_A|=n}}\int_{0}^{t}\de v_1 \dots\int_{0}^{v_{n+m-1}}\de v_{n+m}\; C_1^{w}(v_1)\dots C_{n+m}^{w}(v_{n+m}) = 
		\\
		&\qquad=\sum_{\ell=0}^\infty \sum_{I\subseteq [1,\ell]}\int_{0}^{t}\de v_1 \dots\int_{0}^{v_{\ell-1}}\de v_{\ell}\; C_1^{w_I}(v_1)\dots C_{\ell}^{w_I}(v_{\ell}) \,,\label{eq:310}
	\end{align}
	where in the last line we introduced the bijection between subsets of $[1,\ell]$ and words of size $\ell$ given by $I\rightarrow w_{I}$, where $(w_I)_i = A$ if $i\in I$ and $(w_I)_i = B$ otherwise. 
	
	On the other hand, by expanding in Dyson series the right hand side of Eq.~\eqref{eq:starComp} we also obtain:
	\begin{align}
		&\T\exp \norbra{\int_0^t \de v\; \norbra{A(v)+B(v)}}=\nonumber
		\\
		&= \sum_{\ell=0}^\infty \int_{0}^{t}\de v_1 \dots\int_{0}^{v_{\ell-1}}\de v_{\ell}\; (A(v_1)+B(v_1))\dots(A(v_\ell)+B(v_\ell)) =
		\\
		&=\sum_{\ell=0}^\infty \sum_{I\subseteq [1,\ell]}\int_{0}^{t}\de v_1 \dots\int_{0}^{v_{\ell-1}}\de v_{\ell}\; C_1^{w_I}(v_1)\dots C_{\ell}^{w_I}(v_{\ell})\,,\label{eq:312}
	\end{align}
	where in the last step we simply expanded the product. Comparing Eq.~\eqref{eq:310} and Eq.~\eqref{eq:312} gives the claim.
\end{proof}

With this definition in hand, we can express the generalised partition function as follows:
\begin{lemma}
	Let $\Psi(\boldsymbol{\lambda}):= \sum_i \lambda_i\Psi_{\Lambda}^i$. Define
	$\mathcal{W}$ and $\mathcal{Q}$ to be respectively the sets of all interaction edges corresponding to Hamiltonian terms in $W$ or $\Psi(\boldsymbol{\lambda})$, so that:
	\begin{align}
		W := \sum_{e\in \mathcal{W}} \; \tilde{h}_e = \sum_{e\in \mathcal{W}} \sum_{\substack{x\in C_e\\ y\in D_e}} F(|x-y|)\,h_{x,y} \,;\qquad\qquad\Psi(\boldsymbol{\lambda}) := \sum_{e\in \mathcal{Q}} \tilde{\psi}_{e}(\boldsymbol{\lambda}) :=\sum_{\substack{e\in \mathcal{Q}\\ i}} \sum_{\substack{ x\in C_e\\ y\in D_e}}\lambda_i \psi^i_{x,y}\,,
	\end{align}
	where we implicitly defined the endpoints of $e := \{C_e, D_e\}$. Denote by $X_z(v) := \tau_{-iz v}^{H_0}(V)$ the complex-timed evolved operators, and introduce the notation:
	\begin{align}
		\mathcal{V}_i(z) :&= \T e^{-z \int_{0}^{1}\de v\;(V_i)_z(v)}\,;
		\\
		U_e(z) :&= \norbra{\T \exp\norbra{-z \int_{0}^{1}\de v\; (\tilde{h}_e)_z(v)} -\idO}\,;
		\\
		Q_e(z, \boldsymbol{\lambda}) :&= \norbra{\T \exp\norbra{-z \int_{0}^{1}\de v\; (\tilde{\psi}_{e}(\boldsymbol{\lambda}))_z(v)} -\idO}\,.
	\end{align}
	Then, the following equality holds:
	\begin{align}
		\frac{\mathcal{Z}_\Lambda (z, \boldsymbol{\lambda})}{\prod_{i}\mathcal{Z}_{A_i}(z)\mathcal{Z}_{B_i}(z)} =\sum_{E\subseteq\mathcal{W}}\sum_{G\subseteq\mathcal{Q}}\omega_{z,\star}^{H_0}\norbra{\prod_i\mathcal{V}_i(z)\prod_{e\in E} U_e(z)\prod_{g\in G} Q_g(z,\boldsymbol{\lambda})} \,.\label{eq:320}
	\end{align}
	where $\omega_{z,\star}^H$ is the extension of $\omega_{\beta,\star}^{H}$ to complex temperatures. 
\end{lemma}

\begin{proof}
	This result is a direct application of the Lemma~\ref{lemma:starComp}. First of all, notice that Eq.~\eqref{eq:starComp} implies that multiplication inside of $\T_\star$ are commutative and associative. Moreover, we can use time-ordered exponentials to rewrite:
	\begin{align}
		&e^{-z (H_\Lambda +\sum_{i=1}^m \;\lambda_i \Psi_{\Lambda}^i)} = e^{-z H_0} \T \exp \norbra{-z \int_{0}^{1}\de v\; e^{z v H_0} (H_1+\sum_{i=1}^m \;\lambda_i \Psi_{\Lambda}^i)e^{-z v H_0}} = 
		\\
		&\qquad\qquad=e^{-z H_0} \T \exp \norbra{-z \int_{0}^{1}\de v\; \tau_{-iz v}^{H_0} (H_1+\sum_{i=1}^m \;\lambda_i \Psi_{\Lambda}^i)} = 
		\\
		&\qquad\qquad= e^{-z H_0} \T_\star \norbra{\T e^{-z \int_{0}^{1}\de v\; \tau_{-iz v}^{H_0} (V)}\T e^{-z \int_{0}^{1}\de v\; \tau_{-iz v}^{H_0} (W)}\prod_{i=1}^m \;\T e^{-z\lambda_i \int_{0}^{1}\de v\; \tau_{-iz v}^{H_0} (\Psi_{\Lambda}^i)}}\,.\label{eq:325}
	\end{align}
	When taking the trace, we can normalize $e^{-z H_0}$ by multiplying and dividing by a factor of:
	\begin{align}
		\Tr{e^{-z H_0}} = \prod_{i}\mathcal{Z}_{A_i}(z)\mathcal{Z}_{B_i}(z)\,,
	\end{align}
	where we used the fact $H_0$ does not contain interactions between different blocks. This shows that the left-hand side of Eq.~\eqref{eq:320} can be rewritten in terms of the expectation $\omega_{z,\star}^H$. Indeed, taking the trace of Eq.~\eqref{eq:325} and using the definition of $U_e(z)$ and $Q_e(z,\boldsymbol{\lambda})$ gives:
	\begin{align}
		\frac{\mathcal{Z}_\Lambda (z, \boldsymbol{\lambda})}{\prod_{i}\mathcal{Z}_{A_i}(z)\mathcal{Z}_{B_i}(z)} &= \omega_{z,\star}^{H_0}\norbra{\prod_i\mathcal{V}_i(z)\prod_{e\in \mathcal{W}}\norbra{\idO + U_e(z)}\prod_{g\in \mathcal{Q}}\norbra{\idO + Q_g(z,\boldsymbol{\lambda})}} = 
		\\
		&=\sum_{E\subseteq\mathcal{W}}\sum_{G\subseteq\mathcal{Q}}\omega_{z,\star}^{H_0}\norbra{\prod_i\mathcal{V}_i(z)\prod_{e\in E} U_e(z)\prod_{g\in G} Q_g(z,\boldsymbol{\lambda})} \,,
	\end{align}
	where in the last step we expanded the products. This proves the claim.
\end{proof}

Before passing to the proof of Lemma~\ref{lemma:partFDecomp}, it is useful to further manipulate Eq.~\eqref{eq:320}, in particular by showing that we can take the partial trace over some of the $B$-blocks. To this end, define the set of indices:
\begin{align}
	D(E,G) := \{i \in \{1,\dots,n+1\}\,|\, \exists e \in E \text{ or }\exists g \in G  \text{ s.t. the edge touches $B_i$}\}\,,\label{eq:dirtySpacerDef}
\end{align}
and let $\mathcal{D} := \norbra{\bigcup_{i\in D(E,G)} B_i}\cup \norbra{\bigcup_{i} A_i}$. Let us also introduce the three operators:
\begin{align}
	L_i(z) &:= \omega_{z}^{B_i}\norbra{\T \exp \norbra{-z \int_{0}^{1}\de v\;(V_i^\leftarrow)_z(v)}}\,; 
	\\
	R_i(z) &:= \omega_{z}^{B_i}\norbra{\T \exp \norbra{-z \int_{0}^{1}\de v\;(V_i^\rightarrow)_z(v)}}\,;
	\\
	P_i(z) &:=\omega_{z}^{B_i}\norbra{\T \exp \norbra{-z \int_{0}^{1}\de v\;(V_i)_z(v)}}-\T_\star\norbra{L_i(z)R_i(z)}\,,\label{eq:Ddef}
\end{align}
where here and in the following we use the notation $\omega_{z}^{X} := \omega_{z}^{(H_0)|_X}$. Then, Eq.~\eqref{eq:320} can be further simplified by tracing out all of the $B$-blocks in $\mathcal{D}^c$:
\begin{align}
	&\frac{\mathcal{Z}_\Lambda (z, \boldsymbol{\lambda})}{\prod_{i}\mathcal{Z}_{A_i}(z)\mathcal{Z}_{B_i}(z)}=
	\\
	&= \sum_{E\subseteq\mathcal{W}}\sum_{G\subseteq\mathcal{Q}}\omega_{z,\star}^{\mathcal{D}}\norbra{\norbra{\prod_{i\in D(E,G)}\mathcal{V}_i(z)\prod_{e\in E} U_e(z)\prod_{g\in G} Q_g(z,\boldsymbol{\lambda})}\,\omega_{z,\star}^{\mathcal{D}^c}\norbra{\prod_{i\in D(E,G)^c}\mathcal{V}_i(z)}} =
	\\
	&=\sum_{E\subseteq\mathcal{W}}\sum_{G\subseteq\mathcal{Q}}\sum_{X\subseteq D(E,G)^c}\omega_{z,\star}^{\mathcal{D}}\Bigg(\prod_{i\in D(E,G)}\mathcal{V}_i(z)\prod_{e\in E} U_e(z)\prod_{g\in G} Q_g(z,\boldsymbol{\lambda})\nonumber
	\\
	&\qquad\qquad\qquad\qquad\qquad\qquad\qquad\qquad\qquad\;\;\;\;\prod_{j\in X}P_j(z)  \prod_{k\in D(E,G)^c\setminus X} L_k(z)R_k(z)\Bigg)\,,\label{eq:334}
\end{align}
where in the last step we implicitly used the identity $\omega_{z,\star}^{B_i} (\mathcal{V}_i(z)) = P_i(z) +\T_\star\norbra{L_i(z)R_i(z)}$ and expanded the product.
Notice that in the case $E=G=X =\emptyset$, it holds that $\mathcal{D} = \bigcup_{i} A_i$, so the corresponding term in the sum is given by:
\begin{align}
	\omega_{z,\star}^{\mathcal{D}} \norbra{\prod_{k} L_k(z)R_k(z)} =\prod_{k} \omega_{z,\star}^{A_{k}}\norbra{ L_{k+1}(z)R_{k}(z)}  =  \prod_k q_k(z)\,,
\end{align}
where we used the fact that each $L_k(z)$ has support on $A_{k-1}$ alone (and $R_k(z)$ only on $A_k$), so the expectation value factorizes into a  product. Thanks to the definition of $\T_\star$-product, we can rewrite these coefficients as:
\begin{align}
	q_k(z)=
	\frac{\operatorname{Tr}\exp\!\left[-z\left(
		H_{B_k}+H_{A_k}+H_{B_{k+1}}
		+V_k^\rightarrow+V_{k+1}^\leftarrow\right)\right]}
	{Z_{B_k}(z)Z_{A_k}(z)Z_{B_{k+1}}(z)}\,,\label{eq:327}
\end{align}
i.e., the quantity appearing in Eq.~\eqref{eq:327a}.
Dividing both sides of Eq.~\eqref{eq:334} by the factors in Eq.~\eqref{eq:327} gives the starting point to define the polymer-gas partition function.

\begin{proof}[Proof of Lemma~\ref{lemma:partFDecomp}]
	Consider $\{A_i\}\cup\{B_i\}$ as a list of labels associated to each block of the chain $\Lambda$. We define the set of polymer hyperedges as follows:
	\begin{enumerate}
		\item if $e\in \mathcal{W}\cup\mathcal{Q}$, we call the corresponding hyperedge $\tilde{e}$ \emph{residual}. There are two types of residual hyperedges: (i) if $e$ only connects $A$-blocks, then $\tilde{e} = e$; on the other hand, (ii) if $e$ connects either a $A$-block with a $B$-block, or two $B$-blocks, include in $\tilde{e}$ the $A$-blocks neighboring the $B$s (for example if $e = \{A_1,B_3\}$, then $\tilde{e}=\{A_1,A_2,B_3,A_3\}$). We also associate to each $\tilde{e}$ one of two colors, to keep track of whether $e\in\mathcal{W}$ or $e\in\mathcal{Q}$;
		\item if $e \notin\mathcal{W}\cup\mathcal{Q}$, and $e$ connects consecutive $A$-blocks (e.g., $e = \{A_i, A_{i+1}\}$), we call the corresponding hyperedge $\tilde{e}=e$ a \emph{defect bond}.
	\end{enumerate}
	The union of all residual hyperedges and defect bonds gives the set of polymer hyperedges. A polymer $\Gamma$ is a connected hypergraph on such a set. We say that $\Gamma$ is \emph{admissible} if for every defect bond $e =\{A_i,A_{i+1}\}\in \Gamma$, then $B_{i+1}$ is not contained in any of its residual hyperedges. Moreover, a set of polymers $\{\Gamma_1,\dots,\Gamma_k\}$ is said to be \emph{compatible} if their supports are pairwise disjoint.
	
	Then, we are going to prove that we can rewrite Eq.~\eqref{eq:334} as:
	\begin{align}
		\frac{\mathcal{Z}_\Lambda (z, \boldsymbol{\lambda})}{\prod_{i}\mathcal{Z}_{A_i}(z)\mathcal{Z}_{B_i}(z)\prod_k q_k(z)} = \sum_{\substack{\{\Gamma_1,\dots,\Gamma_k\}\\ \text{compatible, admissible}}} \prod_{j} \;w(\Gamma_j; z,\boldsymbol{\lambda})\,,\label{eq:polymerGasPF}
	\end{align}
	where $w(\Gamma_j; z,\boldsymbol{\lambda})$ is a complex activity associated to the polymer $\Gamma_j$ and depending on $z$ and $\boldsymbol{\lambda}$. In this way, the right-hand side of Eq.~\eqref{eq:polymerGasPF} can be identified with the partition function of a hard-core polymer gas, and it coincides with $\Xi_{\Lambda}(z, \boldsymbol{\lambda})$.
	
	\begin{figure}
		\centering
		\includegraphics[width=1.\linewidth]{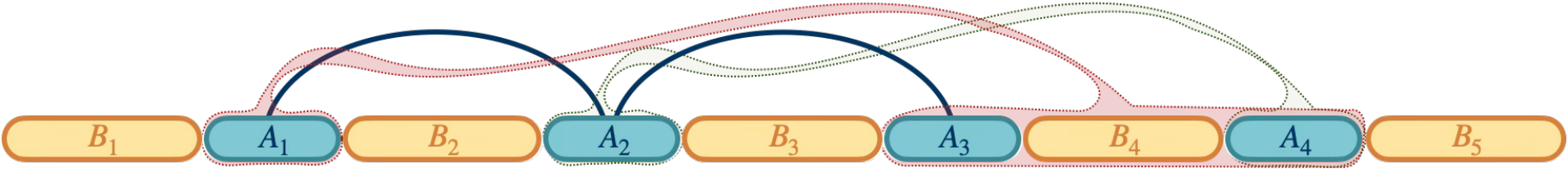}
		\caption{Representation of an admissible polymer. The solid lines correspond to defect bonds, while the shaded shapes are residual hyperedges. A polymer is a connected hypergraph of residual hyperedges and defect bonds. It is compatible if all the $B$-blocks contained between two $A$-blocks connected by a defect bond, are not also in a residual hyperedge. For example, adding the bond $\{A_3, A_4\}$ would make the polymer above not admissible. On the other hand, the residual hyperedges come in two colors (corresponding to either $\mathcal{W}$ or $\mathcal{Q}$ edges) and include all the blocks neighboring each $B$-block they touch.}
		\label{fig:polymer}
	\end{figure}
	
	To explain how this result can be obtained, it is useful to inspect each element of Eq.~\eqref{eq:334}. First, notice that $\omega_{z,\star}^{\mathcal{D}}$ is a factorizing complex functional, so blocks that are not connected by at least one operator inside the parenthesis factorize. This shows how the product in Eq.~\eqref{eq:polymerGasPF} arises. Now, focus on a single connected component. First, notice that $L_k(z)$ only has support on $A_{k-1}$ and $R_k(z)$ on $A_k$, so these terms do not connect different blocks (and therefore do not enter in the definition of a polymer). On the other hand, $P_k(z)$ has support on $\{A_{k-1},A_k\}$, so we can associate to each edge from $X$ a defect bond. On the other hand, for each $e \in \mathcal{W}\cup\mathcal{Q}$, we have a weight $U_e(z)$ (or $Q_e(z,\boldsymbol{\lambda})$, depending on the membership of $e$) with support exactly the blocks in $e$, and a number of factors $\mathcal{V}_i(z)$ connecting each $B_i\in e$ to neighboring $A$-blocks (by definition of $D(E,G)$). Each of these terms corresponds to a residual hyperedge. This shows how one can associate to each connected component of $\{E,G,X\}$ a single polymer $\Gamma$. Then, compatibility of different polymers corresponds to the request that each block can appear in one polymer only; admissibility, instead, to the fact that $X\subseteq D(E,G)^c$. Finally, notice that all the $A$-blocks that are not contained in any polymer factorize, and their weight is then compensated by the normalization $\prod_k q_k(z)$. This gives the desired mapping.
\end{proof}

Following the construction above, we can also explicitly express the weight $w(\Gamma; z,\boldsymbol{\lambda})$. In particular, let $E_\Gamma$ be the set of residual hyperedges in $\Gamma$ of color $\mathcal{W}$ (and define similarly $G_\Gamma$); let $X_\Gamma$ the set of indices associated to defect bonds (e.g., for $e = \{A_{k-1},A_k\}$ it would be $k$); let $A_\Gamma$ be the set of all $A$-blocks in the polymer; and finally introduce the two sets:
\begin{align}
	\mathcal{C}_{\Gamma}^R := \{k \in A_\Gamma\,|\, k\notin (D(E_\Gamma,G_\Gamma)\cup X_\Gamma)\}\,;
	\quad\;\;
	\mathcal{C}_{\Gamma}^L := \{k \in A_\Gamma\,|\, (k+1)\notin (D(E_\Gamma,G_\Gamma)\cup X_\Gamma)\}\,.\label{eq:312b}
\end{align}
Then, the weight can be explicitly expressed as:
\begin{align}
	w(\Gamma; z,\boldsymbol{\lambda})= \frac{1}{\prod_{k\in A_\Gamma}q_k(z)}\;
	\omega_{z,\star}^{{\rm supp}(\Gamma)}\Bigg(\prod_{i\in D(E_\Gamma,G_\Gamma)}&\mathcal{V}_i(z)\prod_{e\in E_\Gamma} U_e(z)\prod_{g\in G_\Gamma} Q_g(z,\boldsymbol{\lambda})\nonumber
	\\&\;\;\;\;\;\;\;\;
	\prod_{j\in X_{\Gamma}}P_j(z)\prod_{k\in \mathcal{C}_{\Gamma}^R}R_k(z) \prod_{k\in \mathcal{C}_{\Gamma}^L}L_{k+1}(z)\Bigg)\,,\label{eq:weightCl}
\end{align}
where we have taken the partial trace on all $B$-blocks whose index is not in $D(E,G)$.
This expression is a key ingredient of next section.

\subsection{The Kotecký–Preiss  criterion}

In this section we are going to prove that the weights in Eq.~\eqref{eq:weightCl} satisfy the Kotecký–Preiss criterion:

\begin{lemma}\label{lemma:KP}
	Let $w(\Gamma; z,\boldsymbol{\lambda})$ be defined as in Eq.~\eqref{eq:weightCl}. Then, under the assumptions of Thm.~\ref{thm:analyticity}, for each $\beta_0>0$ there exist block sizes $L$ and $M$, a positive constant $C$, and radii $r_\beta, r_{\boldsymbol{\lambda}}>0$ such that there exists a function $a(\Gamma)$ satisfying:
	\begin{align}
		|z-\beta_0|< r_\beta\,, \quad \forall \,i\,,|\lambda_i|<r_{\boldsymbol{\lambda}}\;\; \qquad\implies\qquad\sum_{\Gamma \not\sim \Gamma_0} |w(\Gamma; z,\boldsymbol{\lambda})| e^{a(\Gamma)} \leq a(\Gamma_0)\,,
	\end{align}
	where the incompatibility between polymers
	$\Gamma \not\sim \Gamma_0$ has to be intended as overlap (i.e., the sum runs over all $\Gamma$ that overlaps with $\Gamma_0$). Additionally, the function can be chosen as $a(\Gamma) := C\, |{\rm supp}(\Gamma)|$.
\end{lemma}

Before proving this result, we need to introduce the estimate:
\begin{lemma}\label{lemma:holder}
	Let $\{O_j\}_{j\in\{1,\dots,n\}}$ be a sequence of operators on the block $C$, and let $\{t_j\}_{j\in\{1,\dots,n\}}$ be a sequence of real ordered scalars satisfying $0\leq t_n \leq \dots\leq t_1 \leq 1$. Then, it holds that:
	\begin{align}
		\left|\omega_{z}^C\norbra{\T \prod_{j=1}^n \; e^{zt_j H_C} O_j e^{-z t_j H_C}}\right| \leq \frac{\mathcal{Z}_C(\Re (z))}{|\mathcal{Z}_C(z)|} \, \prod_{j=1}^n \; \|O_j\|\,.\label{eq:C}
	\end{align}
\end{lemma}
\begin{proof}
	Let us begin by rewriting the right hand side of Eq.~\eqref{eq:C} as:
	\begin{align}
		\omega_{z}^C\norbra{\T \prod_{j=1}^n \; e^{zt_j H_C} O_j e^{-z t_j H_C}} = \frac{1}{\mathcal{Z}_C(z)} \Tr{e^{-za_0 H_C} O_1 e^{-z a_1 H_C} \dots O_n e^{-z a_n H_C}}\,,\label{eq:316}
	\end{align}
	where $a_i := t_i-t_{j+1}$, with $t_0 := 1$ and $t_{n+1}:=0$. By construction $a_i\geq0$ and $\sum_j a_j =1$. Then, we can apply Hölder's inequality for $m$ operators, which says that:
	\begin{align}
		|\Tr{A_1\dots A_m}| \leq \prod_{k=1}^m \|A_k\|_{p_k}\,.
	\end{align}
	where $\{p_k\}$ is a sequence of positive coefficients satisfying $\sum_{k=1}^m (1/p_k )=1$ and $\|A\|_p := \Tr{|A|^p}^{1/p}$. Then, we can use this inequality to estimate the absolute value of Eq.~\eqref{eq:316} by associating to each exponential the coefficient $p_j := 1/a_j$, and to each operator $O_j$ the coefficient $p_j = \infty$. By construction, the coefficients $\{p_j\}$ satisfy $\sum_{k=1}^m (1/p_k )=1$, which implies:
	\begin{align}
		\left|\omega_{z}^C\norbra{\T \prod_{j=1}^{n} \; e^{zt_j H_C} O_j e^{-z t_j H_C}}\right| \leq \frac{\prod_{j=1}^{n+1}\;\|e^{-z a_j H_C}\|_{p_j}}{|\mathcal{Z}_C(z)|} \, \prod_{j=1}^n \; \|O_j\|\,.
	\end{align}
	Then, the claim follows from the fact that $|e^{-z a_j H_C}| = e^{-\Re(z) a_j H_C}$ and the identity:
	\begin{align}
		\prod_{j=1}^{n+1}\;\|e^{-z a_j H_C}\|_{p_j} &= \prod_{j=1}^{n+1}\;\Tr{(e^{-\Re(z) a_j H_C})^{p_j}}^{1/p_j} =
		\\
		&= \prod_{j=1}^{n+1}\;\Tr{e^{-\Re(z) H_C}}^{a_j} = \mathcal{Z}_C(\Re (z))^{\sum_{j=1}^{n+1} a_j} = \mathcal{Z}_C(\Re (z))\,,
	\end{align}
	where we used the fact that $p_j=a_j^{-1}$ both to simplify the exponential and in the power of the trace, and then used the identity $\sum_j a_j =1$.
\end{proof}

Additionally to Lemma~\ref{lemma:holder}, we also need to characterize the properties of the blocks $P_i(z)$. To this end, let us expand each interaction $V_i^{\leftarrow}$ and $V_i^{\rightarrow}$ as:
\begin{align}
	V_i^{\leftarrow} &= \sum_{\substack{x\in A_{i-1}, \\y\in B_i}} \;F(|x-y|) h_{x,y}= \sum_{\nu} \; c_\nu^\leftarrow \,(\alpha_{\nu}^{\leftarrow} \otimes \beta_{\nu}^{\leftarrow})\,;
	\\
	V_i^{\rightarrow} &= \sum_{\substack{x\in A_{i}, \\y\in B_i}} \;F(|x-y|) h_{x,y}= \sum_{\nu} \; c_\nu^\rightarrow \,(\alpha_{\nu}^{\rightarrow} \otimes \beta_{\nu}^{\rightarrow})\,,\label{eq:322}
\end{align}
where $\alpha_{\nu}^\leftarrow$ only acts on $A_{i-1}$, $\alpha_{\nu}^{\rightarrow}$ on $A_i$, $\beta_{\nu}^{\leftarrow}/\beta_{\nu}^{\rightarrow}$ on $B_i$, and $c_\nu^{\leftarrow}/c_\nu^{\rightarrow}$ are non-negative coefficients. Moreover, by imposing that $\|\alpha^{\sigma}_\nu\|,\|\beta^{\sigma}_\mu \|\leq 1$ for $\sigma\in\{\leftarrow,\rightarrow\}$, it holds that:
\begin{align}
	\sum_{\nu} \;c_\nu^{\sigma}\leq \sum_{\substack{x\in A_i,\\ y\in B_i}} \;d^2 \|h_{x,y}\|\leq d^2 F_1\,,\label{eq:323}
\end{align}
where $d$ is the local dimension of the Hilbert space, at we used the fact that  there are at most $d^2$ different coefficients associated to each $h_{x,y}$, each upper-bounded by $\|h_{x,y}\|$. This property will be important for the estimates that follow.

Then,  let us define a coefficient $C_{i}(z; \boldsymbol{\sigma} ,\boldsymbol{\nu} ,\boldsymbol{t} )$ for each word $\boldsymbol{\sigma} \in \{\leftarrow,\rightarrow\}^n$, together with an associated sequence of labels $\boldsymbol\nu$ of size $n$, and a sequence of real ordered scalars $\boldsymbol{t}$ satisfying  $0\leq t_n \leq \dots\leq t_1 \leq 1$, as:
\begin{align}
	C_{i}(z; \boldsymbol{\sigma} ,\boldsymbol{\nu} ,\boldsymbol{t} ) :&=  \omega_{z}^{B_i}\norbra{\T \prod_{j=1}^n \;(\beta_{\boldsymbol{\nu}_j}^{\boldsymbol{\sigma}_j})_z(t_j)} +\nonumber
	\\
	&\qquad\qquad\qquad\qquad- \omega_{z}^{B_i}\norbra{\T \prod_{\substack{j\\ \boldsymbol\sigma_j=  \leftarrow}}^n \;(\beta_{\boldsymbol{\nu}_j}^{\leftarrow})_z(t_j)}\omega_{z}^{B_i}\norbra{\T \prod_{\substack{j\\ \boldsymbol\sigma_j=  \rightarrow}}^n \;(\beta_{\boldsymbol{\nu}_j}^{\rightarrow})_z(t_j)} \,.\label{eq:coeffCi}
\end{align}
Moreover, we can also introduce the defect coefficient:
\begin{align}
	d_{L,M} (z) := \sum_{n>1} |z|^n \sum_{\substack{\boldsymbol{\sigma} \in \{\leftarrow,\rightarrow\}^n\\ \text{compatible}}}\sum_{\boldsymbol{\nu}_j} \norbra{\prod_{j=1}^n \; c_{\boldsymbol{\nu}_j}^{\boldsymbol{\sigma}_j}} \int_{0}^{1}\dt_1 \dots \int_{0}^{t_{n-1}}\dt_{n}\;|C_{i}(z; \boldsymbol{\sigma} ,\boldsymbol{\nu} ,\boldsymbol{t} )|\,,\label{eq:defectCdef}
\end{align}
where $L$ and $M$ denote the size of the $A$ and $B$-blocks respectively, and compatible words are ones in which there is at least one instance of each letter.  Then, the main technical result that we need is the following:
\begin{lemma}\label{lemma:oneSpacer}
	Let $d_{L,M} (z)$ be the defect coefficient defined in Eq.~\eqref{eq:defectCdef}. Under the assumptions of Thm.~\ref{thm:analyticity}, for any $\beta_0>0$ and any  fixed $L$ it holds that:
	\begin{align}
		\lim_{M\rightarrow \infty}\,d_{L,M} (\beta_0) =0\,.\label{eq:defectCoeff}
	\end{align}
\end{lemma}
\begin{proof}
	Thanks to the requirement of bounded energy across surfaces, we know that the function $D_L(\ell)$ defined in Eq.~\eqref{eq:124} decays with $\ell$. Moreover, we can also truncate $V_i^\rightarrow$ to $V_i^{\rightarrow,\ell}$ which acts on the first $\ell$ rightmost elements of $B_i$ with an error upper-bounded by (see Eq.~\eqref{eq:111b}):
	\begin{align}
		\|V_i^\rightarrow-V_i^{\rightarrow,\ell}\| \leq D_{L}(\ell)\,.\label{eq:327b}
	\end{align}
	A similar procedure can also be applied to $V_i^\leftarrow$, which yields the same upper-bound. Thanks to this relation, we can control the difference between $C_{i}(z; \boldsymbol{\sigma} ,\boldsymbol{\nu} ,\boldsymbol{t} )$ and its $\ell$ localized version. Indeed, first notice that for any $\boldsymbol{\sigma}$ and any sequence $\boldsymbol{\nu}$ we have that:
	\begin{align}
		&\hspace{-0.4cm}|C_{i}(\beta_0; \boldsymbol{\sigma} ,\boldsymbol{\nu} ,\boldsymbol{t} )| \leq
		\\
		&\hspace{-0.2cm}\leq \left|\omega_{\beta_0}^{B_i}\norbra{\T \prod_{j=1}^n \;(\beta_{\boldsymbol{\nu}_j}^{\boldsymbol{\sigma}_j})_{\beta_0}(t_j)} \right|+\left|\omega_{{\beta_0}}^{B_i}\norbra{\T \prod_{\substack{j\\ \boldsymbol\sigma_j=  \leftarrow}}^n \;(\beta_{\boldsymbol{\nu}_j}^{\leftarrow})_{\beta_0}(t_j)}\omega_{\beta_0}^{B_i}\norbra{\T \prod_{\substack{j\\ \boldsymbol\sigma_j=  \rightarrow}}^n \;(\beta_{\boldsymbol{\nu}_j}^{\rightarrow})_{\beta_0}(t_j)} \right|\leq
		\\
		&\leq 2\prod_{j=1}^n \|\beta_{\boldsymbol{\nu}_j}^{\boldsymbol{\sigma}_j}\|\leq 2\,,\label{eq:330}
	\end{align}
	where we used Lemma~\ref{lemma:holder} and the assumption $\|\beta_{\boldsymbol{\nu}_j}^{\boldsymbol{\sigma}_j}\|\leq 1$.
	Let us introduce the coefficients $(c_{\boldsymbol{\nu}_j}^{\boldsymbol{\sigma}_j})^{\ell}) =\chi_{\ell}(\boldsymbol\nu_j) c_{\boldsymbol{\nu}_j}^{\boldsymbol{\sigma}_j}$, where $\chi_{\ell}(\boldsymbol\nu_j)$ is $1$ if the corresponding operator is localized within $\ell$ sites of the boundary of $B_i$, and $0$ otherwise. We can define $d_{L,M}^\ell (\beta_0)$ accordingly, and bound the error committed by localizing $d_{L,M} (\beta_0)$ as:
	\begin{align}
		&d_{L,M} (\beta_0)-d_{L,M}^\ell(\beta_0)\leq
		\\
		&\;\;\quad\leq \sum_{n>1} \beta_0^n\sum_{\substack{\boldsymbol{\sigma} \in \{\leftarrow,\rightarrow\}^n\\ \text{compatible}}}\sum_{\boldsymbol{\nu}_j} \norbra{\prod_{j=1}^n \; c_{\boldsymbol{\nu}_j}^{\boldsymbol{\sigma}_j} - \prod_{\substack{j=1}}^n (c_{\boldsymbol{\nu}_j}^{\boldsymbol{\sigma}_j})^{\ell}} \int_{0}^{1}\dt_1 \dots \int_{0}^{t_{n-1}}\dt_{n}\;|C_{i}(\beta_0; \boldsymbol{\sigma} ,\boldsymbol{\nu} ,\boldsymbol{t} )|\leq
		\\
		&\;\;\quad\leq 2 \sum_{n>1} \frac{\beta_0^n}{n!}\sum_{\substack{\boldsymbol{\sigma} \in \{\leftarrow,\rightarrow\}^n\\ \text{compatible}}}\sum_{\boldsymbol{\nu}_j} \norbra{\prod_{j=1}^n \; c_{\boldsymbol{\nu}_j}^{\boldsymbol{\sigma}_j}}\norbra{1 - \prod_{\substack{j=1}}^n \chi_{\ell}(\boldsymbol\nu_j)}\,,\label{eq:333}
	\end{align}
	where in the last step we used the estimate in Eq.~\eqref{eq:330}. It remains to give an estimate of the sum above. Notice that the only non-zero terms in the product are the ones in which at least one $\nu_j$ is localized on the boundaries. Denote by $C_1:= \sum_{\sigma\in\{\leftarrow,\rightarrow\}}\sum_{\nu} c_\nu$ and by $C_2 := \sum_{\sigma\in\{\leftarrow,\rightarrow\}}\sum_{\nu} c_\nu (1-\chi_\ell(\nu))$.  Thanks to Eq.~\eqref{eq:323} and Eq.~\eqref{eq:327b} these constants are bounded as $C_1\leq 2 d^2 F_1$ and $C_2 \leq 2 d^2 D_L(\ell)$. Moreover, we can continue from Eq.~\eqref{eq:333} as:
	\begin{align}
		|d_{L,M} (\beta_0)-d_{L,M}^\ell(\beta_0)| &\leq 2 \sum_{n>1} \frac{\beta_0^n}{n!} (C_1^n -(C_1-C_2)^n)\leq 2 \sum_{n>1} \frac{\beta_0^n}{n!} (n C_2 C_1^{n-1}) \leq
		\\
		&\leq  4\beta_0 d^2 D_L(\ell)\sum_{n>1} \frac{(2\beta_0 d^2 F_1)^{n-1}}{(n-1)!} = 4\beta_0 d^2 D_L(\ell) \norbra{e^{2\beta_0 d^2 F_1}-1}\,.\label{eq:335}
	\end{align}
	Since the right-hand side decays with $\ell$ uniformly in $M$, we can focus on the localized version of the coefficient for the moment. For consistency, we assume $M> 2(\ell+1)$. 
	
	Then, for a fixed $\lambda>1$, define the strip $P := \{ \xi\in \CC \,|\,0\leq\Re[\xi]\leq\lambda\}$. Moreover, for fixed $\boldsymbol{\sigma}$, $\boldsymbol{\nu}$ and $\boldsymbol{s} $, such that $0\leq s_n \leq \dots\leq s_1 \leq (\beta_0/\lambda)$, we define the function:
	\begin{align}
		f_{i}(\xi; \boldsymbol{\sigma} ,\boldsymbol{\nu} ,\boldsymbol{s} ) := \frac 1 n e^{(\xi-1)^2} \widetilde{C}_{i}(\xi; \boldsymbol{\sigma} ,\boldsymbol{\nu} ,\boldsymbol{s} )\,,\qquad \xi\in P\,,
	\end{align}
	where $\tilde{C}_{i}(\xi; \boldsymbol{\sigma} ,\boldsymbol{\nu} ,\boldsymbol{s} )$ is defined in the same way as Eq.~\eqref{eq:coeffCi}, but the expectation value is taken against the fixed state $\omega_{\beta_0}^{B_i}$. It should be noticed that for $\xi = \lambda + i y$ (for $y\in \RR$), it follows from Lemma~\ref{lemma:holder} that $|\widetilde{C}_{i}(\xi; \boldsymbol{\sigma} ,\boldsymbol{\nu} ,\boldsymbol{s} )|\leq 2$. Hence, in this case we have:
	\begin{align}
		B_\lambda := \sup_{\substack{y\in\RR, \\\boldsymbol{\sigma},,\boldsymbol{\nu} ,\boldsymbol{s} }}\,|f_{i}(\lambda+iy; \boldsymbol{\sigma} ,\boldsymbol{\nu} ,\boldsymbol{s} )| \leq \frac 2 n\,\sup_{\substack{y\in\RR}}\, e^{(\lambda-1)^2-y^2} \leq 2\e^{(\lambda-1)^2}\,.
	\end{align}
	
	On the other hand, for $\xi = i y$ (for $y\in \RR$) the expectation value in the first line of Eq.~\eqref{eq:coeffCi} becomes:
	\begin{align}
		\omega_{z}^{B_i}\norbra{\T \prod_{j=1}^n \;(\beta_{\boldsymbol{\nu}_j}^{\boldsymbol{\sigma}_j})_{iy}(s_j)}=\Tr{\frac{e^{-\beta_0H_{B_i}}}{\mathcal{Z}_{B_i}(\beta_0)}\, G_1(y)\dots G_n(y)}\,,\label{eq:337}
	\end{align}
	where we defined $G_j(y) :=(e^{iy{s}_jH_{B_i}}\beta_{\boldsymbol{\nu}_j}^{\boldsymbol{\sigma}_j}e^{-iy{s}_jH_{B_i}})$. Introduce also the localized operator $G_j^{(r)}(y) := \EE_{B_i\cap B_r(x_j)}[G_j(y)]$, where $x_j$ denotes the support of $\beta_{\boldsymbol{\nu}_j}^{\boldsymbol{\sigma}_j}$. Thanks to the assumption in Eq.~\eqref{eq:LRcondition} we have:
	\begin{align}
		\sup_{|y|\leq Y} \| G_j(y) - G_j^{(r)}(y)\| \leq \theta_{(\beta_0Y)}(r)\,.
	\end{align}
	Then, using the fact that $\|G_j^{(r)}(y)\|\leq 1$ (since conditional expectations are contractive), it follows that:
	\begin{align}
		\|G_1(y)\dots G_n(y) - G_1^{(r)}(y)\dots G_n^{(r)}(y)\|\leq n \theta_{(\beta_0Y)}(r)\,.
	\end{align}
	%This shows that the absolute value of Eq.~\eqref{eq:337} is upper-bounded by $\theta_{(\beta_0Y)}(r)$. 
	A similar bound also holds for the other two thermal expectations in Eq.~\eqref{eq:coeffCi}, so we can approximate the coefficient $\widetilde{C}_{i}(iy; \boldsymbol{\sigma} ,\boldsymbol{\nu} ,\boldsymbol{s} )$ with its localized version with an error of order:
	\begin{align}
		|\widetilde{C}_{i}(iy; \boldsymbol{\sigma} ,\boldsymbol{\nu} ,\boldsymbol{s} )-\widetilde{C}_{i}^{(r)}(iy; \boldsymbol{\sigma} ,\boldsymbol{\nu} ,\boldsymbol{s} )|\leq 2n \theta_{(\beta_0Y)}(r)\,.
	\end{align}
	Finally, we can apply the decay of correlation assumed in Eq.~\eqref{eq:finiteClustering} by noticing that the support of each  ${G}_j$ is at least at a distance $(M-2(\ell+r))$ from any ${G}_j^{(r)}$. Then, this implies that:
	\begin{align}
		|\widetilde{C}_{i}^{(r)}(iy; \boldsymbol{\sigma} ,\boldsymbol{\nu} ,\boldsymbol{s} )|\leq \Delta(M- 2(\ell+r))\,.
	\end{align}
	Putting everything together, we obtain that for any finite $Y$, we have the bound:
	\begin{align}
		\sup_{\substack{|y|\leq Y, \\\boldsymbol{\sigma},,\boldsymbol{\nu} ,\boldsymbol{s} }}\,|f_{i}(iy; \boldsymbol{\sigma} ,\boldsymbol{\nu} ,\boldsymbol{s} )| &\leq \sup_{\substack{|y|\leq Y}} \, e^{1-y^2} \norbra{2 \theta_{(\beta_0Y)}(r) + \frac{1}{n}\,\Delta(M- 2(\ell+r))}\leq
		\\
		&\leq e \norbra{2 \theta_{(\beta_0Y)}(r) + \Delta(M- 2(\ell+r))}\,,
	\end{align}
	Additionally, for $y\geq Y$, we can apply the trivial bound $|C_{i}(iy; \boldsymbol{\sigma} ,\boldsymbol{\nu} ,\boldsymbol{s} )|\leq 2$. Then, putting everything together we obtain:
	\begin{align}
		B_0 : = \sup_{\substack{y\in\RR, \\\boldsymbol{\sigma},,\boldsymbol{\nu} ,\boldsymbol{s} }}\,|f_{i}(iy; \boldsymbol{\sigma} ,\boldsymbol{\nu} ,\boldsymbol{s} )| \leq \max\left\{2e^{1-Y^2}, \, e \norbra{2 \theta_{(\beta_0Y)}(r) + \Delta(M- 2(\ell+r))}\right\}\,.\label{eq:345}
	\end{align}
	At this point, notice that for any sequence $0\leq\boldsymbol{t}\leq1$ we have the identity $C_{i}(\beta_0; \boldsymbol{\sigma} ,\boldsymbol{\nu} ,\boldsymbol{t} ) = \widetilde{C}_{i}(1; \boldsymbol{\sigma} ,\boldsymbol{\nu} ,\boldsymbol{s} )$, where now $0\leq \boldsymbol{s}\leq \beta_0$. Then, for any $\boldsymbol{t}\leq\lambda^{-1}$ we have:
	\begin{align}
		|C_{i}(\beta_0; \boldsymbol{\sigma} ,\boldsymbol{\nu} ,\boldsymbol{t} )|\leq n\sup_{\substack{y\in\RR, \\\boldsymbol{\sigma},,\boldsymbol{\nu} ,\boldsymbol{s} }}\,\norbra{\frac{1}{n}e^{((1+iy)-1)^2}|\widetilde{C}_{i}(1+iy; \boldsymbol{\sigma} ,\boldsymbol{\nu} ,\boldsymbol{s} )|} \leq n\,B_0^{1-\frac{1}{\lambda}}B_\lambda^{\frac{1}{\lambda}}\,,\label{eq:346}
	\end{align}
	where in the last step we applied Hadamard three-lines theorem. Since $B_0$ can be made arbitrarily small by adjusting the various parameters, this proves that the coefficients in the  localized part of $d_{L,M}^\ell(\beta_0)$ go to zero in a certain regime. 
	
	Still, it should be noticed that this estimate only covers the case $\boldsymbol{t}\leq\lambda^{-1}$. For this reason, we need the further estimate
	\begin{align}
		&d_{L,M}^\ell(\beta_0)=\nonumber
		\\
		&=\sum_{n>1} \beta_0^n\sum_{\substack{\boldsymbol{\sigma} \in \{\leftarrow,\rightarrow\}^n\\ \text{compatible}}}\sum_{\boldsymbol{\nu}_j}  \prod_{\substack{j=1}}^n (c_{\boldsymbol{\nu}_j}^{\boldsymbol{\sigma}_j})^{\ell} \norbra{\int_{0}^{\frac{1}{\lambda}}+\int_{\frac{1}{\lambda}}^{1}}\dt_1\int_{0}^{t_1}\dt_2 \dots \int_{0}^{t_{n-1}}\dt_{n}\;|C_{i}(\beta_0; \boldsymbol{\sigma} ,\boldsymbol{\nu} ,\boldsymbol{t} )|\leq
		\\
		&\leq B_0^{1-\frac{1}{\lambda}}B_\lambda^{\frac{1}{\lambda}} \sum_{n>1} \frac{\beta_0^n }{n!} (4d^2F_1)^n +2\sum_{n>1} \frac{\beta_0^n }{n!} (2d^2F_1)^n \norbra{1-\frac{1}{\lambda^n}}\leq
		\\
		&\leq B_0^{1-\frac{1}{\lambda}}B_\lambda^{\frac{1}{\lambda}} (e^{4 d^2F_1\beta_0/\lambda}-1) +2\norbra{e^{2d^2F_1 \beta_0}-e^{2d^2F_1 \beta_0/\lambda}} \,,
	\end{align}
	where on the first simplex (i.e., $t_1\leq 1/\lambda$), we applied the bound in Eq.~\eqref{eq:346}, together with the estimate in Eq.~\eqref{eq:323} for the coefficients, and the fact that $n\leq 2^n$; while for the second we used the trivial bound $|C_{i}(\beta_0; \boldsymbol{\sigma} ,\boldsymbol{\nu} ,\boldsymbol{t} )|\leq 2$, and the fact that the volume of the remaining simplex is $\norbra{1-\frac{1}{\lambda^n}}$.
	
	Then, putting this result together with the estimate from Eq.~\eqref{eq:335} we obtain:
	\begin{align}
		|d_{L,M}(\beta_0)|\leq 4\beta_0 d^2 D_L(\ell) \norbra{e^{2\beta_0 d^2 F_1}-1} +  B_0^{1-\frac{1}{\lambda}}B_\lambda^{\frac{1}{\lambda}} (e^{4 d^2F_1\beta_0/\lambda}-1) +2\norbra{e^{2d^2F_1 \beta_0}-e^{2d^2F_1 \beta_0/\lambda}}\,.
	\end{align}
	The claim follows by choosing $\ell$ large enough to make the first term small; then $\lambda$ sufficiently close to one for the last term to also be infinitesimal; and $Y$ large enough so that the exponential in Eq.~\eqref{eq:345} is small; and finally in order $r$ and $M$ large enough for $B_0^{1-\frac{1}{\lambda}}$ to be small. This proves  Eq.~\eqref{eq:defectCoeff}.
\end{proof}

We are now ready to prove the main result of this section:
\begin{proof}[Proof of Lemma~\ref{lemma:KP}]
	We begin by showing how we can upper-bound the absolute value of $w(\Gamma; z,\boldsymbol{\lambda})$ as:
	\begin{align}
		|w(\Gamma; z,\boldsymbol{\lambda})| \leq \prod_{g\in \Gamma} \;\zeta(g)\,,\label{eq:374}
	\end{align}
	where $\zeta(g)$ is a function specified later. 
	In order to do so, we need to introduce some notation in order to handle the right hand side of Eq.~\eqref{eq:weightCl}. Fix a decomposition for each of the operators in the time-ordered exponentials:
	\begin{align}
		V_i^\sigma &=  \sum_{\nu} \; c_{i,\nu}^\sigma \,(\alpha_{i,\nu}^{\sigma} \otimes \beta_{i,\nu}^{\sigma})\,;\;\;
		\tilde{h}_{e} = \sum_{\nu} \;d_{e,\nu} (\gamma_{e,\nu}\otimes\delta_{e, \nu})\,;\;\;
		\tilde{\psi}_{g}(\boldsymbol{\lambda}) = \sum_{\nu}\; f_{g,\nu}(\boldsymbol{\lambda}) (\gamma_{g,\nu}\otimes\delta_{g, \nu})\,,\label{eq:366}
	\end{align}
	where $\sigma\in\{\leftarrow,\rightarrow\}$,  $\alpha_{i,\nu}^\leftarrow$ only acts on $A_{i-1}$, $\alpha_{i,\nu}^{\rightarrow}$ on $A_i$, $\beta_{i,\nu}^{\sigma}$ on $B_i$, and for each edge $e=\{C_e,D_e\}$, $\gamma_{e,\nu}$ acts on $C_e$ and $\delta_{e,\nu}$ on $D_e$. Moreover, we choose the operators in such a way that $\|\alpha^{\sigma}_{i,\nu}\|,\|\beta^{\sigma}_{i,\nu}\|,\|\gamma_{e,\nu}\|,\|\delta_{e, \nu}\|\leq 1$, and all the coefficients are non-negative. Also introduce the alphabet:
	\begin{align}
		\boldsymbol{A} := \{\tilde{V}_i^\leftarrow, \tilde V_i^{\rightarrow}, \tilde U_e, \tilde Q_g, \tilde D_{j_1}^\leftarrow, \tilde{D}_{j_2}^\rightarrow, \tilde R_{k_1}, \tilde L_{k_2+1}\}_{i\in D(E_\Gamma, G_\Gamma), e\in E_\Gamma, g\in G_\Gamma, (j_1,j_2) \in X_\Gamma , k_1 \in \mathcal{C}_{\Gamma}^R, k_2 \in \mathcal{C}_{\Gamma}^L}\,,
	\end{align}
	and define for each $x\in\boldsymbol{A}$, the set $\mathcal{I}(x)$ to be all the possible indexes associated to the operator $x$ through Eq.~\eqref{eq:366} (for example $\mathcal{I}(\tilde{V}_i^\rightarrow)$ is the domain over which the sum in $\nu$ runs for the decomposition of ${V}_i^\rightarrow$ in Eq.~\eqref{eq:366}). By definition, we set $\mathcal{I}(\tilde D_{j}^\sigma)=\mathcal{I}(\tilde{V}_j^{\sigma})$,  $\mathcal{I}(\tilde R_{i})=\mathcal{I}(\tilde{V}_i^{\rightarrow})$ and $\mathcal{I}(\tilde L_{i+1})=\mathcal{I}(\tilde{V}_i^{\leftarrow})$. 
	
	With this notation, we define a polymer word of order $m$ to be the triple $(w, \boldsymbol{\nu}^{(w)}, \boldsymbol{t})$, where $w = (w_1,\dots, w_m)\in \boldsymbol{A}^m$, $\boldsymbol{t}$ is a sequence of scalars satisfying $0\leq t_m \leq \dots\leq t_1 \leq 1$, and $\boldsymbol{\nu}^{(w)}$ is a vector of labels such that $\boldsymbol{\nu}^{(w)}_j \in \mathcal{I}(w_j)$. Additionally, for a word $w$ to be valid, we also add the constraints:
	\begin{align}
		\begin{cases}
			|\{i\,|\, w_j = \tilde{U}_e\}|\geq 1 & \text{for all $e\in E_\Gamma$}\,,
			\\
			|\{i\,|\, w_j = \tilde{Q}_g\}|\geq 1 & \text{for all $g\in G_\Gamma$}\,,
			\\
			|\{i\,|\, w_j = \tilde{D}_j^{\leftarrow}\}|\geq 1 & \text{for all $j\in X_\Gamma$}\,,
			\\
			|\{i\,|\, w_j = \tilde{D}_j^{\rightarrow}\}|\geq 1 & \text{for all $j\in X_\Gamma$}\,.
		\end{cases}
	\end{align}
	Then, for all $j\in\{1,\dots,m\}$ let us also introduce the operators $O_{j}$ such that:
	\begin{align}
		O_j^{(w)} = \bigotimes_{C \in\{A_i, B_i\}} \, O_{j, C}^{(w)}\,,
	\end{align}
	where $O_{j,C} = \idO$ if  the operator corresponding to $w_j$ has no support on the block $C$, and the operator corresponding to $(w_j,\boldsymbol{\nu}^{(w)}_j)$ otherwise. Finally, for every $j\in X_\Gamma$, denote by $\tilde{w}^{X_\Gamma}_j := \norbra{\boldsymbol{\sigma}^j ,\boldsymbol{\nu}^j ,\boldsymbol{t}^j}$ the subsequence of $\sigma\in\{\leftarrow, \rightarrow\}$, coefficients $\boldsymbol{\nu}^j$ and times $\boldsymbol{t}^j$ associated to $j$. This allows us to define $C_j(\tilde{w}^{X_\Gamma}_j ):= C_i(z; \boldsymbol{\sigma}^j ,\boldsymbol{\nu}^j ,\boldsymbol{t}^j)$, where we used the scalar coefficient defined in Eq.~\eqref{eq:coeffCi}. Similarly, for all $k_1\in\mathcal{C}_\Gamma^R$ and $k_2\in\mathcal{C}_\Gamma^R$ also define the scalars $r_{k_1}(w)$ and $l_{k_2+1}(w)$ as:
	\begin{align}
		r_{k_1}(w)&= \omega_z^{B_{k_1}}\norbra{\T \prod_{j=1}^m (O_{j,B_{k_1}}^{(w)})_z^{B_{k_1}} (t_j)}\,;
		\\
		l_{k_2+1}(w)&= \omega_z^{B_{k_2+1}}\norbra{\T \prod_{j=1}^m (O_{j,B_{k_2+1}}^{(w)})_z^{B_{k_2+1}} (t_j)}\,.
	\end{align}
	
	Then, each polymer word corresponds exactly to one term in the Dyson series of the time-ordered exponential inside the expectation value in Eq.~\eqref{eq:weightCl} as:
	\begin{align}
		w(\Gamma; z,\boldsymbol{\lambda})\prod_{k\in A_\Gamma}q_k(z)= \sum_{w,\boldsymbol{\nu}^{(w)}} \int_{0}^{1}\dt_1 \dots \int_{0}^{t_{|w|-1}}\dt_{|w|}\;F(w, \boldsymbol{\nu}^{(w)}, \boldsymbol{t})\,,\label{eq:372}
	\end{align}
	where we have defined the coefficients:
	\begin{align}
		F(w, \boldsymbol{\nu}^{(w)}, \boldsymbol{t}) :=& (-z)^{|w|} c(w)\prod_{j\in X_{\Gamma}}C_j(\tilde{w}^{X_\Gamma}_j )\prod_{k\in \mathcal{C}_{\Gamma}^R}r_k(w) \prod_{k\in \mathcal{C}_{\Gamma}^L}l_{k+1}(w)\,\cdot\nonumber
		\\
		&\cdot\prod_{a\in A_\Gamma} \omega^{A_a}_z\norbra{\T \prod_{j=1}^{|w|} (O_{j,A_a}^{(w)})_z^{A_a} (t_j)}\prod_{i\in D(E_\Gamma,G_\Gamma)} \omega^{B_i}_z\norbra{\T \prod_{j=1}^{|w|} (O_{j,B_i}^{(w)})_z^{B_i} (t_j)}\,.\label{eq:polymerWordFactorization}
	\end{align}
	where we have introduced the coefficient $c(w) := \prod_{j=1}^{|w|} \; c_{\nu^{(w)}_j}$. Then, applying Lemma~\ref{lemma:holder} to bound $|F(w, \boldsymbol{\nu}^{(w)}, \boldsymbol{t})|$ we obtain:
	\begin{align}
		|F(w, \boldsymbol{\nu}^{(w)}, \boldsymbol{t})|\leq |z|^{|w|}c(w)&\prod_{j\in X_{\Gamma}}|C_j(\tilde{w}^{X_\Gamma}_j )|\prod_{k\in \mathcal{C}_{\Gamma}^R}\frac{\mathcal{Z}_{B_{k}}(\Re (z))}{|\mathcal{Z}_{B_{k}}(z)|}  \prod_{k\in \mathcal{C}_{\Gamma}^L}\frac{\mathcal{Z}_{B_{k+1}}(\Re (z))}{|\mathcal{Z}_{B_{k+1}}(z)|}\nonumber
		\\
		& \prod_{a\in A_\Gamma} \frac{\mathcal{Z}_{A_a}(\Re (z))}{|\mathcal{Z}_{A_a}(z)|} \prod_{i\in D(E_\Gamma,G_\Gamma)}\frac{\mathcal{Z}_{B_{i}}(\Re (z))}{|\mathcal{Z}_{B_{i}}(z)|}\,.\label{eq:374b}
	\end{align}
	It should be noticed that only $C_j(\tilde{w}^{X_\Gamma}_j )$ still depends on time. Then, using a change of variables akin to the one in Eq.~\eqref{eq:310} we can decompose the time integration in Eq.~\eqref{eq:372} as a product of integrals each on $m_i$ time variables, with $\sum_i m_i = |w|$, where each  $m_i$ corresponds to the number of $w_j$ associated to each of the products in Eq.~\eqref{eq:374b}. This allows  to partition each term into an independent contribution. Then, by introducing the notation $\lambda_*:= \max_j |\lambda_j|$, and the two energy scales:
	\begin{align}
		J_e^W := \sum_{\substack{x\in C_e\\ y \in D_e}}\; F(|x-y|)\|h_{x,y}\|\,,\qquad\qquad J_g^\Psi :=\sum_j \sum_{\substack{x\in C_g\\ y \in D_g}}\; \|\psi^j_{x,y}\|
	\end{align}
	where $e\in E_\Gamma$ and $g\in G_\Gamma$, and $e=\{C_e,D_e\}$ (and similarly for $g$), summing over all possible words and coefficients gives:
	\begin{align}
		&|w(\Gamma;z,\boldsymbol\lambda)|
		\leq\prod_{a\in A_\Gamma} \frac{\mathcal{Z}_{A_a}(\Re (z))}{|q_a(z)||\mathcal{Z}_{A_a}(z)|} \prod_{i\in D(E_\Gamma,G_\Gamma)}\frac{\mathcal{Z}_{B_{i}}(\Re (z))}{|\mathcal{Z}_{B_{i}}(z)|} e^{|z|2d^2 F_1} \prod_{e\in E_\Gamma}
		\left(e^{|z|d^2J_e^W}-1\right)\,\cdot
		\nonumber\\
		&\cdot\prod_{g\in G_\Gamma}
		\left(e^{|z|d^2\lambda_*J_g^\Psi}-1\right)\prod_{j\in X_{\Gamma}} d_{L,M}(z)\prod_{k\in \mathcal{C}_{\Gamma}^R}\frac{\mathcal{Z}_{B_{k}}(\Re (z))}{|\mathcal{Z}_{B_{k}}(z)|} e^{|z|d^2 F_1} \prod_{k\in \mathcal{C}_{\Gamma}^L}\frac{\mathcal{Z}_{B_{k+1}}(\Re (z))}{|\mathcal{Z}_{B_{k+1}}(z)|}e^{|z|d^2 F_1}
		\label{eq:polymerActivityRefinedBound}
	\end{align}
	where we used the definition of defect coefficient from Eq.~\eqref{eq:defectCdef}. Notice that, thanks to translational invariance, we can drop the dependence on the specific block.  Also notice that, thanks to the expression in Eq.~\eqref{eq:327}, for real $\beta_0$ we have the bound:
	\begin{align}
		e^{-2\beta_0 F_1} \leq q_k(\beta_0)\leq e^{2\beta_0 F_1}\,.
	\end{align}
	Moreover, $\mathcal{Z}_{A_a}(\Re (\beta_0))/|\mathcal{Z}_{A_a}(\beta_0)|=1$. Then, for each fixed $L$ and $M$, we can choose a radius $r_{\beta}$ small enough so that:
	\begin{align}
		|q_k(z)|^{-1} \leq 2 e^{2\beta_0 F_1}\,;\qquad\frac{\mathcal{Z}_{A_a}(\Re (z))}{|\mathcal{Z}_{A_a}(z)|} \leq 2\,;\qquad \frac{\mathcal{Z}_{B_i}(\Re (z))}{|\mathcal{Z}_{B_i}(z)|}\leq 2 \,,
	\end{align}
	for all $k$ and every block $A_a$ and $B_i$. Let us choose a constant $K_0$  depending on $r_\beta$ such that, for all $|z-\beta_0|< r_\beta$, it holds that:
	\begin{align}
		K_0\geq \max\left\{\frac{\mathcal{Z}_{A_a}(\Re (z))}{|q_a(z)||\mathcal{Z}_{A_a}(z)|} ,\frac{\mathcal{Z}_{B_{i}}(\Re (z))}{|\mathcal{Z}_{B_{i}}(z)|} e^{|z|2d^2 F_1}\right\}
	\end{align}
	Then, notice that we can bound the cardinality of the set $A_\Gamma$ as $|A_\Gamma| \leq 4(|E_\Gamma|+ |G_\Gamma|)+ 2|X_\Gamma|$ (there are at most $4$ $A$-blocks in each hyperedge, and only two for each defect bonds) and $|D(E_\Gamma, G_\Gamma)|\leq 2(|E_\Gamma|+|G_\Gamma|)$  (each hyperedge of $E_\Gamma/G_\Gamma$ contributes at most by two to Eq.~\eqref{eq:dirtySpacerDef}). Finally, also notice that $|\mathcal{C}_{\Gamma}^L|+|\mathcal{C}_{\Gamma}^R|\leq 2 |A_\Gamma|$ (by a simple overcounting in Eq.~\eqref{eq:312b}). Putting these estimates together with the upper-bound in Eq.~\eqref{eq:polymerActivityRefinedBound} allows us to prove Eq.~\eqref{eq:374} with $\zeta(g)$ given by:
	\begin{align}
		\zeta(g) := 
		\begin{cases}
			K_0^{14}\,(e^{|z|d^2J_e^W}-1) & g\in E_\Gamma
			\\
			K_0^{14}\,(e^{|z|d^2\lambda_*J_g^\Psi}-1)& g\in G_\Gamma
			\\
			K_0^6\,d_{L,M}(z) & g\in X_\Gamma
		\end{cases}\,
	\end{align}
	
	With this expression in hand, it is sufficient to prove that for some constant $C>0$, it holds that:
	\begin{align}
		\sum_{\Gamma \not\sim \Gamma_0} |w(\Gamma; z,\boldsymbol{\lambda})| e^{C\, |{\rm supp}(\Gamma)|} \leq \sum_{\Gamma \not\sim \Gamma_0} \prod_{g\in \Gamma} \;(\zeta(g)e^{C|{\rm supp}(g)|})\leq C\, |{\rm supp}(\Gamma_0)|\,.\label{eq:379}
	\end{align}
	Incompatibility between different polymers is defined as the existence of at least one $b\in {\rm supp}(\Gamma)$ such that $b\in {\rm supp}(\Gamma_0)$ as well. Then, another sufficient condition is given by:
	\begin{align}
		\sum_{\Gamma \not\sim \Gamma_0} |w(\Gamma; z,\boldsymbol{\lambda})| e^{C\, |{\rm supp}(\Gamma)|} &\leq \sum_{b\in {\rm supp}(\Gamma_0)} \norbra{\sum_{\Gamma | b\in {\rm supp}(\Gamma)}\; \prod_{g\in \Gamma} \;(\zeta(g)e^{C|{\rm supp}(g)|})}\leq 
		\\
		&\leq\sum_{b\in {\rm supp}(\Gamma_0)} C =  C\, |{\rm supp}(\Gamma_0)|\,.
	\end{align}
	We are now going to show that given $C>0$ we have the implication:
	\begin{align}
		\sup_{b} \sum_{g| b\in\supp({g})} (\zeta(g)e^{2C|{\rm supp}(g)|}) \leq C\qquad \implies \qquad\sum_{\Gamma | b\in {\rm supp}(\Gamma)} \prod_{g\in \Gamma} \;(\zeta(g)e^{C|{\rm supp}(g)|}) \leq C\,.\label{eq:381}
	\end{align}
	This can be proven by induction. In particular, introduce the two sequences:
	\begin{align}
		P_n(b) := \sum_{\substack{\Gamma | b\in {\rm supp}(\Gamma)\\|\Gamma|\leq n}}\; \prod_{g\in \Gamma} \;(\zeta(g)e^{C|{\rm supp}(g)|}) \,; \qquad\qquad\qquad P_n:= \sup_{b} P_n(b)\,.
	\end{align}
	We are going to prove by induction that $P_n\leq C$ for all $n$. The induction basis is the hypothesis of Eq.~\eqref{eq:381}. Then, assume that $P_{n-1}\leq C$ for $n>1$. Let $\Gamma$  be an element in the sum and let $g_0$ be one of its edge satisfying $b\in {\rm supp}(g_0)$. Then, $\Gamma\setminus g_0$ has at most $| {\rm supp}(g_0)|$ connected components. By singling out this hyperedge (and summing over all possibilities) we can upper-bound $P_n(b)$ as:
	\begin{align}
		P_n(b) &\leq \sum_{g_0| b\in {\rm supp}(g_0)}\;\zeta(g_0) e^{C|{\rm supp}(g_0)|} \prod_{b'\in {\rm supp}(g_0)} (1+P_{n-1}(b'))
		\\
		&\leq \sum_{g_0| b\in {\rm supp}(g_0)}\;\zeta(g_0) e^{C|{\rm supp}(g_0)|}  e^{P_{n-1}|{\rm supp}(g_0)|} \leq \sum_{g_0| b\in {\rm supp}(g_0)}\;\zeta(g_0)  e^{2C|\supp(g_0)|}\leq C\,,\label{eq:379b}
	\end{align}
	where in the last step we applied the hypothesis in Eq.~\eqref{eq:381}. This proves the claim.
	
	This means that in order to prove Eq.~\eqref{eq:379} it is sufficient to fix $C>0$, and then make the incident activities sufficiently small for the hypothesis of Eq.~\eqref{eq:381} to be satisfied. In order to do so, let us focus on the second last term in Eq.~\eqref{eq:379b}. First notice that, by construction, $|\supp(g_0)|\leq 6$ (which corresponds to a residual hyperedge connecting two $B$-blocks). Then, we can give the upper-bound:
	\begin{align}
		\sum_{g_0| b\in {\rm supp}(g_0)}\;\zeta(g_0)  e^{2C|\supp(g_0)|} \leq e^{12C}\norbra{\sum_{\substack{e\in \mathcal{W}\\ b \in {\rm supp}(e)}} \;\zeta(e)+\sum_{\substack{g\in \mathcal{Q}\\ b \in {\rm supp}(g)}} \;\zeta(g) + \sum_{\substack{e\notin \mathcal{W}\cup\mathcal{Q}\\ b \in {\rm supp}(e)}}\zeta(e)}
	\end{align}
	Let us examine each sum one by one. First, consider the last sum. Since $e$ connects at most two blocks, we can upper-bound it as:
	\begin{align}
		\sum_{\substack{e\notin \mathcal{W}\cup\mathcal{Q}\\ b \in {\rm supp}(e)}}\zeta(e) \leq 2K_0^6\,d_{L,M}(z)\,.\label{eq:381b}
	\end{align}  
	Define $\delta_M := d_{L,M} (\beta_0)$. Thanks to Lemma~\ref{lemma:oneSpacer}, $\lim_{M\rightarrow\infty} \delta_M =0$. Moreover, let us also introduce the constant $\eta_{L,M}(r_\beta)$ defined as:
	\begin{align}
		\eta_{L,M}(r_\beta):= \sup_{|z-\beta_0|\leq r_\beta} |d_{L,M} (z)-d_{L,M} (\beta_0)|\,.
	\end{align}
	This goes to zero as $r_\beta\rightarrow0$. Putting this two quantities together gives an upper-bound on Eq.~\eqref{eq:381b}. Then, for the case $e\in\mathcal{W}$, notice that by construction $J_e^W\leq \sum_{r>L}(r-L)F(r)$, so by choosing $L$ large enough so that $|z|d^2J_e^W<1$ for all $|z-\beta|\leq r_\beta$ we have:
	\begin{align}
		\sum_{\substack{e\in \mathcal{W}\\ b \in {\rm supp}(e)}} \;\zeta(e)  \leq 6K_0^{14}\,(e^{|z|d^2J_e^W}-1) \leq  6K_0^{14}\,|z|d^2J_e^W \leq 6 K_0^{14} r_\beta d^2 D_L(L)\,,
	\end{align}
	where we used the definition in Eq.~\eqref{eq:124}. Similarly, we can set $\lambda_*$ small enough for $|z|d^2\lambda_*J_g^\Psi<1$, allowing for the estimate:
	\begin{align}
		\sum_{\substack{g\in \mathcal{Q}\\ b \in {\rm supp}(e)}} \;\zeta(g) \leq 6K_0^{14}(e^{|z|d^2\lambda_*J_g^\Psi}-1) \leq 6 K_0^{14} r_\beta d^2 \lambda_* MC_\Psi\,,
	\end{align}
	where we used the fact that $J_g^\Psi\leq MC_\Psi $, and $C_\Psi<\infty$ thanks to the assumption on the perturbation $\Psi(\boldsymbol{\lambda})$.
	
	We are now ready to prove the right hand side of Eq.~\eqref{eq:381}. Indeed, notice that each hyperedge $g$ has support on at most $6$ blocks. Then, using the estimates above we have:
	\begin{align}
		\sup_{b} \sum_{g| b\in\supp({g})} (\zeta(g)e^{2C|{\rm supp}(g)|}) \leq 6 e^{12C}K_0^{14}\norbra{\delta_M + \eta_{L,M}(r_\beta)+r_\beta d^2 (D_L(L)+\lambda_* MC_\Psi)}\,.
	\end{align}
	It is thus sufficient to choose $L$ large enough for $D_L(L)$ to be small, then $M\geq L$  such that $\delta_M$ is also small, then $r_\beta$ so that $\eta_{L,M}(r_\beta)\leq C/(4(6 e^{12C}))$, and finally tune $\lambda_*$  so that also the last term is small. This shows that Eq.~\eqref{eq:381} holds, which directly implies the claim. 
\end{proof}

	\section{Conclusions}\label{sec:conclusions}

From a physical perspective, the absence of ordinary thermal phase transitions established here throughout the regime $\alpha > 2$ is entirely expected on energetic--entropic grounds. As captured by standard domain-wall arguments, the stability of an ordered phase at finite temperature requires the energy cost of creating a domain wall across a cut to grow with the system size. Whenever the surface energy across any bipartition remains finite (which here holds at $\alpha > 2$) introducing a domain wall incurs only an $\mathcal{O}(1)$ energetic penalty, which is outweighed by the logarithmic entropic gain associated with being at $T > 0$. Our result rigorously extends this classical picture~\cite{ising1925beitrag,ruelle1968statistical,dyson_existence_1969,frohlich1982phase} to arbitrary translationally invariant quantum spin chains, showing that translational invariance, finite surface energy, and a Lieb-Robinson bound are sufficient to rule out thermal criticality. 

This result also clarifies the nature of recent experimental observations of finite-energy phase transitions in one-dimensional trapped-ion simulators~\cite{schuckert_observation_2025}: that experiment realized Hamiltonians with exponentially decaying interactions, whose decay rate is explicitly scaled inversely with the system size alongside a Kac normalization. Because the couplings depend on the chain length, the effective interaction range grows extensively and yields mean-field-like scaling in the thermodynamic limit, which is outside the scope of our no-go results.

Our results expose a subtle structural divide between short-range (or exponentially decaying) and algebraically decaying one-dimensional quantum systems. Because many standard properties of one-dimensional Gibbs states have been proved using the boundedness and locality of imaginary time evolution, it remains largely open which structural and algorithmic guarantees survive in the sub-exponential regime:
\begin{itemize}
\item \emph{Area laws.} Thermal states of long-range models satisfy area laws for the mutual information~\cite{wolf_area_2008} under the assumption of decay of correlations \cite{kim_thermal_2025} for polynomially decaying interactions with $\alpha \ge \frac{(D+1)}{2}$. On the other hand, stronger R\'enyi generalizations and in particular an area law for the max-mutual information defined via the max-relative entropy $D_{\max}$~\cite{scalet_computable_2021} are potentially more sensitive to the operator norm of boundary perturbations. The divergence of $D_{\max}$ uncovered in Remark~\ref{re:dmax} suggests that such multiplicative area laws may genuinely fail at low temperatures beyond exponential decay.
 \item \emph{Correlations and mixing conditions.} Similarly, it is of importance to consider measures of correlation beyond covariance, such as mutual information and the strong ($L_\infty$) mixing condition~\cite{bluhm_exponential_2022,perez2023locality}. Unlike the ordinary covariance, these are closely linked to multiplicative operator bounds and complex-time locality, so whether it holds or breaks down for sub-exponential tails is still unresolved. This might have direct consequences for rapid thermalization~\cite{bardet_rapid_2023}. The conditional mutual information decays in long-range at all temperatures \cite{chen_quantum_2025,rosa-ruiz_static_2026,yang_improved_2026} for large enough $\alpha$, although it is unclear whether the strongest possible type of decay holds \cite{kuwahara_clustering_2025,bakshi_dobrushin_2026,kim_high-temperature_2026}.
\item \emph{Tensor network approximations.} For finite-range 1D chains, thermal states admit efficient matrix product operator (MPO) approximations with low bond dimension~\cite{kuwahara_improved_2021,bakshi_entanglement_2026}. In contrast, current rigorous MPO approximations for 1D long-range systems ($\alpha > 2$) require superpolynomial (quasipolynomial) bond dimension~\cite{achutha_provably_2025}, and it is thus open whether more efficient descriptions exist. The same applies also to low-depth state preparation algorithms \cite{pilatowsky-cameo_one-dimensional_2026}.
\item \emph{Entanglement.} Finite-range chains exhibit strictly finite bipartite entanglement and spatial entanglement sudden death at all positive temperatures~\cite{bakshi_entanglement_2026,scalet_spatial_2026,pilatowsky-cameo_one-dimensional_2026}, but the proofs rely on the convergence  imaginary time evolution. Quantifying how much genuine quantum entanglement can persist at low temperatures in sub-exponential and power-law chains remains open.
   
    \item \emph{Partition function estimation.} An algorithmic task where a positive answer does appear within reach is the classical estimation of the partition function and free energy density. This can either be through arguments involving transfer matrices \cite{fawzi_subpolynomial-time_2023,scalet_faster_2024} or via algorithmic cluster expansions~\cite{harrow_classical_2020,harrow_classical_2020,sanchez-segovia_high-temperature_2025,sanchez-segovia_efficient_2026,putterman_when_2026} together with the zero-freeness established in our proofs.
\item \emph{Operator growth.} In the theory of many-body dynamics and quantum chaos \cite{parker_universal_2019,avdoshkin2020euclidean}, the Euclidan operator growth is related to the growth of Lanczos coefficients and to the emergence of quantum many-body chaos. Our result shows that the sublinear operator growth observed in 1D systems might break down for sub-exponentially ranged interactions, in analogy with higher dimensions \cite{bouch2015complex,cao_statistical_2021,shiraishi_sfrac12_2026}, but without this growth having a thermodynamic effect.
\item \emph{Gibbs sampling and mixing times.} A question of interest is also whether Lindbladians with the long-range Gibbs state as a fixed point mix rapidly towards it \cite{chen_efficient_2025,ding_efficient_2025,gilyen_quantum_2026}. The analogous question for the finite-range case has recently been covered in various works \cite{rouze_rapid_2026,capel_modified_2026,kim_rapid_2026,chen_spectral_2026,gao_complete_2026} and, importantly, some of the proof techniques for bounding mixing times do not rely on the convergence of the imaginary-time evolution \cite{rouze_efficient_2026,rouze_optimal_2026,bakshi_algorithmic_2026}
\end{itemize}

The two more concrete consequences of the divergence of imaginary time evolution are given by Remarks \ref{re:dmax} and \ref{re:work}. First, from a quantum information and many-body perspective, \ref{re:dmax} shows that the max-relative entropy $D_{\max}(U_0 \sigma U_0^\dagger \| \sigma)$ between the Gibbs state $\sigma$ and its locally perturbed counterpart $U_0 \sigma U_0^\dagger$ diverges in the thermodynamic limit below a threshold temperature. This resembles modern diagnostics of \emph{strong-to-weak spontaneous symmetry breaking} (SW-SSB)~\cite{lessa_strong--weak_2025,sala_spontaneous_2024} and \emph{mixed-state strange correlators}, which probe mixed-state order through the distinguishability between $\sigma$ and a locally perturbed state as measured by nonlinear correlators, and most notably the fidelity correlator or R\'enyi-$2$ correlators~\cite{lessa_strong--weak_2025,weinstein_efficient_2025,liu_diagnosing_2025}. Viewing these diagnostics through the hierarchy of sandwiched $\alpha$-R\'enyi relative entropies \cite{datta2009min,berta2017variational,muller-lennert_quantum_2013,wilde_strong_2014}), Remark~\ref{re:dmax} establishes a sharp separation: whereas both the $\alpha = 1/2$ (fidelity) and $\alpha = 1$ (Umegaki relative entropy) diagnostics remain uniformly bounded by $4\beta F_0$ at all temperatures whenever $F_0 < \infty$, the $\alpha \to \infty$ limit undergoes a low-temperature divergence as soon as the interaction decays slower than exponentially. It is an intriguing open question whether this extreme-R\'enyi singularity represents a genuinely new class of purely quantum \emph{mixed-state phase transition} tuned by the interaction range.

Second, from a quantum thermodynamic perspective, Remark~\ref{re:work} demonstrates that the complex-time divergence directly impacts the work statistics of a strictly local quench $U = X_0$ in the two-point measurement (TPM) scheme~\cite{talknerFluctuationTheoremsWork2007,campisi_colloquium_2011}. We showed that even though every polynomial moment $\mathbb{E}[|w|^n]$ of the work distribution $p(w)$ remains bounded in the thermodynamic limit, the moment generating function $\mathbb{E}[e^{\lambda w}]$ diverges for sufficiently large $|\lambda| \ge \lambda^*$. Such behavior is the hallmark of \emph{heavy tails} in $p(w)$, where exponential moments are governed by rare, collective many-body fluctuations, which is strictly forbidden when $\tau_z(Q)$ is entire (as in finite-range or exponentially decaying 1D chains). This is potentially related to a breakdown of large deviation statistics in long-range thermal states \cite{lenci_large_2005,ogata_large_2008,roeck_locality_2015}, which relies on the existence and smoothness of the cumulant generating function.

Taken together, our results complete the characterization of ordinary thermal phase transitions in one-dimensional quantum lattice systems while revealing that the boundary of exponential interaction decay may mark a genuinely quantum threshold. Exploring the consequences of this regime offers a rich direction for future research.

\vspace{0.5cm}

\emph{Note added:} Upon completion of this work we became aware of related upcoming results in the non-translation invariant setting by Cai Mingzhou and Tomotaka Kuwahara \cite{caitomotaka}.

\vspace{0.5cm}

\emph{AI Use Disclosure:} The authors have made use of large language models to assist with derivations and literature review. The current proof form, the figures and the text are purely human made (with the only exception of App.~\ref{app:leanCertificates}).

\section*{Acknowledgements}

The authors thank \'Angela Capel and David P\'erez-Garc\'ia for collaborations on related topics, Antonio Pérez Hernández for useful comments on a preliminary version of the draft, and Cai Mingzhou and Tomotaka Kuwahara for sharing the concurrent manuscripts with similar results \cite{caitomotaka}. 
M.S. and A.M.A.  acknowledge support from the Spanish Agencia Estatal de Investigacion through the grants  ``PID2023-150847NA-I00'', ``EUR2025-164823'' and ``PCI2024-153448'', funded by
MICIU/AEI/10.13039/501100011033 and co-funded by the EU. 
This project was funded within the QuantERA II Programme that has received funding from the EU’s H2020 research and innovation programme under the GANo. 101017733.
This publication has also been funded within the framework of the R\&D\&I Project CEX2025-001574-S, funded by MICIU/AEI/10.13039/501100011033. The research presented in this publication falls within the research line ``Quantum Matter and Fields''. 
	
	\bibliography{bib.bib}
	
	\newpage
	\appendix
	
	\section{Complex time evolution for $k$-bodies exponentially decaying interactions}\label{app:kBodiesExp}

In this section we are going to show how to extend the proof of Thm.~\ref{thm:analyticComplexEvEXP} to the case of $k$-bodies interactions for $k>2$. To this end, let us denote by $\mathcal{T}_k(z)$ the generating function  of $T_n^{(k)}$, i.e., the weighted sum of all the trajectories of $n$ steps, defined through the iterative process:
\begin{enumerate}
	\item at time-step $n=0$ let the active set be given by $S:=\{0\}$;
	\item at any time $n>0$, choose one of the points from $x\in S$, and a set $X$ such that $|X| = k$ and $x\in X$. This contributes with a multiplicative weight of $e^{-\xi {\rm diam}(X)}$ to the trajectory. Moreover, add to $S$ all the points in $X\setminus S$.
\end{enumerate}
This is the direct generalization of the process in the proof of Thm.~\ref{thm:timeEvDeco} to $k$-bodies interaction. Then, similarly to the two-body case, it is sufficient to show that $\mathcal{T}_k(z)$ is entire analytic. 

To do so, we introduce an auxiliary process whose generating function is given by $\widetilde{\mathcal{T}}_2(z)$ (and whose entirety follows directly from Thm.~\ref{thm:timeEvDeco}), and then show how we can bound $\mathcal{T}_k(z)$ in terms of $\widetilde{\mathcal{T}}_2(z)$. Let $t_n:= \{S_j, x_j, X_j\}_{j\leq n}$ be a trajectory contributing to $T_n^{(k)}$. Then, we can associate an auxiliary trajectory $\tilde{t}_n := \{\tilde{S}_j, \tilde{x}_j, \tilde{y}_j\}_{j\leq n}$ as follows: 
\begin{enumerate}
	\item given $X_j$ with anchor $x_j$, let $\tilde{x}_j\in \tilde{S}_{j-1}$ be the leftmost point such that ${\rm dist}(x_j, \tilde{S}_{j-1}) = {\rm dist}(x_j, \tilde{x}_{j}) $; 
	\item choose $\tilde{y}_j$ to be the leftmost point satisfying $\tilde{y}_j\in(X_j\setminus \tilde{x}_j)$;
	\item let $\tilde{S}_j := \tilde{S}_{j-1}\cup \tilde{y}_j$.
\end{enumerate}
The weight associated to the trajectory $\tilde{t}_n$ is given by the usual product $\prod_{j} e^{-\xi |\tilde{x}_j-\tilde{y}_j|}$. Let us also introduce the following function:
\begin{align}
	D(S_j, \tilde{S}_j) := \sum_{x\in S_j} \; {\rm dist}(x, \tilde{S}_j)\,.
\end{align}
We can upper-bound its variation as follows:
\begin{align}
	D(S_j, \tilde{S}_j) -D(S_{j-1}, \tilde{S}_{j-1}) &= \sum_{x\in S_{j-1}}\; \norbra{{\rm dist}(x, \tilde{S}_j)-{\rm dist}(x, \tilde{S}_{j-1})} + \sum_{x\in X\setminus S_{j-1}}\;{\rm dist}(x, \tilde{S}_j)\leq
	\\
	&\leq \norbra{{\rm dist}(x_j, \tilde{S}_j)-{\rm dist}(x_j, \tilde{S}_{j-1})} + \sum_{x\in X\setminus S_{j-1}}\;{\rm dist}(x, \tilde{S}_j)\leq
	\\
	&\leq \norbra{|x_j-\tilde{y}_j|- |x_j-\tilde{x}_j|} + \sum_{x\in X\setminus S_{j-1}}\;{\rm dist}(x, \tilde{S}_j)\leq
	\\
	&\leq - |x_j-\tilde{x}_j| + \sum_{x\in X}\;|x-\tilde{y}_j| \leq- |x_j-\tilde{x}_j| +(k-1){\rm{diam}}(X) \label{eq:A4}
\end{align}
where in the second step we singled out $x_j$ from the first sum, then we used the fact $\tilde{y}_j\in \tilde{S}_j$ and ${\rm dist}(x_j, \tilde{S}_{j-1}) = {\rm dist}(x_j, \tilde{x}_{j}) $ to simplify the first parenthesis, and finally we used the fact that $x_j\notin X\setminus S_{j-1}$ to include $|x_j-\tilde{y}_j|$ into the sum over $x\in X$. Moreover, also notice that from the triangle inequality it follows that:
\begin{align}
	|\tilde{x}_j-\tilde{y}_j| \leq |x_j-\tilde{x}_j|  + {\rm diam}(X_j)\,.
\end{align}
Then, putting this expression together with Eq.~\eqref{eq:A4} gives:
\begin{align}
	\sum_{j } |\tilde{x}_j-\tilde{y}_j| &= -D(S_n, \tilde{S}_n) +D(S_0, \tilde{S}_0) + \sum_{j } \norbra{|\tilde{x}_j-\tilde{y}_j| + D(S_j, \tilde{S}_j) -D(S_{j-1}, \tilde{S}_{j-1})}\leq
	\\
	&\leq k\sum_{j} {\rm diam}(X_j)\,,\label{eq:A7}
\end{align}
where we used the fact that, by construction, $D(S_0, \tilde{S}_0) = 0$ and $D(S_n, \tilde{S}_n)\geq0$. This proves that the weight associated to $\tilde{t}_n$ with rate $\xi/k$ is larger than the one for $t_n$ with rate $\xi$. Still, it should be noticed that more than one trajectory from $T_n^{(k)}$ can correspond to the same $\tilde{t}_n$. Then, let $\{{t}_{i}\}_{{t}_{i}\rightarrow \tilde{t}_n}$ be the set of preimages of $\tilde{t}_n$. Then, using Eq.~\eqref{eq:A7} we obtain:
\begin{align}
	\sum_{\{{t}_{i}\}_{{t}_{i}\rightarrow \tilde{t}_n}} \prod_{j}\; e^{-\xi {\rm diam}(X_j^{(i)})} \leq e^{-\frac{\xi}{2k} \sum{|\tilde{x}_j-\tilde{y}_j|}}  \prod_{j}\;\norbra{\sum_{X_j^{(i)}\,|\,\tilde{y}_j\in X_j^{(i)}\setminus \tilde{x}_j} e^{-\frac{\xi}{2} {\rm diam}(X_j^{(i)})}} \,,\label{eq:A8}
\end{align}
where we split each exponent in two, and then applied Eq.~\eqref{eq:A7} only to one of the halves. We are going to prove that there exists a constant upper-bounding each of the remaining parenthesis. First, let us expand the sum by allowing any $\tilde{y}_j\in X_j^{(i)}$, so to drop the dependency on $\tilde{x}_j$. Then, let $X_j^{(i)} = \{x_1<\dots<x_k\}$ be compatible with $\tilde{y}_j$. Such a set is uniquely specified by the index $m$ such that $x_m = \tilde{y}_j$, and by the set of gaps $g_m := x_{m+1}-x_m$. Moreover, two trajectory are different if they differ by the anchor $x_j$. Then, we can upper-bound each of the parenthesis in Eq.~\eqref{eq:A8} as:
\begin{align}
	\sum_{X_j^{(i)}\,|\,\tilde{y}_j\in X_j^{(i)}\setminus \tilde{x}_j} e^{-\frac{\xi}{2} {\rm diam}(X_j^{(i)})} \leq k\cdot k \sum_{\{g_m\}} e^{-\xi \sum_{m} g_m/2} = k^2 \norbra{\sum_{g=1} e^{-\xi g/2}}^{k-1} = \frac{k^2}{(e^{\xi/2}-1)^{k-1}}\,,
\end{align}
where the two factors $k$ are an upper-bound accounting for the possible choices of $\tilde{y}_j$ and $x_j$, and we implicitly used the fact that ${\rm diam}(X_j^{(i)})=\sum_{m} g_m$, and that there are exactly $(k-1)$ gaps. We denote by $C$ the constant above.

This proves that:
\begin{align}
	\mathcal{T}_k(|z|) \leq \sum_{n=0}^{\infty} \;\frac{|z|^n}{n!} \sum_{\tilde{t}_n} \; C^n\,e^{-\frac{\xi}{2k} \sum{|\tilde{x}_j-\tilde{y}_j|}} \leq \mathcal{B}_{\xi/2k}(e^{C|z|q_{\xi/2k}}C|z|)^2
\end{align}
where in the last step we used Eq.~\eqref{eq:37}. This proves that $\mathcal{T}_k(z)$ is entire in the thermodynamic limit. Then, following the proof of Thm.~\ref{thm:timeEvDeco}, since $\tau_{z}^{[a,b]}(Q)$ can be approximated uniformly in $[a,b]$ by a sequence of finite dimensional operators, it also follows that the complex time evolution is entire in the thermodynamic limit.

	\section{Lieb-Robinson bounds for the localization of QBP operators}\label{app:LRbounds}

In this section we provide an upper-bound on the three quantities:
\begin{align}
	G(r,t) :&= \sup_{\substack{Q \;{\rm single \;site},\\ \|Q\|=1}}\; \|\tau_t^H (Q) - \EE_{B_r({\rm supp}(Q))}[\tau_t^H (Q)]\|\,;\label{eq:appGdef}
	\\
	\overline{G}(r) :&= \int_{-\infty}^{\infty}\de t \; f_\beta(t) \,\int_{0}^{|t|}\de u\; G(r, u)\,;\label{eq:appGBardef}
	\\
	\gamma(a,n) :&= \sum_{x \in [1,a]}\sum_{w \in [1,a]}  \mathcal{R}( |a-x|)\mathcal{R}(|n-w|) \,\overline{G}(|x-w|)\,,\label{eq:appGammadef}
\end{align}
depending on the decay rate of $F(r)$. We summarize the results in the following table:
\begin{equation*}\renewcommand{\arraystretch}{2.1}
	\begin{array}{|c|c|c|c|}
		\hline
		\textbf{Interaction decay}& G(r,t) &\overline{G}(r) & \gamma(a,n) \\ \hline 
		\text{exponential}&\min\left\{2,\frac{\norbra{e^{v_{LR} |t|}-1}e^{-\mu r}}{1-e^{-\mu}}\right\}
		&e^{- \mu_\beta r} & e^{-\nu |a-n|}\\[1.7mm]\hline
		\text{algebraic}&(1+|t|)^{p} \norbra{\frac{\log^{\alpha-1} (e+r)}{(1+r)^{\alpha-1}}}
		&\frac{\log^{\alpha-1} (e+r)}{(1+r)^{\alpha-1}} &\frac{\log^{\alpha-1} (e+|a-n|)}{(1+|a-n|)^{\alpha-1}} \\[1.7mm]\hline
		\;\;\text{algebraic, two body}\;\;&
		  (1+|t|)^{p} (1+r)^{1-\alpha}
		&(1+r)^{1-\alpha} & (1+|a-n|)^{1-\alpha}\\\hline
	\end{array}
	\vspace{0.2cm}
\end{equation*}
where all quantities should be intended up to a constant. In the next subsections we explain how one get these bounds in each regime.

\subsection{Exponentially decaying interactions}\label{subsec:ExpDecLR}

Let $F(r) = \bigo{e^{-\xi r}}$ for some $\xi>0$. Then, the standard Lieb-Robinson bound for exponentially decaying interactions reads~\cite{nachtergaele2009locality}:
\begin{align}
	\| [A, \tau_t^H(B)]\| \leq C\|A\|\|B\| \min\left\{2,\norbra{e^{v_{LR} |t|}-1}e^{-\mu d(A,B)}\right\}\,,\label{eq:expLR}
\end{align}
where we assume $A$ and $B$ to be single site observables and $\sum_r F(r)e^{\mu r}< \infty$. Suppose for the moment that the lattice $\Lambda$ is finite, and introduce the single-site depolarizing operator:
\begin{align}
	\E_x[C] := \int_{\mathcal{U}[\A_x]} \de U_x\; U_xCU_x^\dagger\,,
\end{align} 
where we implicitly introduced the Haar measure over $\mathcal{U}[\A_x]$, the set of unitaries localized at $x$. Then, given an arbitrary ordering of the points $\Lambda\setminus B_r({\rm supp}(Q)) = \{y_1,\dots ,y_k\}$, we can rewrite the conditional expectation as:
\begin{align}
	\EE_{B_r({\rm supp}(Q))} = \E_{y_k}\circ \E_{y_{k-1}}\circ\dots\circ \E_{y_1}\,.
\end{align}
Set by convention $ \E_{y_0} = \idO$, and define $Q_n(t) := \E_{y_{n-1}}\circ\dots\circ \E_{y_0} [\tau_t^H (Q) ]$.  The expression above allows us to rewrite the difference in Eq.~\eqref{eq:appGdef} in terms of a telescoping sum:
\begin{align}
	\|\EE_{B_r({\rm supp}(Q))}[\tau_t^H (Q)]-\tau_t^H (Q)\| &\leq \sum_{n=1}^k \|(\E_{y_n} -\idO)Q_n(t)\|\leq \sum_{n=1}^k \int \de U_{y_n}\; \|[U_{y_n}, Q_n(t)]U_{y_n}^\dagger\|\leq 
	\\
	&\leq \sum_{y\notin B_r({\rm supp}(Q))} \; \bigg ( \sup_{\substack{C_y\in \A_y\\ \|C_y\|\leq 1}} \|[C_y,\tau_t^H (Q)]\|\bigg)\,,
\end{align}
where, in the second line, we took the superior over all unitaries, and used the fact that $\tau_t^H (Q)$ has a larger support than any $Q_n(t)$ to get rid of the conditional expectations. At this point, applying Eq.~\eqref{eq:expLR} we obtain:
\begin{align}
	\|\EE_{B_r({\rm supp}(Q))}[\tau_t^H (Q)]-\tau_t^H (Q)\| &\leq C \norbra{e^{v_{LR} |t|}-1} \sum_{\ell =r}^\infty e^{-\mu \ell} = \frac{C\norbra{e^{v_{LR} |t|}-1}e^{-\mu r}}{1-e^{-\mu}}\,.\label{eq:A9}
\end{align}
Since the quantity on the right-hand side is independent of $Q$, this provides an upper-bound to $G(r,t)$. For long times, this estimate ceases to be meaningful, and we can give the trivial bound $G(r,t)\leq 2$.

We can pass to give an estimate for $\overline{G}(r)$. To this end, split the integration in $\de t$ in two parts, i.e., $|t|\leq T$ and $|t|>T$. For the first part, we can use the Lieb-Robinson estimate:
\begin{align}
	\int_{|t|\leq T}\de t \; f_\beta(t) \,\int_{0}^{|t|}\de u\; G(r, u)\leq \int_{-\infty}^\infty \de t \; f_\beta(t) \norbra{\frac{\norbra{e^{v_{LR} T}-1}e^{-\mu r}}{v_{LR}(1-e^{-\mu})}}= \frac{\norbra{e^{v_{LR} T}-1}e^{-\mu r}}{v_{LR}(1-e^{-\mu})}\,,
\end{align}
where we used the fact that $f_\beta(t) $ is a probability density. On the other hand, for $|t|>T$, we use the trivial bound $G(r,t)\leq 2$, together with the estimate $f_\beta(t) \leq \frac{4}{\beta \pi}\norbra{\frac{e^{-\pi |t|/\beta}}{1-e^{-\pi |t|/\beta}}}$ to obtain:
\begin{align}
		\int_{|t|\geq T}\de t \; f_\beta(t) \,\int_{0}^{|t|}\de u\; G(r, u)\leq \frac{16}{\beta \pi}\int_{T}^\infty\de t \; \norbra{\frac{e^{-\pi |t|/\beta}}{1-e^{-\pi |t|/\beta}} }|t|\leq \frac{16}{ \pi^3}\norbra{ \frac{(\pi T +\beta)e^{-\pi T/\beta}}{1-e^{-\pi T/\beta}}}\,.
\end{align}
Then, choosing $T = \frac{\mu r}{v_{LR}+ \pi/\beta}$ gives:
\begin{align}
	\overline{G}(r)\leq \min\left\{2C,\norbra{ \frac{C\norbra{e^{v_{LR} T}-1}e^{-\mu r}}{v_{LR}(1-e^{-\mu})}}+\norbra{\frac{16}{ \pi^3}\norbra{ \frac{(\pi T +\beta)e^{-\pi T/\beta}}{1-e^{-\pi T/\beta}}}}\right\}\leq C_\beta e^{- \mu_\beta r}\,,
\end{align}
where we introduced the two constants $C_\beta>0$ and $\mu_\beta < \frac{\pi \mu}{\beta v_{LR} + \pi}$.

Finally, we are now ready to evaluate Eq.~\eqref{eq:appGammadef}. In this case $\mathcal{R}(r) \leq C e^{-\xi r}/(1-e^{-\xi})$. Moreover, notice that the exponential function satisfies the convolution property:
\begin{align}
	\sum_{x\in \Z}e^{-\mu |r-x|}e^{-\mu |x|} = e^{-\mu r}\norbra{r+1+\frac{2e^{-2\mu}}{1-e^{-2\mu}}}\leq  C_{\mu,\mu'}e^{-\mu' |r|}\,,
\end{align}
where $0<\mu'<\mu$ and $C_{\mu,\mu'}$ is a positive constant. This allows us to give the estimate:
\begin{align}
	\gamma(a,n) &\leq \frac{C_\beta}{(1-e^{-\xi})^2}\sum_{x \in [1,a]}\sum_{w \in [1,a]} e^{-\xi |a-x|}e^{-\xi |n-w|} e^{-\mu_\beta |x-w|} \leq 
	\\
	&\leq\norbra{\frac{C_\beta (C_{\nu',\nu ''})(C_{\nu,\nu ''})}{(1-e^{-\xi})^2}} e^{-\nu |a-n|}\,,
\end{align}
where $0<\nu<\nu''<\nu':=\min\{\xi, \mu_\beta\}$. This proves the claim.

\subsection{Polynomially decaying interactions}\label{subsec:PolyDecLR}
 
Let $F(r) = \bigo{r^{-\alpha}}$ and $\alpha>2$. In this case, we can use the estimate from Thm.1 in~\cite{else2020improved}:
\begin{align}
	\| [A, \tau_t^H(B)]\| \leq C \|A\|\|B\| \norbra{ \min\left\{2,\norbra{ e^{v_{LR} |t|- r^{1-\sigma}}+\frac{(1+|t|)^{\frac{2-\sigma}{1-\sigma}}}{r^{\sigma (\alpha-1)}}}\right\}}\,,\label{eq:polyLR}
\end{align}
where $A$ and $B$ are single site operators, $r := d(A,B)$, $\frac{2}{\alpha}<\sigma<1$. Notice that compared to Thm.1 in~\cite{else2020improved}, we have the different upper-bound $(|t|+|t|^{1+(1-\sigma)^{-1}})\leq (1+|t|)^{1+(1-\sigma)^{-1}}$, and also notice that we use a different convention for $\alpha$ (that is, the $\alpha$ they use corresponds to $\alpha-1$ in our notation). In analogy with~\cite{foss2015nearly} let us denote by $\mathcal{C}_r(t)$ the quantity inside of the parenthesis of Eq.~\eqref{eq:polyLR}.

Applying directly the proof strategy in App.~\ref{subsec:ExpDecLR} is not sufficient to obtain a strong enough bound. In fact, in this case we are only able to prove that $\overline{G}(r) \leq  C r^{2+\varepsilon-\alpha}$ for some $\varepsilon>0$.  To this end, define for all $\varepsilon<(\alpha-1)(\alpha-2)/\alpha$, let $\sigma = 1 - \varepsilon/{(\alpha-1)}$. The assumption on $\varepsilon$ implies that $\sigma$ is in the right interval. Then, denote by $p = \frac{\sigma(\alpha-1)}{(1-\sigma)} = \frac{(\alpha-1-\varepsilon)(\alpha-1)}{\varepsilon}$. One can prove that:
\begin{align}
	\mathcal{C}_r(t)\leq C_{p_\varepsilon} \frac{(1+|t|)^{p_\varepsilon}}{r^{\alpha-1-\varepsilon}}\,,
\end{align}
Indeed, one can choose $C_{p_\varepsilon}$ large enough to control the exponential tail in terms of the polynomial. Moreover, thanks to the condition on $\varepsilon$, we also have that $p_\varepsilon> \frac{2-\sigma}{1-\sigma} = \frac{(\alpha-1+\varepsilon)}{\varepsilon}$. Then, integrating the filter function $f_\beta(t)$ together with the factor $(1+|t|)^p$ gives the claim. Similarly, using the convolution property of the algebraically decaying interactions, we can also obtain that $\gamma(a,n) \leq C (|a-n|)^{2+\varepsilon-\alpha}$.

To obtain a better scaling, let us therefore the split the Hamiltonian as $H= H^{\leq R}+H^{>R}$, where $H^{\leq R}$ is strictly finite range, containing all the interactions terms of diameter at most $R$. Then, approximating the time evolution of $H$ with $H^{\leq R}$ has a cost:
\begin{align}
	\|\tau^{H}_t(Q)- \tau^{H^{\leq R}}_t(Q)\| 
	&\leq \int_0^{|t|}\de s \; \|[H^{>R}, \tau^{H^{\leq R}}_s(Q)]\|\leq
	\\
	&\leq \sum_{r=R+1}^{\infty}\; F(r)\sum_{\substack{x\in\Lambda, \; y\in\Lambda\\
			d(x,y)=r}} \int_0^{|t|}\de s \; \|[h_{xy}, \tau^{H^{\leq R}}_s(Q)]\|\,.\label{eq:A19}
\end{align}
We can use Eq.~\eqref{eq:polyLR} to upper-bound the norm of the commutator. Indeed, we have that:
\begin{align}
	\sum_{\substack{x\in\Lambda, \; y\in\Lambda\\
			d(x,y)=r}} \|[h_{xy}, \tau^{H^{\leq R}}_s(Q)]\| \leq  C M 	\sum_{\substack{x\in\Lambda}} \mathcal{C}_{{\rm dist}(x, {\rm supp}(Q))}(s)\,,
\end{align}
where we simplified the sum since $Q$ is single site, so the support of $\tau^{H^{\leq R}}_s(Q)$ has a diameter of at most $R$ (while the distance between $x$ and $y$ is larger than $R$, so $\tau^{H^{\leq R}}_s(Q)$ has to commute with at least one between $\A_x$ and $\A_y$). We show that the sum on the right hand side has a algebraic behaviour. To see this, let us split $\mathcal{C}_r(t)$ in exponential and polynomial parts, and let us study them independently. For simplicity of notation, let us denote by $L_t := (1+|t|)^{\frac{2-\sigma}{1-\sigma}}$, i.e., the numerator of the polynomial tail. Also introduce $\widetilde{L}_t = \frac{L_t}{(1+|t|)} = (1+|t|)^{\frac{1}{1-\sigma}}$. Then, we can estimate the sum of the exponential part:
\begin{align}
	\sum_{r>0} \; \min\{2, e^{v_{LR} |t|- r^{1-\sigma}}\} \leq  2 c_1 \widetilde{L}_t + \sum_{r>c_1\widetilde{L}_t } \;  e^{v_{LR} |t|- r^{1-\sigma}}\,,
\end{align}
where we split the sum at $c_1\widetilde{L}_t $, and we used the trivial bound for the first part, and the exponential tail for the second. Choose $c_1$ large enough so that, for all  $r>c_1\widetilde{L}_t $, it holds that $r^{1-\sigma}\geq 2v_{LR}|t|$. Then, we can upper-bound the exponential sum as:
\begin{align}
	\sum_{r>c_1\widetilde{L}_t } \;  e^{v_{LR} |t|- r^{1-\sigma}} \leq \sum_{r>0} \;  e^{- r^{1-\sigma}/2} <\infty\,,\label{eq:A22}
\end{align}
which allows us to conclude that:
\begin{align}
	\sum_{r>0} \; \min\{2, e^{v_{LR} |t|- r^{1-\sigma}}\} \leq  c_2 \widetilde{L}_t\,,
\end{align}
where one needs to adjust $c_2$ to take care of the constant contribution from Eq.~\eqref{eq:A22}. A similar procedure can be applied to the polynomial tail, by splitting the sum at $r_0 = \lceil L_t^{(\sigma(\alpha-1))^{-1}} \rceil$: 
\begin{align}
	\sum_{r>0} \; \min\{2, \frac{L_t}{r^{\sigma (\alpha-1)}}\} \leq  2 r_0+ L_t\sum_{r>r_0 } \;  \frac{1}{r^{\sigma (\alpha-1)}} \leq C_1(r_0 + L_t r_0^{1-\sigma (\alpha-1)})\leq C_2 \lceil L_t^{(\sigma(\alpha-1))^{-1}} \rceil\,.
\end{align}
Now, notice that $L_t^{(\sigma(\alpha-1))^{-1}} = (1+|t|)^{\frac{2-\sigma}{(1-\sigma)\sigma(\alpha-1)}}$. Due to the condition on $\sigma$, it holds that $\frac{2-\sigma}{(1-\sigma)\sigma(\alpha-1)}\leq \frac{1}{1-\sigma}$. Then, putting everything together we can conclude that:
\begin{align}
	\sum_{r>0}\mathcal{C}_{r}(t) \leq C(1+|t|)^{\frac{1}{1-\sigma}}\,.
\end{align}

Going back to Eq.~\eqref{eq:A19} we get the inequality:
\begin{align}
	\|\tau^{H}_t(Q)- \tau^{H^{\leq R}}_t(Q)\| \leq C\sum_{r=R}^{\infty}\; F(r)\int_0^{|t|}\de s \; (1+|s|)^{\frac{1}{1-\sigma}}\leq C \mathcal{R}(R) (1+|t|)^{\frac{2-\sigma}{1-\sigma}}\,.
\end{align}
Moreover, notice that the same kind of estimate also holds for:
\begin{align}
	\|\EE_{B_r({\rm supp}(Q))}[\tau^{H}_t(Q)- \tau^{H^{\leq R}}_t(Q)]\|\leq C \mathcal{R}(R) (1+|t|)^{\frac{2-\sigma}{1-\sigma}}\,,
\end{align}
since the conditional expectation contracts the operator norm. We are now ready to bound $G(r,t)$. Indeed, we have:
\begin{align}
	\|\tau_t^H (Q)-&\EE_{B_r({\rm supp}(Q))}[\tau_t^H (Q)]\|\leq
	\\
	&\leq \|\tau_t^H (Q)-\tau_t^{H\leq R} (Q)\|+\|\tau_t^{H\leq R} (Q)-\EE_{B_r({\rm supp}(Q))}[\tau_t^{H\leq R} (Q)]\|+\nonumber
	\\
	&\qquad\qquad\qquad\qquad\qquad\qquad\qquad\qquad\qquad+\|\EE_{B_r({\rm supp}(Q))}[\tau_t^{H\leq R} (Q)-\tau_t^H (Q)]\|\leq
	\\
	&\leq 2 C \mathcal{R}(R) (1+|t|)^{\frac{2-\sigma}{1-\sigma}} + \|\tau_t^{H\leq R} (Q)-\EE_{B_r({\rm supp}(Q))}[\tau_t^{H\leq R} (Q)]\|\leq
	\\
	&\leq 2 \tilde{C} \norbra{R^{1-\alpha} (1+|t|)^{\frac{2-\sigma}{1-\sigma}} + e^{v_{LR} |t| - \mu r/R}}\,,\label{eq:A31}
\end{align}
where in the last line we applied the short-range Lieb-Robinson bound\footnote{It should be noticed that $v_{LR}$ is independent of $R$, since the total interaction is of the order $J\leq \sum_{x\leq0,\, y>0} \|h_{x,y}\|\leq \sum_{r>0} rF(r) =F_1$, and the LR-velocity is of order $v_{LR}\sim J/\hbar$ (see~\cite{nachtergaele2009locality})} (for a $R$-local Hamiltonian):
\begin{align}
	\| [A, \tau_t^H(B)]\| \leq C\|A\|\|B\| \min\{2,\norbra{e^{v_{LR} |t|}-1}e^{-\mu d(A,B)/R}\}\,,\label{eq:shortRange}
\end{align}
and a derivation akin to the one of Sec.~\ref{subsec:ExpDecLR}. We can now optimize the choice of $R$. We choose in particular:
\begin{align}
	R = \frac{r}{c_0 (1+|t|)\log(1+r)}\,.
\end{align}
and we pick $c_0$ large enough so that $(v_{LR}|t| - \frac{r}{R}) \leq - \alpha \log(1+r)$, so that the exponential part of Eq.~\eqref{eq:A31} scale as $\bigo{r^{-\alpha}}$. On the other hand, with this choice we have that:
\begin{align}
	R^{1-\alpha} (1+|t|)^{\frac{2-\sigma}{1-\sigma}} = (1+|t|)^{\frac{2-\sigma}{1-\sigma} - (1-\alpha)} \norbra{\frac{\log^{\alpha-1} (1+r)}{(1+r)^{\alpha-1}}}\,.
\end{align}
Setting $p := \frac{2-\sigma}{1-\sigma} - (1-\alpha)$ and summing the two contributions gives:
\begin{align}
	G(r,t) \leq C (1+|t|)^{p} \norbra{\frac{\log^{\alpha-1} (e+r)}{(1+r)^{\alpha-1}}}\,.
\end{align}
By plugging this expression inside of Eq.~\eqref{eq:appGBardef} we also obtain:
\begin{align}
	\overline{G}(r) \leq M_p  \frac{\log^{\alpha-1} (e+r)}{(1+r)^{\alpha-1}}\,.
\end{align}
Finally, the claim on $\gamma(a,n)$ follows from the fact that  $\mathcal{R}(\ell) \leq \frac{\log^{\alpha-1} (e+\ell)}{(1+\ell)^{\alpha-1}}$, and that the latter function satisfies the convolution property.

\subsection{Polynomially decaying interactions: the two-body case}\label{subsec:PolyDecLR2}

In the case of a two-body interaction the Lieb-Robinson bound in Eq.~\eqref{eq:polyLR} can be improved to~\cite{foss2015nearly}:
\begin{align}
	\| [A, \tau_t^H(B)]\| \leq C\|A\|\|B\|  \norbra{\min\left\{2,e^{v_{LR}|t| - r/\chi} + 2\kappa \frac{e^{v_\chi |t|}}{(r/R)^\alpha}\right\}}\,,\label{eq:fossLR}
\end{align}
where $\kappa$ is a constant, $\chi$ is the cut-off scale, $R$ is the light-cone boundary $R = \chi v_{LR} |t|$, $v_{\chi} = R \lambda_\chi$ and $\lambda_\chi \leq 2 \mathcal{R}(\chi)$. By setting  the cut-off to $\chi = c_0(1+|t|)^{2/(\alpha-2)}$ we obtain:
\begin{align}
	v_\chi|t| \leq (\chi v_{LR}  |t|)(2M \chi^{1-\alpha})|t| =   \frac{c_0^{2-\alpha} v_{LR}|t|^2}{(1+|t|)^2} \leq C \qquad\qquad\implies \qquad\qquad e^{v_\chi |t|} \leq \widetilde{C}\,.
\end{align} 
This is enough to bound the second term in Eq.~\eqref{eq:fossLR}. On the other hand, notice that we can rewrite the exponent in the first term as:
\begin{align}
	 \frac{\chi v_{LR}|t|-  r}{\chi} = \frac{R-r}{\chi} = -v_{LR}|t|\norbra{\frac{r}{R}-1}\,.
\end{align}
Let us separate two cases $\frac{r}{R}\geq 2$, and $\frac{r}{R}< 2$. In the first case, given $t$ long enough, we can upper-bound the exponential as $e^{v_{LR}|t| - r/\chi}\leq (R/r)^\alpha$. On the other hand, for $\frac{r}{R}< 2$, we can use the trivial bound on the commutator and the fact that $2\leq 2\cdot2^\alpha(R/r)^\alpha$. So, by adjusting the constants and substituting $R^\alpha \leq (c_0v_{LR})^\alpha (1+|t|)^{\alpha+2\alpha/(\alpha-2)} = (c_0v_{LR})^\alpha (1+|t|)^{\alpha^2/(\alpha-2)}$ we obtain:
\begin{align}
	\| [A, \tau_t^H(B)]\| \leq C\|A\|\|B\|  \norbra{\min\left\{2,\frac{(1+|t|)^{p}}{r^\alpha}\right\}}\,,\label{eq:fossLR2}
\end{align}
where $p = \alpha^2/(\alpha-2)$. This expression is the starting point for the proof, which is completely analogous to the one in Sec.~\ref{subsec:ExpDecLR}. Then, using the same kind of steps that led to Eq.~\eqref{eq:A9}, we obtain:
\begin{align}
		G(r,t) = \sup_{\substack{Q \;{\rm single \;site},\\ \|Q\|=1}}\; \|\EE_{B_r({\rm supp}(Q))}[\tau_t^H (Q)]-\tau_t^H (Q)\| &\leq  (1+|t|)^{p} \sum_{\ell >r}^\infty \frac{2}{\ell^\alpha} \leq \frac{C  (1+|t|)^{p} }{(1+r)^{\alpha-1}}\,.
\end{align}
Then, the integration in $t$ just gives an additional constant, so that $\overline{G}(r) \leq C'/(1+r)^{\alpha-1}$. Finally, using that $\overline{G}(r)$ also satisfies the convolution property, we also obtain $\gamma(a, n) \leq C''/(1+|a-n|)^{\alpha-1}$.

	\section{Proof of Lemma~\ref{lemma:localization} and Lemma~\ref{lemma:decCorr}}\label{app:tiltedOp}

%Eq.~\eqref{eq:147} 

We prove a more general result that subsumes both Lemma~\ref{lemma:localization} and Lemma~\ref{lemma:decCorr}:

\begin{lemma}\label{lemma:abstract}
	Set $N$ and $\ell$, and define $m:= N-\ell-1$.
	Let $\{\mathcal M_i\}_{i}$ be a family of completely positive maps so that for all $i$, $\|\mathcal M_i(Q)\|\le K^2\mathcal Z_N\|Q\|$. Moreover, there exist two operators called left and right approximants $\mathcal M^{\leftarrow}_{i|\ell}$ and $\mathcal M^{\rightarrow}_{i|\ell}$ such that for all $\ell$:
	\begin{enumerate}[label=(\roman*)]
		\item we have the lower bound $\mathcal M^{\leftarrow}_{i|\ell}(Q)\ge K^{-2}\TrR{[1,N]}{e^{-\beta H_{[1,N]}}Q}\idO$ for
		$0\le Q\in\A_{[1,m]}$; \label{Z1}
		\item the map $\mathcal M^{\rightarrow}_{i|\ell}:\A_{[1,N+\ell]}\to\A_{[1,\ell]}$ satisfies:\label{Z2}
		\begin{align}
			\mathcal{M}_{i|\ell}^{\rightarrow}(X T_{N+\ell}(Y)) = \mathcal{M}_{i|\ell}^{\rightarrow}(X)T_{\ell}(Y)\,;
		\end{align} 
		\item the approximations are bounded as:\label{Z3}
		\begin{align}
			\|\mathcal M_i(Q)-\mathcal M^{\rightarrow}_{i|\ell}(Q)\|\le\widetilde{C}\mathcal Z_N\Xi(\ell)\|Q\|\,; \qquad\|\mathcal M_i(Q)-\mathcal M^{\leftarrow}_{i|\ell}(Q)\|\le\widetilde{C}\mathcal Z_N\Xi(\ell)\|Q\|\,.
		\end{align}
	\end{enumerate}
	Let $\{f_i\}_i$ be positive operators and $\{\lambda_i\}_i$ a sequence of positive scalars such that:
	\begin{enumerate}[label=(\roman*),resume]
		\item the different $f_i$ are related as: $\mathcal M_i(f_i)=\lambda_i f_{i-1}$;\label{A1}
		\item given the cone defined in Lemma~\ref{lemma:RuelleCone}, $f_i\in\mathcal C(\vec A)$ (for $\vec{A}$ as in Eq.~\eqref{eq:RuelleSeq}) and there are two positive scalars $f_{\pm}$ such that $f_-\,\idO\le f_i\le f_+\,\idO$;\label{A2}
		\item there are two positive scalars $\Lambda_{\pm}$ such that   $\Lambda_-\mathcal Z_N\le\lambda_i\le\Lambda_+\mathcal Z_N$;\label{A3}
	\end{enumerate}
	 Define the family of operators: 
	\begin{align}
		P_i(Q):=\lambda_i^{-1}f_{i-1}^{-1/2}\mathcal M_i(f_i^{1/2}Qf_i^{1/2})f_{i-1}^{-1/2}\,, \label{eq:PkOperator} 
	\end{align}
	and the composition 
	$P^{(n, j)}:=P_{n-j+1}\circ\dots\circ P_{n}$. Moreover, introduce the constants:
	\begin{align}
		 C_f:=\frac{f_+}{f_-} \,,\qquad\delta:=\frac{1}{K^2\Lambda_+C_f}\,,\qquad
		E_\ell:=\frac{1}{\Lambda_-}\Big(C_f\widetilde{C}\,\Xi(\ell)+K^2C_f^{3/2}(A_m-1)\Big)\,.\label{eq:C4}
	\end{align}
	 Then it holds that:
	\begin{enumerate}%[resume]
		\item $P_i$ and $P^{(n, j)}$ are unital and completely positive;\label{it:appC1}
		\item if $E_\ell\le \delta/3$, then $\|P_i(Q)\|_{sp}\le(1-\tfrac13 \delta)\|Q\|_{sp}+4\|Q\|_m$;\label{it:appC2}
		\item introduce the decreasing function $g(k) := 2C_f (S_N(k)/\Lambda_-+ 2(A_k-1))\lesssim S_N(k)$. It holds that:\label{it:appC3}
		\begin{align}
			\|P^{(n, j)}(Q)\|_k\le g_N(k)\|Q\|_{sp}+2C_f^2\|Q\|_{k+jN}
		\end{align}
		\item for any $X$ and $Y$, the translation operates as:\label{it:appC4}
		\begin{align}
			\|P^{(n, j)}(X\,T_{k+jN}(Y))-P^{(n, j)}(X)\,T_k(Y)\|\le 2g_N(k)\|X\|\|Y\|\label{eq:translP}
		\end{align}
	\end{enumerate}
\end{lemma}

\begin{proof} \underline{Item~\ref{it:appC1}:} Since $\mathcal{M}_i$ and the maps $Q\rightarrow f_i^{\pm 1/2}Qf_i^{\pm 1/2}$ are completely positive, the same holds for $P_i$ as well. Unitality follows from the definition in item~\eqref{A1}, as
	\begin{align}
		P_i(\idO) = \lambda_i^{-1}f_{i-1}^{-1/2}\mathcal M_i(f_i)f_{i-1}^{-1/2} =\lambda_i^{-1}f_{i-1}^{-1/2}(\lambda_i f_{i-1})f_{i-1}^{-1/2} =\idO\,.
	\end{align}
	Moreover, notice that the expression of $P^{(n, j)}$ can be simplified by direct calculation as:
	\begin{align}
		P^{(n, j)}(Q) = (\Lambda^{(n,j)})^{-1} f_{n-j}^{-1/2}\mathcal{M}^{(n, j)} (f_n^{1/2}Qf_n^{1/2})f_{n-j}^{-1/2}\label{eq:appPNJexp}
	\end{align}
	where we introduced the notation $\Lambda^{(n,j)}=\prod_{a = n-j+1}^n\,\lambda_{a}$ and $\mathcal{M}^{(n, j)} = \mathcal{M}_{n-j+1}\circ\dots\circ\mathcal M_n$. Then, complete positivity follows from $P^{(n, j)}$ being a composition of completely positive maps, and unitality from the identity $\mathcal{M}^{(n, j)} (f_n) =\Lambda^{(n,j)} f_{n-j}$.

	\underline{Item~\ref{it:appC2}:} Given any $Q\in\A_{\N}$, split it as $Q := \EE_{[1,m]}[Q] + (Q-\EE_{[1,m]}[Q])$, and denote by $Q_m$ the operator $Q_m\in\A_{[1,m]}$ such that $\|Q-Q_m\| = \|Q\|_m$ (notice that since the infimum in Eq.~\eqref{eq:seminorm} is performed in a finite dimensional space, $Q_m$ always exists). Thanks to the fact that $P_i$ is unital and completely positive, it contracts the operator norm, i.e., $\|P_i(Q)\|\leq \|Q\|$. Then, it holds that:
	\begin{align}
		\|P_i(Q-\EE_{[1,m]}[Q])\|_{sp}&\leq 2\|P_i(Q-\EE_{[1,m]}[Q])\|\leq 2\norbra{\|Q-Q_m\|+\|Q_m-\EE_{[1,m]}[Q]\|}\leq
		\\
		&\leq4\|Q\|_m\,.
	\end{align}
	For this reason, in order to prove Eq.~\eqref{eq:167}, it is sufficient to prove that $\|P_i(Q)\|_{sp}\leq (1-\frac{\delta}{3})\|Q\|_{sp}$ for a positive $Q\in\A_{[1,m]}$ (notice that, thanks to the decomposition in Eq.~\eqref{eq:212}, proving this fact for positive operators is enough). Assume this is the case, and use the notation $F:= f_i$, and define the localized operator $F_m:= \EE_{[1,m]}[F]$. Then introduce the state $\sigma_m$ on $\A_{[1,m]}$ acting as:
	\begin{align}
		\sigma_m(Q) := \frac{\TrR{[1,N]}{e^{-\beta H_{[1,N]}} (F_m^{1/2} Q F_m^{1/2})}}{\TrR{[1,N]}{e^{-\beta H_{[1,N]}} F_m}}\,.
	\end{align}
	Thanks to the property in~\ref{A2}, $\TrR{[1,N]}{e^{-\beta H_{[1,N]}} F_m} \geq f_-\mathcal{Z}_N>0$. Then, since $(F_m^{1/2} Q F_m^{1/2}) \in \A_{[1,m]}$, one can apply the property in~\ref{Z1} to obtain:
	\begin{align}
		\mathcal{M}_{i|\ell}^{\leftarrow} (F_m^{1/2} Q F_m^{1/2} )\geq K^{-2} \sigma_m(Q) \TrR{[1,N]}{e^{-\beta H_{[1,N]}} F_m} \geq \frac{f_-\mathcal{Z}_{N}}{K^2}\sigma_m(Q)\idO\,.
	\end{align}
	Thanks to this lower bound, we have that:
	\begin{align}
		P_i(Q) &= \lambda_i^{-1}f_{i-1}^{-1/2}\mathcal M_i(f_i^{1/2}Qf_i^{1/2})f_{i-1}^{-1/2}\geq \nonumber
		\\
		&\geq \lambda_i^{-1}
		\norbra{\frac{\mathcal{Z}_{N}f_-}{K^2 }\sigma_m(Q)}f_{i-1}^{-1} + \label{eq:174a}
		\\
		&\;\qquad\qquad- \lambda_i^{-1}\norbra{\|\mathcal{M}_{i} ( (F^{1/2} Q F^{1/2}) -Y )\| + \|\mathcal{M}_{i} (Y) -\mathcal{M}_{i|\ell}^{\leftarrow} ( Y) \| } f_{i-1}^{-1}\,, \label{eq:174b}
	\end{align}
	where we introduced the notation $Y:=(F_m^{1/2} Q F_m^{1/2}) $.
	Then, in order to give a lower bound to this expression, we need to lower bound Eq.~\eqref{eq:174a}, and upper-bound the parenthesis in Eq.~\eqref{eq:174b}. The first is simple, since $(\lambda_i f_{i-1})^{-1}\geq 1/( f_+\mathcal{Z}_N\Lambda_+)\idO$ (see property~\ref{A2} and~\ref{A3}).
	
	On the other hand, we can approximate $\mathcal{M}_{i}$ with its left localized version as (item~\ref{Z3}):
	\begin{align}
		\|\mathcal{M}_{i} (Y) -\mathcal{M}_{i|\ell}^{\leftarrow} ( Y) \|  \leq \tilde{C}\mathcal{Z}_N \|(F_m^{1/2} Q F_m^{1/2}) \| \Xi(\ell) \leq \mathcal{Z}_N f_+\|Q\|\tilde{C}\Xi(\ell) \,,
	\end{align}
	where in the last step we used item~\ref{A2}. Moreover, the first operator norm in Eq.~\eqref{eq:174b} can be controlled using the assumption on $\mathcal{M}_i$ and~\ref{A2}:
	\begin{align}
		\|\mathcal{M}_{i} ( (F^{1/2} Q F^{1/2}) -Y )\|  &\leq \mathcal{Z}_N K^2 \|(F^{1/2} Q F^{1/2}) -(F_m^{1/2} Q F_m^{1/2}) \|\leq
		\\
		&\leq 2\mathcal{Z}_N K^2 \sqrt{f_+}\|Q\| \|F^{1/2}-F_m^{1/2}\|\,.
	\end{align}
	Since $F\in \mathcal{C}(\vec{A})$, it holds that $\|F-F_m\|\leq (A_m-1)f_+$ (see Eq.~\eqref{eq:coneLoc}). In order, to upper-bound the norm above though, we need some extra work. In particular, consider $X$ to be the solution to:
	\begin{align}
		F^{1/2} X + X F_m^{1/2} = F-F_m\,,\;\;\implies\;\; X = F^{1/2}-F_m^{1/2} = \int_0^{\infty} \de t\; e^{-F^{1/2} t} \,( F-F_m) e^{-F_m^{1/2} t}\,,
	\end{align}
	where the first expression for $X$ can be verified by direct computation, while the integral solution is a standard identity in matrix analysis (see, e.g., App.~F in~\cite{scandi2025quantum}). Then, using the fact that $F\,, F_m \geq f_-\idO$, we have that:
	\begin{align}
		\|X\| &= \|F^{1/2}-F_m^{1/2}\|\leq  \int_{0}^{\infty} \de t \;\|e^{-t F^{1/2}}(F-F_m)e^{-t F_m^{1/2}}\|\leq 
		\\
		&\leq\|F-F_m\| \int_{0}^{\infty} \dt\;e^{-2t\sqrt{f_-}}\leq \frac{1}{2\sqrt{f_-}}\,\|F-F_m\|\leq \frac{f_+}{2\sqrt{f_-}}(A_m-1)\,.\label{eq:181}
	\end{align}
	Together with $(f_{i-1} \lambda_i)^{-1}\leq 1/ (f_-\Lambda_-\mathcal{Z}_N)\idO$ this completes the estimates needed to lower bound $P_i(Q)$. In particular, wrapping everything together we obtain:
	\begin{align}
		P_i(Q)\geq \norbra{\delta\sigma_m(Q) -E_\ell\|Q\|}\idO\label{eq:182}
	\end{align}
	where we used the constants defined in Eq.~\eqref{eq:C4}. Notice that by assumption $E_\ell\le \delta/3$.
	
	At this point, let us define the two operators:
	\begin{align}
		\begin{cases}
			Q^+ :=( \max\spec (Q)\idO - Q )
			\\
			Q^- := (Q - \min\spec (Q) \idO) 
		\end{cases}\,.\label{eq:212}
	\end{align}
	They are both positive and they satisfy $\|Q^{\pm}\| = \|Q\|_{sp}$. Then, for any two states $\rho$ and $\rho'$, it follows from Eq.~\eqref{eq:182} that:
	\begin{align}
		\rho(P_i(Q^+)) \geq \delta(\sigma_m(Q^+) - \tfrac{1}{3}\|Q\|_{sp})&\implies\rho(P_i(Q)) \leq (1-\delta)\max\spec (Q)+ \delta \sigma_m(Q) +\tfrac{\delta}{3}\|Q\|_{sp}\,;
		\\
		\rho'(P_i(Q^-))\geq \delta(\sigma_m(Q^-) - \tfrac{1}{3}\|Q\|_{sp})&\implies\rho'(P_i(Q)) \geq (1-\delta)\min\spec (Q)+ \delta \sigma_m(Q) -\tfrac{\delta}{3}\|Q\|_{sp}\,,
	\end{align}
	where we implicitly used unitality of $P_i$.
	Then, subtracting the latter from the first and taking the respective superior over the states gives:
	\begin{align}
		\|P_i(Q)\|_{sp} = \sup_{\rho,\rho'}\;(\rho(P_i(Q)) - \rho'(P_i(Q)))\leq (1-\tfrac{1}{3}\delta )\|Q\|_{sp}\,.
	\end{align}
	This proves the claim.
	
	\underline{Item~\ref{it:appC3}:} We pass to upper-bound $\|P^{(n, j)}(Q)\|_k$. Notice that since the local seminorm is invariant under the sum of any operator proportional to the identity, we can define:
	\begin{align}
		Q^o := Q-\frac{(\max\spec (Q)+\min\spec (Q))}{2}\idO
	\end{align}
	which satisfies $\|Q^o\|_k = \|Q\|_k$ and $\|P^{(n, j)}(Q^o)\|_k=\|P^{(n, j)}(Q)\|_k$, thanks to the unitality of $P^{(n, j)}$. Moreover, a key property is that $\|Q^o\| = \|Q\|_{sp}/2$. This means that it will be enough to bound $\|P^{(n, j)}(Q^o)\|_k$ in terms of $\|Q^o\|$ to obtain the claim. We assume that $k$ is large enough for $2C_f\, S_N(k)/\Lambda_-)<1$. By enlarging the constants in the bound, we can cover the regime where this is not the case by using the trivial bound:
	\begin{align}
		\|P^{(n, j)}(Q^o)\|_{k}\leq \|P^{(n, j)}(Q^o)\|\leq \|Q^o\|= \frac{1}{2} \|Q\|_{sp}\,.
	\end{align}
	Thanks to the expression in Eq.~\eqref{eq:appPNJexp} it is sufficient to approximate $\mathcal{M}^{(n, j)}$. To this end, let us introduce the operator:
	\begin{align}
		M_{k}^{(n,j)} := \mathcal{M}^\rightarrow_{n-j+1|k}\circ \mathcal{M}^\rightarrow_{n-j+2|k+N}\circ\dots\circ \mathcal{M}^\rightarrow_{n|k+(j-1)N}\,.\label{eq:mOperator}
	\end{align}
	It follows from property~\ref{Z2} that $M_{k}^{(n,j)} :\A_{[1,k+jN]}\rightarrow\A_{[1,k]}$. Let us also introduce the notation $G := f_n$ and $G^{(j)} := f_{n-j}$, and let $G_{k+jN} := \EE_{[1,k+jN]}(G)$ and $G^{(j)}_{k} :=\EE_{[1,k]}(G^{(j)})$. Then, we can define the superoperator:
	\begin{align}
		L_{k}^{(n,j)} := (\Lambda^{(n,j)})^{-1}\norbra{(G^{(j)}_{k})^{-1/2}M_{k}^{(n,j)} (G_{k+j N}^{1/2}(\EE_{[1,k+jN]}[Q])G_{k+j N}^{1/2})(G^{(j)}_{k})^{-1/2}}\,,\label{eq:appC29}
	\end{align}
	which, by  construction, maps $\A_{\N}\rightarrow\A_{[1,k]}$. With these definitions in hand, we can give the bound:
	\begin{align}
		\|P^{(n, j)}(Q)\|_k &= \|P^{(n, j)}(Q^o)\|_k = \inf_{X\in \A_{[1,k]}} \|P^{(n, j)}(Q^o) -X\| \leq
		\\
		&\leq \|P^{(n, j)}(Q^o) -L_{k}^{(n,j)}(Q^o)\| +\cancel{\inf_{X\in \A_{[1,k]}} \|L_{k}^{(n,j)}(Q^o)-X\|} \,,
	\end{align}
	where we used the fact that $L_{k}^{(n,j)}(Q^o)\in\A_{[1,k]}$. Then, in order to prove the claim, it is sufficient to bound the difference in the first norm. We are going to bound each term in Eq.~\eqref{eq:appC29} from inside out. First, notice that:
	\begin{align}
		\|Q^o - \EE_{[1,k+jN]}[Q^o]\|\leq 2 \|Q^o\|_{k+jN}\,,
	\end{align}
	which implies that
	\begin{align}
		\|G^{1/2} Q^oG^{1/2} - &G_{k+j N}^{1/2}(\EE_{[1,k+jN]}[Q^o])G_{k+j N}^{1/2}\| \leq 
		\\
		&\leq f_+ \|Q^o- \EE_{[1,k+jN]}[Q^o]\| +2 \sqrt{f_+} \|Q^o\| \|G^{1/2} -G_{k+j N}^{1/2}\|\leq
		\\
		&\leq f_+\norbra{2 \|Q\|_{k+jN} + C_f^{1/2} (A_{k+jN}-1)\|Q\|_{sp}}
	\end{align}
	where in the last step we applied Eq.~\eqref{eq:181} and the properties of $Q^o$.  
	
	Then, we pass to upper-bound the difference between $\mathcal{M}^{(n, j)}$ and $M_{k}^{(n,j)} $. To this end introduce the telescopic expansion:
	\begin{align}
		(\mathcal{M}^{(n, j)} - M_{k}^{(n,j)} ) =\sum_{s=0}^{j-1} \;M_{k}^{(n-j+s,s)} (\mathcal M_{n-j+s+1}-\mathcal M^\rightarrow_{n-j+s+1|k+sN}) \mathcal{M}^{(n,j-s-1)}\,,\label{eq:198}
	\end{align}
	where we implicitly defined $M_{k}^{(n-j,0)} = \idO$ and $\mathcal{M}^{(n,0)}=\idO$. Under the assumption on $k$ (namely that $(2C_f\, S_N(k)/\Lambda_-)<1$), we are going to prove that:
	\begin{align}
		\begin{cases}
			(\Lambda^{(n,j)})^{-1} \|\mathcal{M}^{(n, j)}(Q) - M_{k}^{(n,j)} (Q)\| \leq \tfrac{2 C_f^2}{\Lambda_-} S_N(k) \|Q\|
			\\
			\|M_{k}^{(n,j)} (Q)\| \leq 2C_f \Lambda^{(n,j)}\|Q\|
		\end{cases}\,.\label{eq:200}
	\end{align}
	This is done by induction on $j$ for all $n$. For $j=0$, the two inequalities above are trivially satisfied, so suppose that this relation holds for some $j>0$ and any $n$. Then, using the expansion from Eq.~\eqref{eq:198} we get:
	\begin{align}
		&(\Lambda^{(n,j+1)})^{-1}\|(\mathcal{M}^{(n, j+1)} - M_{k}^{(n,j+1)}) (Q)\| \leq\nonumber
		\\
		&\qquad\leq (\Lambda^{(n,j+1)})^{-1}\sum_{s=0}^{j} \;\|M_{k}^{(n-j+s,s)} (\mathcal M_{n-j+s+1}-\mathcal M^\rightarrow_{n-j+s+1|k+sN}) \mathcal{M}^{(n,j-s-1)}(Q)\|\leq
		\\
		&\qquad\leq (\Lambda^{(n,j+1)})^{-1}\sum_{s=0}^{j}\; 2C_f (\Lambda^{(n-j+s,s)} )( \widetilde{C}\mathcal Z_N\Xi(k+sN)) (C_f\Lambda^{(n,j-s-1)} )\|(Q)\|\leq\label{eq:C39}
		\\
		&\qquad\leq \frac{2 C_f^2}{\Lambda_-} \|Q\| \sum_{s=0}^{j} \;\tilde{C}\,\Xi(k+jN) \leq  \frac{2 C_f^2}{\Lambda_-}\|Q\| S_{N}(k) \leq C_f\|Q\|\,,\label{eq:202}
	\end{align}
	where in Eq.~\eqref{eq:C39} we used the inductive hypothesis on $\|M_{k}^{(n,j)} (Q)\|$ for $j\leq n$, and the inequality $\|\mathcal{M}^{(n,j)}(Q)\| \leq C_f (\Lambda^{(n,j)}) \|Q\|$. This follows from the fact that $\mathcal{M}^{(n,j)}$ is positive and the inequality $\idO\leq f_-^{-1}f_i$, which implies that $\mathcal{M}^{(n,j)}(\idO)\leq f_-^{-1}\Lambda^{(n,j)}f_{n-j}\leq C_f\Lambda^{(n,j)}\idO$. Then, by Russo--Dye theorem we obtain the claim. Finally, in Eq.~\eqref{eq:202} we applied the property in item~\ref{Z3}, together with $\mathcal Z_N\leq\lambda_i/\Lambda_-$ (see~\ref{A3}). The last inequality in Eq.~\eqref{eq:202} implies:
	\begin{align}
		\|M_{k}^{(n,j+1)} (Q)\| \leq \|\mathcal{M}^{(n,j+1)} (Q)\| + \|(\mathcal{M}^{(n, j+1)} - M_{k}^{(n,j+1)}) (Q)\|\leq 2C_f\Lambda^{(n,j+1)} \|Q\|\,, 
	\end{align}
	where we have used Eq.~\eqref{eq:202}. This concludes the inductive proof.
	
	Finally, the last ingredient is the estimate: 
	\begin{align}
		\|(G^{(j)})^{-1/2}Q (G^{(j)})^{-1/2}-&(G^{(j)}_{k})^{-1/2} Q (G^{(j)}_{k})^{-1/2}\| \leq
		\\
		&\leq 2f_-^{-1/2}\|Q\| \|(G^{(j)})^{-1/2} -(G^{(j)}_{k})^{-1/2}\| = 
		\\
		&=2f_-^{-1/2} \|Q\| \|(G^{(j)})^{-1/2}\norbra{(G^{(j)}_k)^{1/2} - (G^{(j)})^{1/2}} (G^{(j)}_k)^{-1/2}\|\leq
		\\
		&\leq \frac{f_+}{f_-^{2}} \|Q\| (A_k-1)\,,
	\end{align}
	where in the last step we applied Eq.~\eqref{eq:181}. Wrapping everything together we obtain:
	\begin{align}
		\|P^{(n, j)}(Q^o) -&L_{k}^{(n,j)}(Q^o)\| \leq \nonumber
		\\
		&\leq 2C_f^{3}\norbra{\frac{S_N(k)}{\Lambda_-}+\frac{1}{2}(A_k-1)+C_f^{-1/2}(A_{k+jN}-1)}\|Q\|_{sp} +2C_f^2  \|Q\|_{k+jN}\,.
	\end{align}
	Using the fact that $A_{k+jN}\leq A_k$ and $C_f^{-1/2}\leq 1$, we obtain the claim by setting:
	\begin{align}
		g_N(k) := 2C_f^2 (S_N(k)/\Lambda_-+ 2(A_k-1))\lesssim S_N(k)\,.
	\end{align}
	\underline{Item~\ref{it:appC4}:} In order to prove Eq.~\eqref{eq:translP}, let us begin by proving:
	\begin{align}
		(\Lambda^{(n,j)})^{-1}\|\mathcal{M}^{(n, j)}(X\,T_{k+jN}(Y))-\mathcal{M}^{(n, j)}(X)\,T_k(Y)\|\le \tfrac{4 C_f^2}{\Lambda_-} S_N(k)\|X\|\|Y\|\,.
	\end{align}
	This follows directly from the fact that, by definition:
	\begin{align}
		M_{k}^{(n,j)}(X\,T_{k+jN}(Y))=M_{k}^{(n,j)}(X)\,T_k(Y)\,.
	\end{align}
	The claim then follows directly from Eq.~\eqref{eq:200}: using this bound and accounting for the error associated to localizing $f_n$ and $f_{n-j}$ concludes the proof.
\end{proof} 

Thanks to the generality of the result just proven, Lemma~\ref{lemma:localization} and Lemma~\ref{lemma:decCorr} become simple corollaries.

\begin{proof}[Proof of Lemma~\ref{lemma:localization}]
	In this case, let us choose $\mathcal{M}_i = \lind_N$ for all $i$. This satisfies the assumptions of Lemma~\ref{lemma:abstract} thanks to Lemma~\ref{lemma:transferOp}. Then, choose $f_i = h$ and $\lambda_i = \mu_N$, that are also compatible with Lemma~\ref{lemma:abstract} thanks to Thm.~\ref{thm:fixedPoint} by choosing $f_{\pm} := D^{\pm1}$ and $\Lambda_{\pm} := K^{\pm2}$. Then, Lemma~\ref{lemma:localization} directly follows.
\end{proof}

\begin{proof}[Proof of Lemma~\ref{lemma:decCorr}]
	Let $\mathcal{M}_i = \lind_{(N, b_i)}$ with $b_i := m+(j+1)N$. This family of maps satisfies the assumptions of Lemma~\ref{lemma:abstract} thanks to a slight modification of Lemma~\ref{lemma:transferOp} (notice that in fact all the proofs of Lemma~\ref{lemma:transferOp} are completely analogous for the finite dimensional case $\lind_{(N, b_i)}$). Then, choose $f_i = \gamma_{i} $ and $\lambda_i$ as in Eq.~\eqref{eq:gammalambdaDef}. We can prove that:
	\begin{align}
		D^{-1} \idO\leq \gamma_i\leq \idO\,,
	\end{align}
	Indeed, $\gamma_j\in \mathcal{C}(\vec{A})$, since the cone is stable under the action of  $\lind_{(N, b_i)}$. This implies that for all $\gamma_i$ it holds that $\gamma_i\geq D^{-1}\idO$. Moreover, by definition $\|\gamma_k\|\leq 1$. This proves the claim. Then, $f_- = D^{-1}$ and $f_+=1$, are compatible with Lemma~\ref{lemma:abstract}. Finally, the claim follows by choosing $\Lambda_- = D^{-1} K^{-2}$ and $\Lambda_+ = K^2$.
\end{proof}

	\section{Computer-Assisted Formalization and \texorpdfstring{Lean~4}{Lean 4} Certificates}\label{app:leanCertificates}

The Lean formalization presented in~\cite{leancertificate} corroborates the results presented in the paper, but it still requires careful independent checking, particularly of the formal statements, their hypotheses, and their correspondence with the physical models. The certificates provide machine-checked proofs of estimates and abstract implications associated with the main results. Several physical-model constructions and analytical prerequisites remain explicit inputs. Consequently, the current repository does not yet constitute an unconditional, end-to-end formalization of all the physical claims.

The repository uses \textsc{Lean~4} (\texttt{v4.36.0-rc1}) and a pinned revision of \textsc{Mathlib}. Its public interfaces are organized around Theorems~\ref{thm:timeEvDeco}--\ref{thm:analyticity}, the overview results in the Introduction, and their supporting arguments. A local source rebuild on 7~December~2026 succeeded with no errors and no \texttt{sorry} warnings. The $17$ designated certificates in \texttt{Paper/AxiomAudit.lean} passed guarded \texttt{\#print axioms} checks, and a supplementary audit of $51$ declarations in the imported \texttt{Publication} namespace also passed. Their transitive axiom dependencies were confined to \texttt{propext}, \texttt{Classical.choice}, and \texttt{Quot.sound}. These checks exclude unfinished proofs and additional global axioms from the audited dependencies; they do not discharge hypotheses appearing as theorem arguments or as fields of supplied structures. The environment, source identity, warnings, and scope of the recorded checks are documented in \texttt{checks/VERIFICATION.md}.

\subsection{Organization and Architecture of the Lean Repository}\label{subsec:leanArch}

The Lake project, \texttt{longRange1D}, has $124$ modules in the publication build, organized in three layers:
\begin{enumerate}
    \item \textbf{Public entry points:}
    \texttt{MainResults.lean} provides documented declarations and aliases associated with the manuscript's theorem numbering. The exact hypotheses are given by the Lean signatures and the definitions they use. \texttt{Publication.lean} is the default build target and imports the publication modules together with the designated certificate audit.
    \item \textbf{Statements, proof bridges, and audits:}
    \texttt{Paper/Statements/Theorem1.lean}--\texttt{Theorem8.lean} define the proposition bundles, and \texttt{Paper/Proofs/} assembles their proofs from the supporting libraries. \texttt{Paper/CorrelationRates.lean} contains the quantitative decay-rate certificates. \texttt{Paper/AxiomAudit.lean} checks $17$ named certificates and their transitive axiom dependencies; this selected list is distinct from an audit of every declaration in every imported library.
    \item \textbf{Supporting proof libraries:}
    The $104$ modules in \texttt{Proofs/} are arranged in ten library namespaces:
    \begin{itemize}
        \item \texttt{Thm1} and \texttt{KBody} contain the majorant, complex-time evolution, truncation, locality, and thermodynamic-limit estimates under their stated quasi-local algebra and interaction hypotheses.
        \item \texttt{Thm2} and \texttt{Thm3} contain the quasi-exponential estimates, dyadic-tree lower bounds, and matrix-model divergence certificates, together with a finite-volume diagonal local-algebra example.
        \item \texttt{LiebRobinson}, \texttt{PowerLaw}, \texttt{TwoBody}, and \texttt{LRNotes} contain finite-volume commutator bounds and averaging/filter estimates under the specified model and measure assumptions.
        \item \texttt{QTO} contains transfer-operator estimates, cone invariance, Perron--Frobenius and contraction arguments, limit results, and correlation estimates conditional on the supplied chain, QBP, and Gibbs-compatibility data.
        \item \texttt{Analytic} contains the ordered expansions, H\"older and polymer estimates, parameter-selection lemmas, Fekete convergence, and the final holomorphy implication. The block representation, several connecting estimates, and the Vitali--Porter input remain explicit hypotheses where indicated below.
    \end{itemize}
\end{enumerate}

% Preserve the manuscript's table convention: plain l columns with parbox cells.
\newcommand{\leancell}[2]{\parbox[t]{#1}{\raggedright #2\strut}}
\newcommand{\leanrow}[3]{\leancell{0.33\textwidth}{#1} & \leancell{0.29\textwidth}{#2} & \leancell{0.29\textwidth}{#3} \\}
\begin{table*}[t]
\centering
\caption{Manuscript-to-certificate correspondence. Each entry refers to the formal statement with its explicit hypotheses; the table does not assert that every physical-model instantiation has been completed.}
\label{tab:lean_map}
\footnotesize
\setlength{\tabcolsep}{5pt}
\renewcommand{\arraystretch}{1.25}
\begin{tabular}{lll}
\hline\hline
\leanrow{\textbf{Manuscript result (location)}}{\textbf{Core Lean modules}}{\textbf{Public certificate (\texttt{Publication})}}
\hline
\leanrow{Theorem~\ref{thm:timeEvDeco} (Result~\ref{thm:analyticComplexEvEXP}), \S\ref{subsec:exp}}{\texttt{Thm1.Paper}, \texttt{Thm1.Entire}, \texttt{Thm3.Main}}{\texttt{theorem1}, \texttt{theorem1\_concrete\_\allowbreak spin\_chain}}
\leanrow{$k$-body interactions \& $\tau_z^\infty$, App.~\ref{app:kBodiesExp}}{\texttt{KBody.Main}, \texttt{KBody.Limit}}{\texttt{theorem1\_thermodynamic\_\allowbreak limit}}
\leanrow{Theorem~\ref{thm:nonAnalyticityT}, \S\ref{subsec:poly}}{\texttt{Thm2.Main}, \texttt{Thm2.Lower}}{\texttt{theorem2}}
\leanrow{Theorem~\ref{thm:nonAnalyticityH} (Result~\ref{thm:nonanalyticComplexEvPOLY}), \S\ref{subsec:poly}}{\texttt{Thm3.Main}}{\texttt{theorem3}}
\leanrow{Lemmas~\ref{lemma:QBPprop}--\ref{lemma:transferOp} (QBP layer), \S\ref{subsec:QBP}}{\texttt{QTO.TOE}, \texttt{QTO.QBPLayer}}{\texttt{QTO.QBPType.ofFlows}, \texttt{Lmap\_close\_of\_flows}}
\leanrow{Theorem~\ref{thm:thermodynamic-limit}, \S\ref{subsec:KMS}}{\texttt{QTO.Main}, \texttt{QTO.Infinite}, \texttt{QTO.Admissible}}{\texttt{theorem4}}
\leanrow{Lemma~\ref{lemma:RuelleCone} \& Theorem~\ref{thm:fixedPoint}, \S\ref{subsec:technicalLemmas}}{\texttt{QTO.Invariance}, \texttt{QTO.FixedPoint}}{\texttt{theorem5}}
\leanrow{Lemmas~\ref{lemma:localization}, \ref{lemma:finiteVolume}, \ref{lemma:abstract} \& Theorem~\ref{thm:loc3}, \S\ref{subsec:technicalLemmas} and App.~\ref{app:tiltedOp}}{\texttt{QTO.Tilt}, \texttt{QTO.Contraction}, \texttt{QTO.Loc3}, \texttt{QTO.FiniteVolume}}{\texttt{theorem6}}
\leanrow{Theorem~\ref{thm:decayCorr} (Result~\ref{thm:clusteringCorrelations}) \& Lemma~\ref{lemma:decCorr}, \S\ref{subsec:DecayOfCorrelations}}{\texttt{QTO.DecayCorr}, \texttt{QTO.FiniteCorr}, \texttt{QTO.DecayRates3}}{\texttt{theorem7}, \texttt{theorem7\_rate\_*}, \texttt{theorem7\_rate\_*\_\allowbreak unconditional}}
\leanrow{Theorem~\ref{thm:analyticity} (Result~\ref{thm:analyticFreeEnergy}) \& Lemmas~\ref{lemma:partFDecomp}--\ref{lemma:oneSpacer}, \S\ref{sec:analytic}}{\texttt{Analytic.Main}, \texttt{Analytic.KP}, \texttt{Analytic.OneSpacer}, \texttt{Analytic.Fekete}}{\texttt{theorem8}, \texttt{theorem8\_parameter\_\allowbreak choice}}
\leanrow{Lieb--Robinson \& QBP filter bounds, App.~\ref{app:LRbounds}}{\texttt{LiebRobinson}, \texttt{PowerLaw}, \texttt{TwoBody}, \texttt{LRNotes}}{\texttt{lieb\_robinson\_1D}, \texttt{lieb\_robinson\_powerLaw}, \texttt{lieb\_robinson\_B40}, \texttt{LRNotes.row*}}
\hline\hline
\end{tabular}
\end{table*}

\subsection[Scope of the Formal Certificates]{Scope of the Formal Certificates and Remaining Hypotheses}\label{subsec:leanAssumptions}

The distinction between logical axioms and mathematical hypotheses is essential. Passing a typed \texttt{structure} or a proposition to a theorem makes the corresponding assumptions explicit; it does not prove that the structure can be constructed for a given Hamiltonian. The certificates below establish their conclusions for data satisfying their stated hypotheses.

\paragraph{Components proved within the stated settings.}
\begin{enumerate}
    \item \emph{Majorant analyticity, evolution estimates, and matrix examples.}
    In \texttt{Thm1.Entire}, the majorant $\mcB_\xi$ is proved analytic at every complex argument. The \texttt{Thm1} and \texttt{KBody} libraries establish the associated evolution, truncation, and locality estimates and the thermodynamic-limit result under the hypotheses of their quasi-local algebra and interaction settings.

    The finite-volume construction \texttt{Thm3.spinChainQuasiLocal} uses the complex qubit matrix algebra with its operator norm, but its local subalgebras, defined through \texttt{IsSpinDiagLocal}, contain only diagonal matrices with the specified configuration dependence. It verifies a local-algebra example and membership of occupation projections; it does not construct the full local quantum-spin net or the infinite half-chain interface. Separately, the dyadic matrix-model certificates in \texttt{Thm3.Main} prove the divergence statements in their real, complex, and rescaled forms. The unit-norm rescaling $V_{x,y}/\sqrt{2}$ has the corresponding rescaled time threshold.

    \item \emph{Lieb--Robinson and filter estimates.}
    The libraries contain formal proofs of the exponential, general power-law, and improved two-body power-law bounds associated with Appendix~\ref{app:LRbounds}, under their stated finite-volume model assumptions; compare Refs.~\cite{nachtergaele2009locality,else2020improved,foss2015nearly}. The filter estimates use probability averages over the specified local unitaries and thermal-filter integration. Although the averaging construction is named \texttt{LRNotes.haarDepol}, identifying the supplied measure with Haar measure and the resulting maps with the normalized partial traces requires additional justification.

    \item \emph{Transfer-operator limits and auxiliary parameter conditions.}
    Given the QTO interfaces, \texttt{QTO.FixedPoint} obtains the cone eigenoperator from norm-Cauchy iteration, using projective contraction instead of a Schauder--Tychonoff argument. The positive-map interface specifies positive, star-preserving complex-linear maps; complete positivity is not part of that interface. Unitality is used where it is supplied or proved.

    The admissibility results show that, for a nonnegative, antitone, summable profile $\Xi$ and $K\geq1$, the stated \texttt{Standing} and \texttt{Thresh} conditions hold for sufficiently large $\ell$ and $N\geq2\ell+1$, for the supplied transfer data. The rate certificates additionally discharge specified rate-smallness conditions under their profile hypotheses. The exponential certificate derives summability from its exact exponential profile. The algebraic and two-body certificates still explicitly assume summability as well as their respective decay bounds.

    The suffix \texttt{\_unconditional} in these declaration names therefore refers to the removal of those auxiliary threshold assumptions. All three rate certificates still quantify over a supplied \texttt{QTO.Chain} and \texttt{QTO.QBPType}; they do not construct these data from a physical Hamiltonian.

    \item \emph{Polymer estimates, parameter selection, and Fekete convergence.}
    The \texttt{Analytic} library proves ordered-expansion, H\"older, Koteck\'y--Preiss, and parameter-selection results under their stated hypotheses, including a Dobrushin-style proof of the polymer criterion; compare Ref.~\cite{friedli2017statistical}. Its single-spacer estimates take clustering, localization or decay estimates, and a master inequality as inputs. An explicit instantiation connecting those inputs to the QTO and Lieb--Robinson certificates for the physical model is still required.

    The second conjunct of \texttt{Publication.theorem8} applies Fekete's lemma to derive real-slice convergence from approximate subadditivity and a linear lower bound for the supplied partition functions. Those inequalities remain hypotheses; the certificate does not itself derive them from the physical QBP construction.
\end{enumerate}

\paragraph{Principal remaining inputs and connections.}
The following obligations must be distinguished from the proofs of the implications that use them:
\begin{enumerate}
    \item \emph{Physical observable algebras and states.}
    \texttt{QTO.Chain} supplies local algebras, conditional expectations, shifts, and weighted slice data with their specified properties. Constructing the intended infinite spin-chain algebra and identifying these operations with their physical counterparts remains a model-construction task in this formalization. \texttt{QTO.Model.nonvacuous} provides a scalar example on $\CC$, establishing satisfiability in that example rather than an interacting noncommutative spin-chain realization.

    Under the relevant interfaces, \texttt{Publication.theorem4} proves convergence of the supplied Gibbs functionals, uniqueness among normalized continuous transfer eigenfunctionals, and compatibility and limit statements. Its shift-invariant limiting functional is formally a functional on the supplied ambient algebra. Identifying that algebra and functional with the physical two-sided system requires the corresponding construction.

    \item \emph{QBP flows and Gibbs compatibility.}
    \texttt{QTO.Flow} supplies differentiable solutions of the specified linear operator ODEs. The estimates derived from these solutions do not by themselves establish their existence. \texttt{QTO.QBPType} includes dressing operators and localization/approximation estimates. \texttt{QTO.Gibbs} and \texttt{QTO.Hastings} supply finite-volume data, transfer/Gibbs compatibility, and the approximation control encoded by their fields. These inputs must be established for the Hamiltonians to which the physical conclusions are applied.

    \item \emph{Probability averages and partial traces.}
    The assumptions on the local-unitary measure and the depolarizing maps used by \texttt{LRNotes} must be connected to the Haar averages or normalized partial traces used in the paper. The abstract averaging estimates do not alone establish this identification or the matching of their rates to the physical QBP data.

    \item \emph{Polymer representation and bounds.}
    \texttt{Analytic.Main.\allowbreak BlockRepresentation} supplies holomorphic prefactors and activities, logarithm bounds, the partition-function factorization, activity product estimates, and per-block Koteck\'y--Preiss smallness. Constructing this structure for the physical partition functions includes substantive estimates and identifications; it is more than tensor-product bookkeeping. The separately proved expansion, H\"older, spacer, and parameter-selection lemmas must be explicitly connected to these fields.

    \item \emph{Real-slice convergence inputs.}
    Write $a_n(x)=\log\operatorname{Re} Z_n(x)$ for the partition functions supplied by the block representation. The first conjunct of \texttt{Publication.theorem8} assumes convergence of $a_n(x)/n$. The second proves that convergence from hypotheses of the form
    \[
        a_{m+n}(x)\leq a_m(x)+a_n(x)+K(x),
        \qquad
        -c(x)n\leq a_n(x).
    \]
    Positivity and reality of $Z_n(x)$ on the real slice are also supplied. Establishing these hypotheses for the physical partition functions remains a separate connection to the Hamiltonian model.

    \item \emph{Vitali--Porter convergence and free-energy interpretation.}
    Both conjuncts of \texttt{Publication.theorem8} take the theorem-shaped proposition \texttt{Analytic.Main.VitaliPorter} as an explicit hypothesis. It upgrades the stipulated boundedness and real-slice convergence to locally uniform holomorphic convergence. The applicability of this input to the chosen domain, real slice, and finite-dimensional complex parameter space must be justified.

    The formal conclusion concerns limits of holomorphic logarithms divided by the index $n$. Identifying the supplied $Z_n$ with the physical partition functions, relating $n$ to physical volume, and applying the paper's free-energy normalization are part of the mathematical correspondence to be checked.
\end{enumerate}

\paragraph{KMS identification.}
The identification with the unique $(\tau^{\Z},\beta)$-KMS state using Araki--Kishimoto uniqueness~\cite{araki1975uniqueness,kishimoto1976uniqueness} remains external. The repository does not currently formalize that uniqueness theorem. Uniqueness of a normalized transfer eigenfunctional, or convergence of the supplied Gibbs sequence, does not by itself establish uniqueness among all KMS states.

\subsection{Technical Refinements Highlighted by Formalization}\label{subsec:leanRefinements}

Within the stated formal settings, the certificates make the following choices explicit:
\begin{itemize}
    \item \textbf{Operator-order formulation of the Ruelle cone.}
    The cone conditions are expressed using the $C^*$-algebraic order,
    $A_k^{-1}\EE_{[1,k]}(Q)\leq Q\leq A_k\EE_{[1,k]}(Q)$.
    The fixed-point estimates include the corresponding $D^{-2}$ order sandwich under their normalization and parameter hypotheses; compare Eqs.~\eqref{eq:hFixedPoint}--\eqref{eq:boundPowersL}.   
    \item \textbf{A holomorphic logarithm normalized on the real slice.}
    The formal analyticity argument constructs logarithms $\ell_n$ satisfying $\exp(\ell_n)=Z_n$ and agreeing with the real logarithm on the supplied real slice. It does not assume that one fixed principal branch remains valid on a common complex neighborhood for every volume. The normalization uses constancy of the relevant integer-valued branch difference on the preconnected real slice.
\end{itemize}

The compiled proofs and axiom audits provide evidence for these formal implications. Careful review of the definitions, hypotheses, normalizations, and physical-model connections remains necessary before interpreting them as a complete certification of the paper's physical results.

\end{document}